\pdfoutput=1
\documentclass[12pt,a4paper]{article}
\usepackage[T1]{fontenc}
\usepackage[utf8]{inputenc}
\usepackage[english]{babel}
\usepackage{amsmath,amssymb,bm}
\usepackage[margin=2.3cm]{geometry}
\usepackage{booktabs,array,graphicx,longtable}
\usepackage[hidelinks,unicode]{hyperref}
\hypersetup{pdftitle={Plasma dynamo in a stratified nonuniformly rotating
self-gravitating plasma},pdfauthor={M. I. Kopp}}
\newcolumntype{L}[1]{>{\raggedright\arraybackslash}p{#1}}
\newcommand{\ez}{\hat{\mathbf z}}
\newcommand{\ex}{\hat{\mathbf x}}
\newcommand{\ey}{\hat{\mathbf y}}
\newcommand{\bh}{\hat{\mathbf b}}
\newcommand{\kh}{\hat{\mathbf k}}
\newcommand{\K}{\bm{\mathcal K}}
\newcommand{\T}{\hat T}

\begin{document}

\begin{center}
{\Large\bfseries Dynamo mechanisms\\[3pt]
in a stratified nonuniformly rotating\\[3pt]
self-gravitating plasma}\\[12pt]
{\large M.~I.~Kopp}\\[4pt]
{\small\itshape Institute for Single Crystals, National Academy of
Sciences of Ukraine,\\ 60 Nauky Ave., 61072 Kharkiv, Ukraine}
\end{center}

\begin{abstract}
This paper studies the generation of a mean magnetic field by the
eigenwaves of a two-component self-gravitating plasma. The medium
consists of fine charged dust, dominated by electric interaction, and
large fragments (hereafter ``bodies''), dominated by gravity. The
medium rotates nonuniformly, is stratified in the vertical direction and
is embedded in a magnetic field of arbitrary direction. Dust--body
collisions are also taken into account. We derive the parameters that
couple gravitational and electric processes, the conductivity and
permittivity tensors, a generalized Ohm's law and the induction
equation for the mean field. Rotation and the external magnetic field
make the wave motions in the self-gravitating plasma gyrotropic. The
electromotive force responsible for the $\alpha$ effect arises from the
ponderomotive force acting on the charged dust. In a homogeneous medium
the $\alpha$ effect is proportional to the dust--body collision
frequency and does not depend on the charge-to-mass ratio of the
bodies. Generation in a homogeneous medium is possible when the waves
have a preferred direction of propagation. In a stratified layer an
odd profile $\alpha(z)$ is derived without any assumption about the wave
spectrum. Here the inverse inhomogeneity scale
$1/L_n=g_{\rm eff}/V_{T2}^2$ plays the role of the vertical wavenumber,
so that even standing waves are gyrotropic. We find the nonlinear
electromotive force in a tilted field and a criterion for magnetic
field generation, according to which the thickness of the plasma layer
must exceed the skin depth of the light charged component. The
applicability conditions of the model and possible applications are
discussed.
\end{abstract}


\section*{Nomenclature}
\addcontentsline{toc}{section}{Nomenclature}

The species index $\alpha,\beta=1,2$ is written as a subscript on
quantities that refer to the components of the medium. Index 1 refers
to the dust and index 2 to the bodies. The coefficients of the
$\alpha$ effect always carry coordinate indices ($\alpha_{ij}$,
$\alpha_z$), so they cannot be confused with the species index. The
letter $H$ without a subscript denotes the scale height of the layer,
whereas the components of the mean magnetic field carry subscripts
($H_x$, $H_y$, $\mathbf H_\perp$). The scalar $g$ is the
self-gravity parameter of the layer, and the vector $\mathbf g$ is
defined in Eq.~\eqref{eq:Kg}. Angular brackets $\langle\dots\rangle$
denote averaging over the wave phases.

{\small
\begin{longtable}{p{3.6cm}p{11.6cm}}
\toprule
Symbol & Meaning\\
\midrule
\endfirsthead
\toprule
Symbol & Meaning\\
\midrule
\endhead
\bottomrule
\endfoot
\multicolumn{2}{l}{\emph{Components of the medium}}\\[2pt]
$m_\alpha$, $Q_\alpha$, $n_\alpha$, $\rho_\alpha$ & mass, charge and
number density of particles and mass density of species $\alpha$,
$\rho_\alpha=m_\alpha n_\alpha$\\
$\rho$ & total mass density, $\rho=\rho_1+\rho_2$\\
$V_{T\alpha}$ & thermal velocity of species $\alpha$, velocity
dispersion for the bodies\\
$r_1$, $r_2$ & radii of dust grains and bodies\\
$\varphi_1$, $\varphi_2$ & surface potentials of dust grains and
bodies, $Q_\alpha=r_\alpha\varphi_\alpha$\\
$n_\alpha^{(0)}$, $n_\alpha^{(1)}$ & equilibrium number density and its
perturbation in the wave\\
$G$, $c$, $e$ & gravitational constant, speed of light, elementary
charge\\
$n_e$, $T$ & electron density and temperature of the ambient plasma\\
$P$ & Havnes parameter $|Q_1|n_1/(en_e)$\\[4pt]
\multicolumn{2}{l}{\emph{Characteristic frequencies}}\\[2pt]
$\omega_{p\alpha}$, $\omega_{G\alpha}$, $\omega_{B\alpha}$ & plasma,
Jeans and gyro frequencies of species $\alpha$ \eqref{eq:freqs}\\
$\nu_{\alpha\beta}$ & collision frequency of species $\alpha$ with
species $\beta$ \eqref{eq:nucons}\\
$\nu_0$ & dust--body collision frequency in the midplane of the layer\\
$\nu_v$ & kinematic viscosity of the bodies\\
$\tau_{\rm opt}$ & optical depth of the layer\\
$\omega$, $\tilde\omega_\alpha$ & wave frequency and complex frequency
including friction, $\tilde\omega_\alpha=\omega-i\nu_{\alpha\beta}$
\eqref{eq:Lv}\\
$\omega_{q\alpha}$ & magneto-epicyclic frequency of species $\alpha$
\eqref{eq:wq}\\
$\omega_d$ & natural frequency of the dust in a tilted field
\eqref{eq:wd}\\
$\omega_s$ & frequency combining pressure and self-gravity of the
bodies, $\omega_s^2=k^2V_{T2}^2-\omega_{G2}^2$ \eqref{eq:U}\\
$\omega_e$, $\bm\omega_e$ & electron gyrofrequency and its vector
(Sect.~\ref{ssec:HL})\\[4pt]
\multicolumn{2}{l}{\emph{Rotation and magnetic field}}\\[2pt]
$R_0$, $\Omega(R)$ & distance from the central body and angular velocity
of rotation at distance $R$\\
$\Omega_0$, $\bm\Omega_0$ & angular velocity of the rotating frame and
its vector, $\bm\Omega_0=\Omega_0\ez$\\
$\Omega_z$ & frequency of vertical oscillations in the tidal field
\eqref{eq:tidal}\\
$q$ & shear parameter, $q=-d\ln\Omega/d\ln R$ \eqref{eq:tidal}\\
$\varkappa$ & epicyclic frequency, $\varkappa^2=2(2-q)\Omega_0^2$\\
$\Phi_t$ & tidal potential \eqref{eq:tidal}\\
$\mathbf U_0$ & shear flow \eqref{eq:U0}\\
$\mathbf B$, $B$, $\bh$ & magnetic field, its magnitude and unit
vector, $\bh=(b_x,b_y,b_z)$\\
$B_0$, $\mathbf B_0$ & background (external) field\\
$\mathbf W_\alpha$ & generalized rotation vector,
$\mathbf W_\alpha=2\bm\Omega_0+\omega_{B\alpha}\bh$ \eqref{eq:W}\\
$\mathbf w$ & dust gyrofrequency vector, $\mathbf w=Q_1\mathbf B/(m_1c)$\\
$\Omega_\alpha$, $b_\alpha$ & components of the generalized rotation for
$\bh=\ez$, $\Omega_\alpha=\omega_{B\alpha}+2\Omega_0$,
$b_\alpha=\Omega_\alpha-q\Omega_0$ \eqref{eq:Tz}\\
$\varsigma_\alpha$ & combination $W_{\alpha z}-q\Omega_0$ \eqref{eq:Texp}\\
$s$, $s_{\rm res}$ & field tilt in units of $\Omega_0$ \eqref{eq:wvec}
and its resonant value \eqref{eq:sres}\\
$H_{\rm nl}$, $s_*$ & field at which the nonlinearity becomes
significant and the corresponding tilt \eqref{eq:Hnl}\\[4pt]
\multicolumn{2}{l}{\emph{Geometry and waves}}\\[2pt]
$x$, $y$, $z$ & axes of the local frame (radial, azimuthal,
along $\bm\Omega_0$)\\
$\ex$, $\ey$, $\ez$ & unit vectors of the axes\\
$\mathbf k$, $k$, $\kh$ & wave vector, its magnitude and direction
\eqref{eq:k}\\
$k_x$, $k_z$ & horizontal and vertical components of the wave vector\\
$\theta$ & angle between $\mathbf k$ and the rotation axis\\
$\bm\kappa$ & preferred direction of the wave spectrum\\
$\mathbf v_\alpha$ & deviation of the velocity of species $\alpha$ from
the shear flow\\
$\mathbf E$, $\mathbf E'$ & electric field in the original frame and in
the frame comoving with the shear flow\\
$\psi$ & gravitational potential of the layer\\
$X_\alpha$, $S$ & longitudinal velocity $\mathbf k\mathbf v_\alpha$ and
the sum $\sum_\beta\omega_{G\beta}^2X_\beta$ \eqref{eq:XS}\\
$\tilde n$ & relative density perturbation in the wave\\
$\tilde n_a^2$ & normalization of a layer mode (Sect.~\ref{ssec:stepB})\\
$\mathbf U$ & velocity amplitude of the bodies in the wave,
$\mathbf v_2=\tilde n\mathbf U$ \eqref{eq:U}\\
$\Delta$ & denominator $\omega^2-\varkappa^2$ \eqref{eq:U}\\
$\Phi_1$, $\Phi_2$ & potentials of the forces acting on the dust and on
the bodies in the wave\\
$\bm\delta$, $\chi$ & slip of the dust relative to the bodies and its
potential \eqref{eq:slip}\\
$\hat{\mathcal P}_1$ & projector that enforces
$\mathbf k\bm\delta=0$ \eqref{eq:delta}\\[4pt]
\multicolumn{2}{l}{\emph{Linear response and electrodynamics}}\\[2pt]
$a_\alpha$ & coefficient of the velocity in the equation of motion
\eqref{eq:Lv}\\
$\T_\alpha$, $\T^{(0)}_\alpha$ & response tensor of species $\alpha$ and
the same tensor without shear \eqref{eq:lemma}, \eqref{eq:SM},
\eqref{eq:Texp}\\
$\Delta_\alpha$, $\tilde\Delta_\alpha$ & determinant of the inverse
response tensor \eqref{eq:Delta} and its form for $\bh=\ez$
\eqref{eq:Tz}\\
$\tau_\alpha$, $\mathcal D_\alpha$ & longitudinal response and
dispersion denominator of species $\alpha$ \eqref{eq:tauD}\\
$\chi_\alpha$, $w_\alpha$ & auxiliary quantities for $\bh=\ez$
\eqref{eq:chi}, \eqref{eq:Kz}\\
$\varepsilon_G$ & gravitational ``permittivity'' \eqref{eq:S}\\
$\K$, $\mathbf g$ & vector parameters coupling gravitational and
electric processes \eqref{eq:Kg}\\
$K$, $K_\|$, $\tilde\Omega$, $\tilde\Omega_b$ & scalar coupling
parameters for $\bh=\ez$ \eqref{eq:Kz}, \eqref{eps_z}\\
$K_L$, $\varepsilon_L$ & longitudinal projections of the coupling
parameter and of the permittivity \eqref{eq:KL}, \eqref{eq:BYform}\\
$\hat\Pi_\alpha$ & operator of the response to the electric field
including pressure \eqref{eq:vgen}\\
$\hat\sigma$, $\hat\varepsilon$, $\hat\varepsilon^{(0)}$ & conductivity
and permittivity tensors and the permittivity without self-gravity
\eqref{eq:sigma}, \eqref{eq:eps}\\
$\mathbf g\otimes\K$ & dyadic product,
$(\mathbf g\otimes\K)_{ij}=g_i\mathcal K_j$\\
$\mathbf j$ & current density in the wave\\[4pt]
\multicolumn{2}{l}{\emph{Gyrotropy and helicity}}\\[2pt]
$\mathcal H$, $\mathcal H_\alpha$ & kinetic helicity and helicity of the
waves of species $\alpha$ \eqref{eq:Hplane}, \eqref{eq:H2}\\
$\delta\mathcal H_1$ & dust helicity produced by the magnetic field\\
$\mathcal H_L$ & helicity of Langmuir waves \eqref{eq:HL}\\
$\tau_h^2$ & coefficient relating $\alpha_{yy}$ to the helicity of the
body waves \eqref{eq:aH}\\
$\mathbf u$, $\mathbf b$, $\tau$ & velocity, field fluctuations and
correlation time in turbulent dynamo theory \eqref{eq:SKR}\\[4pt]
\multicolumn{2}{l}{\emph{Mean fields and Ohm's law}}\\[2pt]
$f^{(0)}$, $f^{(1)}$, $f^{(2)}$ & terms of the expansion of a quantity
$f$ in the wave amplitude\\
$\bm\Gamma_\alpha$ & mean particle flux of species $\alpha$
\eqref{eq:jN}\\
$\mathbf j_N$ & second-order mean current \eqref{eq:jN}\\
$\mathbf G_\alpha$, $\mathbf f_\alpha$ & total force per unit volume and
ponderomotive force \eqref{eq:f}\\
$\mathbf P$ & total mean momentum of the two species \eqref{eq:tot}\\
$\bar{\mathbf v}_2$ & mean velocity of the bodies\\
$\gamma$ & growth rate of the mean quantities\\
$\mathbf H$, $\mathbf H_\perp$ & mean (generated) magnetic field and
its horizontal part\\
$\mathbf J$ & mean current, $\mathbf J=(c/4\pi)\nabla\times\mathbf H$\\
$\bm{\mathcal E}_N$ & wave electromotive force \eqref{eq:ohm}\\
$\sigma$, $\eta$ & conductivity and magnetic diffusivity,
$\eta=c^2/(4\pi\sigma)$ \eqref{eq:Dxy}\\
$\sigma_{\rm pl}$, $\sigma_{\rm tot}$ & conductivity of the ambient
plasma and total conductivity\\
$D_x$, $D_y$ & inertial--Coriolis coefficients \eqref{eq:Dxy}\\
$\mathbf E_{HC}$ & sum of the inertial--Coriolis and Hall terms of
Ohm's law \eqref{eq:AB}\\[4pt]
\multicolumn{2}{l}{\emph{Dynamo}}\\[2pt]
$\hat\alpha$, $\alpha_{ij}$ & tensor of the $\alpha$ effect,
$c\,\bm{\mathcal E}_{N\perp}=-\hat\alpha\mathbf H_\perp$\\
$\alpha_{ij}(z,z')$ & kernel of the nonlocal electromotive force in the
layer (Sect.~\ref{ssec:stepC})\\
$\hat a(z)$ & dimensionless profiles $\alpha_{ij}(z)$ \eqref{eq:Rm}\\
$\alpha_z$, $\gamma_z$, $\hat\Lambda$, $\hat M$ & coefficients of the
expansion of the electromotive force in the field \eqref{eq:Egen}\\
$\gamma_{\rm V}(z)$ & coefficient of the dependence of $\alpha_{yy}$ on
the vertical field \eqref{eq:gam}\\
$\alpha^{\rm eff}_{ii}$, $c_{ii}$ & effective coefficient in a tilted
field and coefficient of the cubic correction \eqref{eq:c2}\\
$K_z$, $\lambda$ & wavenumber and growth rate of the mean field\\
$L$ & size of the generation region\\
$N_D$, $\mathcal R$ & dynamo number \eqref{eq:ND} and parameter of the
$\alpha^2$ dynamo \eqref{eq:crit}\\
$R_m$, $R_{m,c}$ & magnetic Reynolds number of the layer \eqref{eq:Rm}
and its critical value\\
$A$, $B$ & poloidal field potential and toroidal field in the
two-dimensional problem \eqref{eq:AB}\\
$a$, $\ell$ & amplitude of the critical mode and coefficient of the
cubic term in its amplitude equation\\[4pt]
\multicolumn{2}{l}{\emph{Stratified layer}}\\[2pt]
$H$ & scale height of the layer, $H=V_{T2}/\Omega_z$\\
$\zeta$ & dimensionless height, $\zeta=z/H$\\
$\mathcal N(\zeta)$ & density profile of the bodies, $\mathcal N(0)=1$
\eqref{eq:phi}\\
$\rho_0$, $\Sigma$ & midplane mass density and surface density of the
layer\\
$g$ & self-gravity parameter, $g=\omega_{G2}^2(0)/\Omega_z^2$\\
$L_n$, $g_{\rm eff}$ & density inhomogeneity scale and effective
gravitational acceleration \eqref{eq:Ln}\\
$E_{0z}$, $\psi_0$ & equilibrium vertical electric field and
gravitational potential \eqref{eq:vert}\\
$Z_b$, $Z_w$ & position of the boundary in the threshold problem and of
the boundary of the computational domain in the slip problem\\
$u_{10}$, $\Delta R$ & drift velocity of the dust relative to the bodies
and distance from the synchronous orbit\\
\end{longtable}
}
\addtocounter{table}{-1}

\section{Introduction}

Space plasma usually contains, in addition to electrons and ions,
charged macroscopic particles whose sizes range from fractions of a
micron to meters. Such a medium is called a dusty plasma
\cite{G89,MR94,Ve00,ShM02}. Let two identical particles have charge $Q$
and mass $m$. The ratio of the electric and gravitational forces between
them is $Q^2/(Gm^2)=(\omega_p/\omega_G)^2$, where $\omega_p$ and
$\omega_G$ are the plasma and Jeans frequencies \cite{BSY95}. For
electrons, ions and fine dust this ratio is huge, and gravity can be
neglected. For bodies of centimeter size and larger it is of order
unity or small. A medium that contains particles of both types at the
same time was called a self-gravitating plasma in
\cite{BY85,BY87,BSY95}. The heavy particles in it interact mainly
through gravity, while the light particles interact mainly
electrically. The coupling of the two subsystems produces new branches
of oscillations and modifies the conditions of the Jeans instability
\cite{BSY95,PAD94,VY02,YVG02}. Examples of such media are dense
planetary rings, where meter-sized bodies form a self-gravitating layer
and the fine dust is charged \cite{G89,BSY95}, and the dust
layers of protoplanetary and circumplanetary disks. These media rotate
nonuniformly (differentially), are stratified across the disk plane and
are immersed in the magnetic field of the central body. The question
arises whether such a medium can amplify a large-scale (mean) magnetic
field by itself.

The theory of the mean-field turbulent dynamo
\cite{P55,SKR66,VZ72,M78,KR80,ZRS83} shows that in a conducting fluid
small-scale motions $\mathbf u$ and the field fluctuations $\mathbf b$
they produce generate a mean electromotive force (EMF)
$\langle\mathbf u\times\mathbf b\rangle=\alpha\mathbf B-\beta\nabla\times
\mathbf B$. For isotropic turbulence with correlation time $\tau$ the
coefficients $\alpha$ and $\beta$ are \cite{SKR66,KR80}
\begin{equation}
\alpha=-\frac{\tau}{3}\,\langle\mathbf u\cdot\nabla\times\mathbf u\rangle,
\qquad \beta=\frac{\tau}{3}\,\langle u^2\rangle .
\label{eq:SKR}
\end{equation}
The coefficient $\alpha$ is a pseudoscalar. It is nonzero only for
turbulence that is not invariant under reflections (gyrotropic, or
helical turbulence). The kinetic helicity
$\mathcal H=\langle\mathbf u\cdot\nabla\times\mathbf u\rangle$ serves as
a measure of gyrotropy. Helicity is produced by the Coriolis force in a
rotating inhomogeneous medium. Rising and sinking fluid elements are
twisted in opposite directions (Parker's cyclonic convection
\cite{P55}), and
$\alpha\sim-\tau^2\langle u^2\rangle\,\bm\Omega\cdot\nabla\ln(\rho u)$
\cite{KR80}. Plane motions do not generate a field \cite{Z56,M78}.

Waves can also be a source of helicity. Examples are random inertial
waves in a rotating fluid \cite{M70}, waves in a rotating stratified
medium \cite{WDS80}, internal waves in an accretion disk \cite{VJD90}
and helical waves in planetary interiors \cite{DR15}. In self-gravitating
gaseous disks a dynamo sustained by spiral waves of the gravitational
instability has been found numerically \cite{RL18,RL19,BL22}. In all
these cases the $\alpha$ effect is kinematic. The coefficient $\alpha$
does not depend on the field, the equation for the mean field is linear,
and the conductivity enters only through diffusion.

A plasma has a generation mechanism of its own. It was shown in
\cite{V74,V76} that Langmuir oscillations in a weak magnetic field are
gyrotropic. The gyrotropy is produced by the field itself (a
pseudovector) if the oscillation spectrum has a preferred direction,
for example the direction of a beam. In this case the coefficient
$\alpha\propto(\bm\kappa\bm\omega_e)/\sigma$ is proportional to the
field, the generation equation is nonlinear, the field grows
explosively, and the threshold depends on the initial field. Following
the terminology of the review \cite{V76}, where such processes are
called plasma mechanisms of field restructuring, we use the term plasma
dynamo for the generation of a mean field in which the EMF is produced
by the nonlinear current of a charged component in the wave field
rather than by the induction of the field by a moving conducting fluid.

In dusty plasmas, field generation has been considered for streams of
charged dust \cite{Sh07,HS08}. The role of charged dust as a current
carrier has been studied for protoplanetary disks \cite{W07,B11}. To
our knowledge, field generation by the waves of a self-gravitating
plasma, in which the wave is carried by the heavy particles and the
current by the light ones, has not been investigated. The present paper
is devoted to field generation by the eigenwaves of such a medium. Both
causes of gyrotropy act in it. The Coriolis force acts on the bodies,
as in hydrodynamics, and the Lorentz force acts on the dust. We
therefore first calculate the wave helicity of each component and only
then the EMF.

We consider the Bliokh--Yaroshenko model \cite{BY87}, which contains two
charged components, fine dust and large bodies, coupled by the
quasineutrality condition. We add to it nonuniform rotation and shear,
dust--body collisions, vertical stratification and a magnetic field of
arbitrary direction. The linear response and the mean fluxes are found
without expansion in the ratios of the gyrofrequency, the rotation
frequency and the collision frequency. Simplifications are made only
at the end and separately for each component.

The main results of the paper are as follows.
\begin{enumerate}
\item We find the exact linear response, the coupling parameter $\K$
and the tensors $\hat\sigma$, $\hat\varepsilon$ for arbitrary rotation,
shear, friction and field direction. In the limiting cases they reduce
to the formulas of \cite{BY87,BSY95}.
\item We calculate the wave helicity. For the bodies it is
hydrodynamic and is produced by rotation, whereas for the dust it is
produced by the magnetic field. The turbulent and plasma $\alpha$
effects are compared.
\item We obtain the exact solution for the mean fluxes (the nonlinear
current) and a generalized Ohm's law for dust and bodies.
\item We derive a closed formula for the EMF of the body waves in a
homogeneous medium. We establish the relation
$\alpha_{yy}=-\nu_{12}\tau_h^2\mathcal H_2$ with the helicity of the
body waves and show that the $\alpha$ effect does not depend on
$Q_2/(m_2\sqrt G)$.
\item We show that generation is possible in a homogeneous medium if
the waves have a preferred direction of propagation and in a
stratified layer, where the odd profile $\alpha_{ij}(z)$ is derived
without assumptions about the spectrum. The generation threshold is
found for layers with weak and strong self-gravity.
\item We find the EMF in the layer for the case when the generated
horizontal field tilts the total field away from the rotation axis. We
show that the EMF is odd in the horizontal field, so that the first
nonlinear correction is cubic. The nonlinearity becomes significant at
the field for which the natural (magneto-epicyclic) frequency of the
dust, which increases with the horizontal field, reaches the wave
frequency.
\item We obtain a criterion for mean-field generation and formulate
the applicability conditions of the model, which are tested on the
example of dense planetary rings.
\end{enumerate}

The paper is organized as follows. Section~\ref{sec:model} formulates
the model and the basic equations. In Sect.~\ref{sec:linear} we
develop the linear theory, namely the exact response of a single
component, the coupling parameters, the velocities of the components
and the conductivity and permittivity tensors. In
Sect.~\ref{sec:hel} we calculate the wave helicity and compare the
turbulent and plasma $\alpha$ effects. In Sect.~\ref{sec:mean} we find
the second-order mean fluxes and derive Ohm's law and the induction
equation. In Sect.~\ref{sec:homog} we calculate the wave EMF in a
homogeneous medium. In Sect.~\ref{sec:layer} it is found for a
stratified layer, where the generation threshold is also determined.
Section~\ref{sec:nl} is devoted to the nonlinear EMF, and
Sect.~\ref{sec:est} to the generation criterion, the applicability
conditions of the model and possible applications. The conclusions are
collected in Sect.~\ref{sec:concl}. Appendix~\ref{app:block} gives the
exact solution with mutual drag of the components, and
Appendix~\ref{app:codes} describes the numerical calculations and
checks. The main notation is collected in the Nomenclature before the
Introduction.

\section{Model and basic equations}\label{sec:model}

In this section we describe the composition of the plasma and introduce
the criterion that divides its components into ``electric'' and
``gravitating'' ones (Sect.~\ref{ssec:species}). We then introduce a
local rotating frame and the generalized rotation vector, which
combines the Coriolis and Lorentz forces (Sect.~\ref{ssec:frame}).
After that we write the two-fluid hydrodynamic equations with
self-gravity and friction (Sect.~\ref{ssec:eqs}), determine the
equilibrium state of the layer (Sect.~\ref{ssec:equil}) and linearize
the equations (Sect.~\ref{ssec:lin}). The section ends with a
discussion of the limitations of the model (Sect.~\ref{ssec:neglect}).

\subsection{Composition of the medium and classification of the
components}\label{ssec:species}

We take as a basis the self-gravitating plasma model of Bliokh and
Yaroshenko \cite{BY87}, in which charged macroparticles interact both
electrically and gravitationally. We restrict ourselves to two species
$\alpha=1,2$ with masses $m_1\ll m_2$, charges $Q_\alpha$, number
densities $n_\alpha$ and thermal velocities $V_{T\alpha}$. The first
species is fine dust of radius $r_1\sim0.1$--$10$~$\mu$m. Its charge
$Q_1=r_1\varphi_1$ is determined by the surface potential, which in
space conditions is $|\varphi_1|\sim1$--$10$~V \cite{BY87}. The second
species consists of large bodies of radius $r_2$ from centimeters to
meters. For them the role of the thermal velocity is played by the
velocity dispersion $V_{T2}$. Practically all the mass is contained in
the bodies, $\rho_1/\rho_2=m_1n_1/(m_2n_2)\ll1$. This inequality gives
the main small parameter of the problem. It will allow us in
Sects.~\ref{sec:homog} and \ref{sec:layer} to assume that the wave is
carried by the bodies and that the dust only responds to it.

For each species we introduce the plasma, Jeans and gyro frequencies
\begin{equation}
\omega_{p\alpha}^2=\frac{4\pi Q_\alpha^2n_\alpha}{m_\alpha},\qquad
\omega_{G\alpha}^2=4\pi Gm_\alpha n_\alpha,\qquad
\omega_{B\alpha}=\frac{Q_\alpha B}{m_\alpha c},
\label{eq:freqs}
\end{equation}
where $\omega_{B\alpha}$ and the product
$\omega_{p\alpha}\omega_{G\alpha}=4\pi\sqrt G\,Q_\alpha n_\alpha$ are
taken with the sign of the charge. The ratio
\begin{equation}
\frac{\omega_{p\alpha}}{\omega_{G\alpha}}=\frac{|Q_\alpha|}{m_\alpha\sqrt G}
\label{eq:qm}
\end{equation}
shows which interaction dominates for a given species
\cite[pp.~88--89]{BSY95}. For the dust $\omega_{p1}\gg\omega_{G1}$, and
its dynamics is governed by electric forces. For the bodies, on the
contrary, $\omega_{G2}\gg\omega_{p2}$, and they behave as gravitating
matter. A medium containing species of both types is a self-gravitating
plasma in the sense of \cite{BY87,BSY95}. The intermediate case
$Q_\alpha/m_\alpha\sim\sqrt G$, when the electric repulsion of
identical particles compensates their attraction
\cite[pp.~95--96]{BSY95}, is not excluded in the general formulas. The
particle charges are assumed constant.

As in \cite{BY87}, the medium as a whole is electrically neutral, and
the charge of the dust is compensated by the charge of the bodies,
\begin{equation}
Q_1n_1^{(0)}+Q_2n_2^{(0)}=0,\qquad\text{i.e.}\qquad
\omega_{p1}\omega_{G1}+\omega_{p2}\omega_{G2}=0 .
\label{eq:qn}
\end{equation}
The ambient electron--ion plasma is not included in the model. The
conditions under which this is admissible are discussed in
Sect.~\ref{ssec:neglect}.

\subsection{Local frame, rotation and field}\label{ssec:frame}

Nonuniform rotation is conveniently described locally. Consider a
patch of the layer at distance $R_0$ from the central body in a frame
rotating with angular velocity $\Omega_0=\Omega(R_0)$ (the shearing
sheet approximation \cite{GLB65}). The $x$ axis points radially, the
$y$ axis points in the direction of rotation and the $z$ axis is along
$\bm\Omega_0=\Omega_0\ez$. In this frame the gravity of the central
body and the centrifugal force reduce to the tidal potential
\begin{equation}
\Phi_t=-q\Omega_0^2x^2+\tfrac12\Omega_z^2z^2,\qquad
q=-\frac{d\ln\Omega}{d\ln R},
\label{eq:tidal}
\end{equation}
where $q=3/2$, $\Omega_z=\Omega_0$ for Keplerian rotation and $q=0$
for solid-body rotation. The parameter $q$ measures the nonuniformity of
the rotation. All formulas below are derived for arbitrary $q$, which
makes it possible to separate the effects of rotation from those of
shear. The equilibrium motion of matter in this frame is the plane
shear flow
\begin{equation}
\mathbf U_0=-q\Omega_0x\,\ey .
\label{eq:U0}
\end{equation}
The total particle velocity is written as $\mathbf U_0+\mathbf
v_\alpha$, so that $\mathbf v_\alpha$ describes the deviation from
circular motion.

The magnetic field $\mathbf B=B\bh$ has an arbitrary direction
$\bh=(b_x,b_y,b_z)$. It may be understood either as the field of the
central body (aligned with the rotation axis or inclined to it) or as
the total mean field, which includes the generated part
(Sect.~\ref{sec:nl}). The scale of field variation is assumed to be much
larger than the layer thickness and the wavelength, so the field is
locally uniform. A special case arises when the field is inclined and
the central body rotates nonsynchronously with the layer. Then the
inclined field component rotates in the frame of the layer with the
synodic frequency. This case is discussed in Sect.~\ref{sec:est}.

The generalized rotation vector of a component plays a central role in
what follows,
\begin{equation}
\mathbf W_\alpha=2\bm\Omega_0+\omega_{B\alpha}\bh .
\label{eq:W}
\end{equation}
It arises because the Coriolis and Lorentz forces acting on the
velocity perturbation have the same structure and add up,
$2\,\mathbf v_\alpha\times\bm\Omega_0+(Q_\alpha/m_\alpha c)\,
\mathbf v_\alpha\times\mathbf B=\mathbf v_\alpha\times\mathbf W_\alpha$.
Thus rotation and field enter the equations of motion only through the
combination $\mathbf W_\alpha$, and the problem of a magnetized rotating
component reduces to the problem of motion in a single effective
``field''. This vector differs substantially for the two species.
Quasineutrality \eqref{eq:qn} gives
$\omega_{B2}=-(\rho_1/\rho_2)\omega_{B1}$, hence
$|\omega_{B2}|\ll|\omega_{B1}|$, and for $|\omega_{B1}|\lesssim\Omega_0$
we have $\mathbf W_2=2\bm\Omega_0$ to high accuracy. In other words,
the magnetic field has practically no effect on the motion of the
bodies. For the dust, on the contrary, the vector $\mathbf W_1$ is
inclined to the rotation axis if $\bh\neq\ez$.

\subsection{Basic equations}\label{ssec:eqs}

Each component is described by the continuity equation and the equation
of motion of a fluid with isotropic pressure,
\begin{equation}
\frac{\partial n_\alpha}{\partial t}+(\mathbf U_0\cdot\nabla)n_\alpha
+\nabla\cdot(n_\alpha\mathbf v_\alpha)=0,
\label{eq:cont}
\end{equation}
\begin{equation}
\begin{aligned}
\Big[\frac{\partial}{\partial t}+(\mathbf U_0\cdot\nabla)
+(\mathbf v_\alpha\cdot\nabla)\Big]\mathbf v_\alpha
={}&\frac{Q_\alpha}{m_\alpha}\mathbf E'+\mathbf v_\alpha\times\mathbf
W_\alpha+q\Omega_0v_{\alpha x}\ey
-\frac{V_{T\alpha}^2}{n_\alpha}\nabla n_\alpha-\nabla\psi
-\Omega_z^2z\,\ez\\
&-\nu_{\alpha\beta}\frac{n_\beta}{n_\beta^{(0)}}(\mathbf v_\alpha-\mathbf
v_\beta),\qquad \beta\neq\alpha .
\end{aligned}
\label{eq:mom}
\end{equation}
Here $\mathbf E'=\mathbf E+\mathbf U_0\times\mathbf B/c$ is the electric
field in the frame comoving with the shear flow. The radial part of the
tidal force and the Coriolis force acting on the flow \eqref{eq:U0}
cancel each other and do not enter \eqref{eq:mom}. The term
$q\Omega_0v_{\alpha x}\ey=-(\mathbf v_\alpha\cdot\nabla)\mathbf U_0$
describes advection of the perturbation by the shear. Compared with
\cite{BY87}, Eq.~\eqref{eq:mom} includes the Coriolis force (as part of
$\mathbf W_\alpha$), the shear term, the vertical tidal force and
friction.

The last term in \eqref{eq:mom} describes dust--body collisions. The
factor $n_\beta/n_\beta^{(0)}$ takes into account that the collision
frequency of particles of species $\alpha$ is proportional to the
number density of species $\beta$ with which they collide. At second
order in perturbation theory this gives rise to an additional force
that is absent in an electron--ion plasma (Sect.~\ref{sec:vain}). Since
friction is an internal force, the total momentum is conserved in
collisions, and the frequencies $\nu_{12}$ and $\nu_{21}$ are related by
\begin{equation}
m_1n_1^{(0)}\nu_{12}=m_2n_2^{(0)}\nu_{21},\qquad
\frac{\nu_{21}}{\nu_{12}}=\frac{\rho_1}{\rho_2}\ll1 .
\label{eq:nucons}
\end{equation}
Thus the dust is efficiently decelerated by the bodies, whereas the
back reaction of the dust on the bodies is small in the parameter
$\rho_1/\rho_2$. In a dense layer of optical depth $\tau_{\rm opt}$ a
dust grain crosses the layer twice per orbital period, and
$\nu_{12}\sim\tau_{\rm opt}\Omega_0$.

The system is closed by the equations for the gravitational potential
of the layer and for the electromagnetic field,
\begin{equation}
\nabla^2\psi=4\pi G\sum_\alpha m_\alpha n_\alpha,\qquad
\nabla\cdot\mathbf E=4\pi\sum_\alpha Q_\alpha n_\alpha,
\label{eq:poisson}
\end{equation}
\begin{equation}
\nabla\times\mathbf B=\frac{4\pi}{c}\mathbf j+\frac1c\frac{\partial
\mathbf E}{\partial t},\qquad
\mathbf j=\sum_\alpha Q_\alpha n_\alpha\mathbf v_\alpha,\qquad
\frac{\partial\mathbf B}{\partial t}=-c\nabla\times\mathbf E'
+\nabla\times(\mathbf U_0\times\mathbf B).
\label{eq:maxwell}
\end{equation}
The last term in Faraday's law describes the stretching of the field by
the shear flow (the $\Omega$ effect).

\subsection{Equilibrium}\label{ssec:equil}

The unperturbed state is a plane layer in which $\mathbf v_\alpha=0$
and all quantities depend only on $z$. The vertical force balance for
each component and the Poisson equation read
\begin{equation}
V_{T\alpha}^2\frac{d\ln n_\alpha^{(0)}}{dz}=\frac{Q_\alpha}{m_\alpha}
E_{0z}-\frac{d\psi_0}{dz}-\Omega_z^2z,\qquad
\frac{d^2\psi_0}{dz^2}=4\pi G\sum_\alpha m_\alpha n_\alpha^{(0)} .
\label{eq:vert}
\end{equation}
For the bodies the electric force is small, and their profile is
determined by the tide, self-gravity and velocity dispersion. The
quasineutrality condition \eqref{eq:qn}, satisfied at every point,
requires $n_1^{(0)}(z)\propto n_2^{(0)}(z)$. The ambipolar field
$E_{0z}$ needed for this is established by itself and adjusts the dust
profile to the profile of the bodies. The self-gravity of the layer is
conveniently characterized by the dimensionless parameter
$g=\omega_{G2}^2(0)/\Omega_z^2$. For $g\to0$ the density profile is
Gaussian, and for $g\to\infty$ it becomes the Spitzer profile. The
vertical structure is considered in detail in Sect.~\ref{sec:layer}.

Horizontal equilibrium requires that the Lorentz force associated with
the shear flow be balanced by the electric field, $\mathbf E'_0=0$, i.e.
$\mathbf E_0=-\mathbf U_0\times\mathbf B/c$. Such a field is potential
only if $b_x=0$. In this case $\mathbf E_0=(q\Omega_0xB_z/c)\ex$, and
the equilibrium is exact. If $b_x\neq0$, the shear winds up the radial
field component, $\partial B_y/\partial t=-q\Omega_0B_x$. This is the
$\Omega$ effect described by the last term of \eqref{eq:maxwell}. For
the external field in a weakly conducting layer ($R_m\ll1$) the winding
is suppressed by diffusion, and the field is set by the central body.
For the generated field the winding is described by the mean-field
induction equation and is part of the dynamo mechanism itself. In both
cases the field varies slowly compared with the waves if
$q\Omega_0|b_x|\ll|\omega|$ or $R_m\ll1$, and only the instantaneous
direction $\bh$ enters the linear response (Sect.~\ref{sec:linear}).

\subsection{Linearization and scale separation}\label{ssec:lin}

The theory is based on scale separation. Small-scale perturbations
(waves) have frequency $\omega$ and wave vector $\mathbf k$, whereas the
mean fields vary on a horizontal scale $L\gg k^{-1}$ and on a time
scale $\gamma^{-1}\gg|\omega|^{-1}$. The perturbations are taken to be
axisymmetric, $\partial/\partial y=0$. In a shear flow only for such
perturbations does the wavenumber not change with time, so that an
expansion in plane waves is possible. The vector $\mathbf k=k\kh$ then
lies in the $xz$ plane,
\begin{equation}
\kh=(\sin\theta,0,\cos\theta),
\label{eq:k}
\end{equation}
where $\theta$ is the angle between $\mathbf k$ and the rotation axis.
For $\bh=\ez$ it coincides with the angle between $\mathbf k$ and the
field, as in \cite{BY87}.

In the linear theory (Sect.~\ref{sec:linear}) the layer is assumed
homogeneous, which is justified for waves that are short compared with
its thickness ($kH\gg1$, where $H$ is the scale height of the layer).
The perturbations are then proportional to
$\exp i(\omega t-\mathbf k\mathbf r)$ \cite{BY87}. The opposite case
$kH\sim1$, in which the vertical structure of the wave has to be found
from the equations, is considered in Sect.~\ref{sec:layer}.

Linearization of the continuity and Poisson equations
\eqref{eq:cont}, \eqref{eq:poisson} expresses the perturbations of
density and gravitational potential through the longitudinal velocity,
\begin{equation}
\frac{n_\alpha}{n_\alpha^{(0)}}=\frac{\mathbf k\mathbf v_\alpha}{\omega}
\equiv\frac{X_\alpha}{\omega},\qquad
\psi=-\frac{S}{k^2\omega},\qquad S\equiv\sum_\beta\omega_{G\beta}^2X_\beta,
\label{eq:XS}
\end{equation}
and the equation of motion \eqref{eq:mom} becomes
\begin{equation}
i\omega\mathbf v_\alpha=\frac{Q_\alpha}{m_\alpha}\mathbf E
+\mathbf v_\alpha\times\mathbf W_\alpha+q\Omega_0v_{\alpha x}\ey
+\frac{i\mathbf k}{\omega}\Big(V_{T\alpha}^2X_\alpha-\frac{S}{k^2}\Big)
-\nu_{\alpha\beta}(\mathbf v_\alpha-\mathbf v_\beta).
\label{eq:linmom}
\end{equation}
The prime on $\mathbf E$ is omitted below. Equation \eqref{eq:linmom}
is the starting point of the linear theory. Its left-hand side together
with the rotation, shear and friction terms defines the operator that
is inverted exactly in Sect.~\ref{sec:linear}.

\subsection{Limitations of the model}\label{ssec:neglect}

Before turning to the solution, we list explicitly what the model does
not contain. The corresponding effects are collected in
Table~\ref{tab:neglect} together with the conditions under which they
are small. The first two are the most important. These are the presence
of an ambient electron--ion plasma, which can screen the dust charge,
and the relative drift of dust and bodies away from the synchronous
orbit. For specific objects all the conditions are checked in
Sect.~\ref{sec:est}.

\begin{table}[!htbp]
\centering\small
\caption{Effects not included in the model and the conditions for their
smallness.}
\label{tab:neglect}
\begin{tabular}{L{4.0cm}L{5.0cm}L{5.7cm}}
\toprule
Effect & Condition of smallness & Comment\\
\midrule
Ambient electron--ion plasma & dust charge dominates,
$P=|Q_1|n_1/(en_e)\gg1$ & for $P\lesssim1$ the plasma screens the dust
charge, and the quasineutral coupling of dust and bodies weakens. The
generation criterion $\alpha L/\eta$ is not changed by the plasma
(Sects.~\ref{sec:ohm} and \ref{sec:est})\\
Dust drift in the corotation field & vicinity of the synchronous orbit,
$|\Delta R|\ll|\omega|/(k|\omega_{B1}|)$ & outside it the dust drifts
relative to the bodies, and the frequency in the dust response is
shifted by $\mathbf k\cdot\mathbf u_{10}$\\
Dust charge variation & charging frequency much larger than
$|\omega|$ & otherwise the effective dust pressure changes
\cite[Sect.~3.2]{BSY95}\\
Absorption of dust by bodies & dust lifetime much longer than
$|\omega|^{-1}$ & if grains stick, collisions act as a sink of dust and
not only as friction. A steady dust density then requires a dust source
(ejection in collisions of bodies, meteoroid bombardment)\\
Viscosity of the bodies & $\nu_vk^2\ll|\omega|$ & for a layer of optical
depth $\tau_{\rm opt}$ the viscosity is
$\nu_v\simeq0.5\,V_{T2}^2\tau_{\rm opt}/[\Omega_0(1+\tau_{\rm opt}^2)]$
\cite{GT78}, whence $\nu_vk^2/\Omega_0\lesssim0.25(kH)^2\approx0.06$--$0.2$
for $kH=0.5$--$0.85$ ($H=V_{T2}/\Omega_z$), i.e. wave damping is weak.
The wave amplitude is assumed to be given\\
Non-axisymmetric perturbations & $k_y=0$ & self-gravity wakes in dense
disks \cite{Col07,Hed07} are not included\\
Field inhomogeneity and orbit curvature & $kR_0\gg1$ & satisfied with a
large margin in thin disks\\
Displacement current in the mean equations & $\gamma\ll\omega_{p1}$ & the
displacement current is retained in the linear theory\\
Kinetic effects & epicyclic and Larmor radii much smaller than $k^{-1}$
& the velocity dispersion of the bodies is described by a pressure\\
Self-gravity of the dust & $\omega_{G1}^2\ll\omega_{G2}^2$ &
$\omega_{G1}^2/\omega_{G2}^2=\rho_1/\rho_2$\\
\bottomrule
\end{tabular}
\end{table}

\section{Linear theory}\label{sec:linear}

In this section we construct the linear electrodynamics of a
homogeneous self-gravitating plasma with rotation, shear, friction and a
field of arbitrary direction. First the response of a single component
to a given force is found exactly, without expansion in the ratios of
the characteristic frequencies (Sects.~\ref{sec:T} and
\ref{ssec:Tlimits}). Self-gravity is then included. It couples the
components to each other and to the electric field through the vector
coupling parameter (Sect.~\ref{sec:K}). Finally, we calculate the
velocities of the components (Sect.~\ref{sec:v}) and the conductivity
and permittivity tensors (Sect.~\ref{sec:eps}). At each step the results
are compared with those of Bliokh and Yaroshenko \cite{BY87,BSY95},
which are recovered as the limiting case $\Omega_0=\nu=0$. The response
tensor found here is used in all subsequent sections, for the wave
helicity as well as for the mean fluxes and the EMF.

\subsection{Response of a single component: exact solution}\label{sec:T}

All linear quantities are expressed through the response of a component
to a force that may be regarded as given at the moment. We collect on
the right-hand side of \eqref{eq:linmom} the electric force, pressure,
self-gravity and drag by the other component,
$\mathbf F_\alpha=(Q_\alpha/m_\alpha)\mathbf E+(i\mathbf k/\omega)
(V_{T\alpha}^2X_\alpha-S/k^2)+\nu_{\alpha\beta}\mathbf v_\beta$, and keep
on the left-hand side inertia, the component's own friction, the
generalized rotation and the shear,
\begin{equation}
a_\alpha\mathbf v_\alpha-\mathbf v_\alpha\times\mathbf W_\alpha
-q\Omega_0v_{\alpha x}\ey=\mathbf F_\alpha,\qquad
a_\alpha=i\omega+\nu_{\alpha\beta}\equiv i\tilde\omega_\alpha,\qquad
\tilde\omega_\alpha=\omega-i\nu_{\alpha\beta}.
\label{eq:Lv}
\end{equation}
If the shear term is dropped, we obtain an equation of the form
$a\mathbf p+b[\mathbf p\times\hat{\mathbf h}]=\mathbf c$ with
$b=-|\mathbf W_\alpha|$, $\hat{\mathbf h}=\mathbf W_\alpha/|\mathbf
W_\alpha|$, which is well known in the theory of magnetoactive plasma.
Its solution is \cite{G70}
\begin{equation}
\mathbf p=\frac{a}{a^2+b^2}\Big(\mathbf c-\frac ba[\mathbf
c\times\hat{\mathbf h}]+\frac{b^2}{a^2}\hat{\mathbf h}(\hat{\mathbf
h}\cdot\mathbf c)\Big)
\;\Longrightarrow\;
\T^{(0)}_\alpha\mathbf c=\frac{a_\alpha^2\mathbf c+a_\alpha(\mathbf
c\times\mathbf W_\alpha)+\mathbf W_\alpha(\mathbf W_\alpha\cdot\mathbf
c)}{a_\alpha(a_\alpha^2+W_\alpha^2)} .
\label{eq:lemma}
\end{equation}
This formula describes three components of the motion, namely along the
force, across the force and the axis $\mathbf W_\alpha$ (drift), and
along $\mathbf W_\alpha$.

Shear destroys this simple structure, but only minimally. The term
$-q\Omega_0\ey(\ex\cdot\mathbf v)$ is a rank-one correction to the
operator on the left-hand side. The inverse of an operator with such a
correction is given by the Sherman--Morrison formula \cite{SM50,GVL13}.
If the matrix $\hat A$ is invertible, then
\begin{equation}
(\hat A+\mathbf u\,\mathbf v^{\rm T})^{-1}=\hat A^{-1}-
\frac{\hat A^{-1}\mathbf u\,\mathbf v^{\rm T}\hat A^{-1}}
{1+\mathbf v^{\rm T}\hat A^{-1}\mathbf u},
\qquad 1+\mathbf v^{\rm T}\hat A^{-1}\mathbf u\neq0 .
\label{eq:SMgen}
\end{equation}
In our case $\hat A^{-1}=\T^{(0)}_\alpha$ is the response without
shear given by the lemma \eqref{eq:lemma}, and $\mathbf u=-q\Omega_0\ey$,
$\mathbf v=\ex$. The complete solution is therefore
\begin{equation}
\mathbf v_\alpha=\T_\alpha\mathbf F_\alpha,\qquad
\T_\alpha=\T^{(0)}_\alpha+\frac{q\Omega_0\,(\T^{(0)}_\alpha\ey)
(\ex\T^{(0)}_\alpha)}{1-q\Omega_0\,\ex\T^{(0)}_\alpha\ey} .
\label{eq:SM}
\end{equation}
In components this gives the explicit response tensor
\begin{equation}
\T_\alpha=\frac{1}{\Delta_\alpha}
\begin{pmatrix}
a^2+W_x^2 & aW_z+W_xW_y & W_xW_z-aW_y\\
W_xW_y-a\varsigma & a^2+W_y^2 & aW_x+\varsigma W_y\\
\varsigma W_x+aW_y & W_yW_z-aW_x & a^2+\varsigma W_z
\end{pmatrix},
\qquad \varsigma=W_z-q\Omega_0,
\label{eq:Texp}
\end{equation}
\begin{equation}
\Delta_\alpha=\det\big(\T_\alpha^{-1}\big)
=a\,(a^2+W^2-q\Omega_0W_z)-q\Omega_0W_xW_y ,
\label{eq:Delta}
\end{equation}
where the index $\alpha$ on $a$, $W_i$, $\varsigma$ is omitted. Formulas
\eqref{eq:SM}--\eqref{eq:Delta} are exact for any $\omega$,
$\nu_{\alpha\beta}$, $\Omega_0$, $q$, $\omega_{B\alpha}$ and any field
direction and require no expansion in the ratios of these frequencies.
This is essential, since under the conditions of interest the wave
frequency, the rotation frequency and the dust collision frequency are
of the same order, and the gyrofrequency of fine dust may be comparable
with them.

\subsection{Limiting cases and physical meaning}\label{ssec:Tlimits}

To understand the content of the tensor \eqref{eq:Texp}, we consider its
limiting cases. They show how known results are generalized when
rotation, shear and friction are included, and at the same time serve
as a check.

\paragraph{Field along the rotation axis.} Let $\bh=\ez$. Then
$W_x=W_y=0$, $W_z=\Omega_\alpha\equiv\omega_{B\alpha}+2\Omega_0$,
$\varsigma=b_\alpha\equiv\Omega_\alpha-q\Omega_0$, and the tensor
\eqref{eq:Texp} becomes
\begin{equation}
\T_\alpha=\frac{1}{\tilde\Delta_\alpha}
\begin{pmatrix}
-i\tilde\omega_\alpha & -\Omega_\alpha & 0\\
b_\alpha & -i\tilde\omega_\alpha & 0\\
0&0&-i\tilde\Delta_\alpha/\tilde\omega_\alpha
\end{pmatrix},
\qquad
\tilde\Delta_\alpha=\tilde\omega_\alpha^2-\omega_{q\alpha}^2,\qquad
\omega_{q\alpha}^2=\Omega_\alpha b_\alpha .
\label{eq:Tz}
\end{equation}
For $\Omega_0=\nu=0$ this is the solution of system (15) of \cite{BY87}
without the gravitational term. The comparison shows that the
generalization reduces to three substitutions. First,
$\omega\to\tilde\omega_\alpha$ in the inertial terms, which is how
collisions enter (the continuity equation retains $\omega$). Second,
$\omega_{B\alpha}\to\Omega_\alpha$, since the Coriolis force adds to the
Lorentz force. Third, an asymmetry $T_{xy}\ne-T_{yx}$ appears, which is
introduced by the shear.

Accordingly, the gyroresonance $\omega=\omega_{B\alpha}$ is replaced by
the resonance $\tilde\omega_\alpha=\omega_{q\alpha}$, where
\begin{equation}
\omega_{q\alpha}^2=W_{\alpha z}\varsigma_\alpha
=(2\Omega_0+\omega_{B\alpha}b_z)(2\Omega_0+\omega_{B\alpha}b_z-q\Omega_0).
\label{eq:wq}
\end{equation}
We call $\omega_{q\alpha}$ the \emph{magneto-epicyclic frequency} of
species $\alpha$. It is the frequency of free oscillations of a charged
particle in a nonuniformly rotating medium, in which the epicyclic
motion caused by rotation and shear is combined with Larmor gyration in
the vertical field component. It has two obvious limits. For neutral
matter ($\omega_{B\alpha}=0$) $\omega_q^2=2(2-q)\Omega_0^2=\varkappa^2$,
i.e. $\omega_q$ coincides with the epicyclic frequency. Without
rotation ($\Omega_0=0$) $\omega_q=|\omega_{B\alpha}|$, i.e. $\omega_q$
coincides with the gyrofrequency. For $0<W_{\alpha z}<q\Omega_0$ the
quantity $\omega_{q\alpha}^2$ is negative. This corresponds to the
radial instability of a charged particle (Sect.~\ref{ssec:vlimits}).

\paragraph{Solid-body rotation.} For $q=0$ the Sherman--Morrison
correction vanishes, $\T_\alpha=\T^{(0)}_\alpha$, and the lemma
\eqref{eq:lemma} gives the response of a magnetized plasma \cite{G70}
with the gyrofrequency replaced by the vector $\mathbf W_\alpha$.

\paragraph{Resonance.} The eigenoscillations of a component are
determined by the condition $\Delta_\alpha=0$. For $a=i\tilde\omega$ it
gives
\begin{equation}
\tilde\omega_\alpha^2=W_\alpha^2-q\Omega_0W_{\alpha z}
+\frac{iq\Omega_0W_{\alpha x}W_{\alpha y}}{\tilde\omega_\alpha} .
\label{eq:res}
\end{equation}
For $W_xW_y=0$ this yields
$\tilde\omega_\alpha^2=\omega_{q\alpha}^2+W_{\alpha\perp}^2$. A tilt of
the field raises the natural frequency of the particle, since the
transverse component $\mathbf W_{\alpha\perp}$ adds in quadrature to
the magneto-epicyclic frequency \eqref{eq:wq}. The magneto-epicyclic
resonance of the dust will turn out to be the key to the field
dependence of the EMF (Sects.~\ref{sec:homog} and \ref{sec:nl}).

\paragraph{Collisional and magnetized limits.} If friction and inertia
dominate over rotation, $|a_\alpha|\gg|\mathbf W_\alpha|$, the response
is isotropic, $\T_\alpha\approx a_\alpha^{-1}$. In the opposite case
$|a_\alpha|\ll|\mathbf W_\alpha|$ we obtain from \eqref{eq:lemma}
\begin{equation}
\T^{(0)}_\alpha\mathbf c\simeq\frac{\mathbf c\times\mathbf W_\alpha}
{W_\alpha^2}+\frac{\mathbf W_\alpha(\mathbf W_\alpha\cdot\mathbf c)}
{a_\alpha W_\alpha^2} .
\label{eq:magn}
\end{equation}
The first term describes the drift across $\mathbf W_\alpha$, and the
second describes the motion along $\mathbf W_\alpha$, which is limited
only by inertia and friction.

\paragraph{Light and heavy components.} The difference between the
components can now be stated precisely. For the bodies
$\mathbf W_2=2\bm\Omega_0$, and the tensor $\T_2$ does not depend on the
field. The bodies respond as neutral rotating matter with shear. The
field enters the problem only through $\mathbf W_1$. For weakly
magnetized dust, $|\omega_{B1}|\ll\Omega_0$, the vector $\mathbf W_1$
almost coincides with $2\bm\Omega_0$, and the responses of the
components are close. For fine dust in a strong inclined field
$|\omega_{B1}|\sim\Omega_0$, i.e. the ratio $\omega_{B1}/\Omega_0$ is of
order unity and is neither a small nor a large parameter. The vector
$\mathbf W_1$ is then inclined to the rotation axis by an angle of up to
$\arcsin\big(|\omega_{B1}|/2\Omega_0\big)$, i.e. up to $30^\circ$ for
$|\omega_{B1}|=\Omega_0$. Expansions in $\omega_{B1}/\Omega_0$ (or in
the inverse parameter) are not applicable here, whereas the exact
formulas \eqref{eq:SM}--\eqref{eq:Delta} remain valid.

\subsection{Self-gravity through generalized coupling
parameters}\label{sec:K}

The force $\mathbf F_\alpha$ contains pressure and self-gravity, which
are themselves determined by the particle motion. We close the problem,
leaving out of $\mathbf F_\alpha$ for the moment the term
$\nu_{\alpha\beta}\mathbf v_\beta$ (friction enters only through
$a_\alpha$, and the drag of one component by the other will be taken
into account in Sect.~\ref{sec:v}). We apply the tensor $\T_\alpha$ to
the force and project the result onto $\mathbf k$. Two scalars arise
naturally,
\begin{equation}
\tau_\alpha=\kh\,\T_\alpha\kh,\qquad
\mathcal D_\alpha=-\frac{i\omega}{\tau_\alpha}-k^2V_{T\alpha}^2 .
\label{eq:tauD}
\end{equation}
The quantity $\tau_\alpha$ contains the entire effect of rotation,
shear, field and friction on the longitudinal response, and
$\mathcal D_\alpha$ plays the role of the dispersion denominator of the
component. From \eqref{eq:linmom} and \eqref{eq:XS} we obtain
\begin{equation}
X_\alpha=\frac{1}{\mathcal D_\alpha}\Big[-\frac{i\omega}{\tau_\alpha}\,
\frac{Q_\alpha}{m_\alpha}\,(\mathbf k\T_\alpha\mathbf E)-S\Big],
\qquad
S=-i\omega k\sqrt G\,\frac{\K\mathbf E}{\varepsilon_G},
\qquad
\varepsilon_G=1+\sum_\alpha\frac{\omega_{G\alpha}^2}{\mathcal D_\alpha}.
\label{eq:S}
\end{equation}
Here $\K$ is the vector parameter coupling gravitational and electric
processes. It and its counterpart $\mathbf g$ are defined by sums over
the species,
\begin{equation}
\K=\sum_\alpha\frac{\omega_{p\alpha}\omega_{G\alpha}}{\tau_\alpha
\mathcal D_\alpha}\,\T_\alpha^{\,\rm T}\kh ,
\qquad
\mathbf g=\sum_\alpha\frac{\omega_{p\alpha}\omega_{G\alpha}}{\tau_\alpha
\mathcal D_\alpha}\,\T_\alpha\kh .
\label{eq:Kg}
\end{equation}
The vector $\K$ shows how the electric field of the wave excites a
gravitational perturbation. The vector $\mathbf g$ describes the
reverse effect and is needed in the tensor $\varepsilon_{ij}$. Without
shear $\T^{\rm T}_\alpha(\mathbf W)=\T_\alpha(-\mathbf W)$, and
$\tau_\alpha$ does not depend on the sign of $\mathbf W$. Hence
$\mathbf g(\mathbf W)=\K(-\mathbf W)$, so the two vectors differ only in
the sign of their gyrotropic components. Shear breaks this relation as
well. In \cite{BY87} the coupling was described by the scalar parameters
$K$ and $\tilde\Omega$. The vector form unifies them and generalizes
them to an arbitrary field direction.

\paragraph{Limiting cases.} For $\bh=\ez$ it follows from \eqref{eq:Tz}
that
\begin{equation}
\tau_\alpha=-i\tilde\omega_\alpha\chi_\alpha,\qquad
\chi_\alpha=\frac{\sin^2\theta}{\tilde\Delta_\alpha}
+\frac{\cos^2\theta}{\tilde\omega_\alpha^2},
\label{eq:chi}
\end{equation}
and \eqref{eq:Kg} gives
\begin{equation}
\begin{gathered}
\K=\Big(K\sin\theta,\;-\frac{i\tilde\Omega\sin\theta}{\omega},\;
K_\|\cos\theta\Big),\\
K=\sum_\alpha\frac{\omega_{p\alpha}\omega_{G\alpha}w_\alpha\tilde
\omega_\alpha}{\omega\tilde\Delta_\alpha},
\quad
\tilde\Omega=\sum_\alpha\frac{\omega_{p\alpha}\omega_{G\alpha}w_\alpha
\Omega_\alpha}{\tilde\Delta_\alpha},
\quad
K_\|=\sum_\alpha\frac{\omega_{p\alpha}\omega_{G\alpha}w_\alpha}
{\omega\tilde\omega_\alpha},
\end{gathered}
\label{eq:Kz}
\end{equation}
where $w_\alpha=\omega/(\tilde\omega_\alpha\chi_\alpha\mathcal D_\alpha)$.
For a cold plasma $w_\alpha=1$. The results of Bliokh and Yaroshenko
follow from here. For an isotropic plasma ($\theta=0$,
$\nu=\Omega_0=0$) $\mathcal D_\alpha=\omega^2-k^2V_{T\alpha}^2$, and
$K_\|$ coincides with the parameter $K$ entering Eqs.~(7)--(9) of
\cite{BY87} and Eq.~(28) of \cite[Ch.~3]{BSY95}. For a cold
magnetoactive plasma ($\nu=\Omega_0=0$) the gravitational
``permittivity'' is $\varepsilon_G=\Omega^2/\omega^2$, and the
quantities $K$, $\tilde\Omega$ and $\Omega^2\equiv\omega^2\varepsilon_G$
coincide with those entering the solution of system (15) and the tensor
(16) of \cite{BY87}, as well as Eq.~(145) of \cite[Ch.~3]{BSY95}.
Finally, in a cold collisionless plasma
$K_\|=\sum_\alpha\omega_{p\alpha}\omega_{G\alpha}/\omega^2=0$ by virtue
of quasineutrality \eqref{eq:qn}. In a warm isotropic plasma
$K_\|\neq0$ because the thermal velocities differ \cite{BY87},
\cite[p.~95]{BSY95}.

\paragraph{Coupling through friction.} Collisions lead to a
qualitatively new effect. For $\nu\neq0$ we have
$\tilde\omega_1\ne\tilde\omega_2$, and
$K_\|=\sum_\alpha\omega_{p\alpha}\omega_{G\alpha}/(\omega\tilde\omega_\alpha)\neq0$
even in a cold quasineutral plasma. On the other hand, it was shown in
\cite{BY87}, \cite[pp.~151--153]{BSY95} that for propagation along the
field in a cold quasineutral plasma electric and gravitational
perturbations decouple exactly. Langmuir oscillations do not perturb
the gravitational potential, and the Jeans mode does not produce an
electric field. Friction removes this decoupling and couples
gravitational and longitudinal electric oscillations.

\paragraph{Electrostatic waves.} Despite the more complicated model,
longitudinal waves are described by an equation of the same structure
as before. The projections of the vectors \eqref{eq:Kg} on $\kh$
coincide,
\begin{equation}
K_L\equiv\kh\K=\kh\mathbf g=\sum_\alpha\frac{\omega_{p\alpha}
\omega_{G\alpha}}{\mathcal D_\alpha} ,
\label{eq:KL}
\end{equation}
and therefore the longitudinal permittivity
$\varepsilon_L=\kh\hat\varepsilon\kh$ (Sect.~\ref{sec:eps}) satisfies
the identity
\begin{equation}
\varepsilon_L\,\varepsilon_G=\Big(1-\sum_\alpha\frac{\omega_{p\alpha}^2}
{\mathcal D_\alpha}\Big)\Big(1+\sum_\alpha\frac{\omega_{G\alpha}^2}
{\mathcal D_\alpha}\Big)+K_L^2 .
\label{eq:BYform}
\end{equation}
Consequently, the electrostatic dispersion relation $\varepsilon_L=0$
keeps the Bliokh--Yaroshenko form (Eq.~(11) of \cite{BY87} and
Eqs.~(28)--(33) of \cite[Ch.~3]{BSY95}). Rotation, shear, friction and a
field of any direction change only the denominator,
$\omega^2-k^2V_{T\alpha}^2\to\mathcal D_\alpha$. For a cold nonrotating
unmagnetized plasma without friction $\tau_\alpha=-i/\omega$ and
$\mathcal D_\alpha=\omega^2$. For neutral bodies with $\bh=\ez$,
$\theta=\pi/2$, $\nu=0$ we have $\mathcal D_2=\omega^2-\varkappa^2-
k^2V_{T2}^2$, and the condition $\varepsilon_G=0$ gives the dispersion
relation of density waves in a rotating disk,
$\omega^2=\varkappa^2+k^2V_{T2}^2-\omega_{G2}^2$ \cite{T64,FP84}.

Note that the products $\omega_{p\alpha}\omega_{G\alpha}$ in
\eqref{eq:Kg} and \eqref{eq:KL} carry information about the ratio
$Q_\alpha/(m_\alpha\sqrt G)$ \eqref{eq:qm}. It is through them that the
compensation case $Q_\alpha/m_\alpha\sim\sqrt G$ enters the theory.

\subsection{Velocities of the components}\label{sec:v}

Once the gravitational perturbation is known, the velocities of the
components can be expressed directly through the electric field of the
wave. Substituting \eqref{eq:S} into $\mathbf v_\alpha=\T_\alpha\mathbf
F_\alpha$, we obtain
\begin{equation}
\mathbf v_\alpha=\frac{Q_\alpha}{m_\alpha}\hat\Pi_\alpha\mathbf E
+i\omega\sqrt G\,\frac{\K\mathbf E}{\varepsilon_G}\,
\frac{\T_\alpha\kh}{\tau_\alpha\mathcal D_\alpha},
\qquad
\hat\Pi_\alpha=\T_\alpha+\frac{V_{T\alpha}^2}{\tau_\alpha\mathcal
D_\alpha}\,(\T_\alpha\mathbf k)(\mathbf k\T_\alpha) .
\label{eq:vgen}
\end{equation}
The first term is the response to the electric field including
pressure, and the second describes the motion in the self-gravity field
caused by the same electric perturbation. The operator $\hat\Pi_\alpha$
satisfies $\kh\hat\Pi_\alpha\kh=-i\omega/\mathcal D_\alpha$.

\paragraph{Field along the rotation axis, cold plasma.} In this case
\eqref{eq:Tz} and \eqref{eq:Kz} give
\begin{equation}
\begin{aligned}
v_{\alpha x}&=-\frac{i\tilde\omega_\alpha}{\tilde\Delta_\alpha}
\frac{Q_\alpha}{m_\alpha}\Big(E_x+\frac{\Omega_\alpha}{i\tilde
\omega_\alpha}E_y\Big)
+\frac{i\tilde\omega_\alpha\sin\theta}{\tilde\Delta_\alpha}\,
\frac{\sqrt G\,(\K\mathbf E)}{\varepsilon_G},\\
v_{\alpha y}&=\frac{1}{\tilde\Delta_\alpha}\frac{Q_\alpha}{m_\alpha}
\big(b_\alpha E_x-i\tilde\omega_\alpha E_y\big)
-\frac{b_\alpha\sin\theta}{\tilde\Delta_\alpha}\,
\frac{\sqrt G\,(\K\mathbf E)}{\varepsilon_G},\\
v_{\alpha z}&=\frac{1}{i\tilde\omega_\alpha}\frac{Q_\alpha}{m_\alpha}
E_z+\frac{i\cos\theta}{\tilde\omega_\alpha}\,
\frac{\sqrt G\,(\K\mathbf E)}{\varepsilon_G}.
\end{aligned}
\label{eq:vcold}
\end{equation}
Let us compare this result with \cite{BY87}. For $\nu=\Omega_0=0$ we have
$\tilde\omega=\omega$, $b=\Omega=\omega_B$, $K_\|=0$, and formulas
\eqref{eq:vcold} take the form
\begin{equation}
\begin{aligned}
v_{\alpha x}&=-\frac{i\omega}{\omega^2-\omega_{B\alpha}^2}\,
\frac{Q_\alpha}{m_\alpha}\Big(E_x+\frac{\omega_{B\alpha}}{i\omega}E_y\Big)
+\frac{\omega^2\sqrt G\,\sin^2\theta}{(\omega^2-\omega_{B\alpha}^2)\,\Omega^2}
\big(i\omega KE_x+\tilde\Omega E_y\big),\\
v_{\alpha y}&=\frac{1}{i\omega}\Big(\frac{Q_\alpha}{m_\alpha}E_y-
\omega_{B\alpha}v_{\alpha x}\Big),\\
v_{\alpha z}&=\frac{1}{i\omega}\,\frac{Q_\alpha}{m_\alpha}E_z
+\frac{\sqrt G\,\cos\theta\sin\theta}{\Omega^2}
\big(i\omega KE_x+\tilde\Omega E_y\big),
\end{aligned}
\label{eq:BY15}
\end{equation}
where
$\Omega^2=\omega^2+\cos^2\theta\sum_\alpha\omega_{G\alpha}^2+
\omega^2\sin^2\theta\sum_\alpha\omega_{G\alpha}^2/(\omega^2-
\omega_{B\alpha}^2)$,
$K=\sum_\alpha\omega_{p\alpha}\omega_{G\alpha}/(\omega^2-
\omega_{B\alpha}^2)$ and
$\tilde\Omega=\sum_\alpha\omega_{p\alpha}\omega_{G\alpha}\omega_{B\alpha}/
(\omega^2-\omega_{B\alpha}^2)$. This is exactly the solution of system
(15) given in \cite{BY87}.

\paragraph{Longitudinal oscillations with thermal motion.} For
$\bh=\ez$, $\theta=0$
\begin{equation}
v_{\alpha z}=-\frac{i\omega E_z}{\mathcal D_\alpha}\Big\{
\frac{Q_\alpha}{m_\alpha}-\frac{\sqrt G\,K_\|}{\varepsilon_G}\Big\},
\qquad
\mathcal D_\alpha=\omega(\omega-i\nu_{\alpha\beta})-k^2V_{T\alpha}^2 .
\label{eq:v8}
\end{equation}
This is the third of Eqs.~(7) of \cite{BY87} with the substitution
$\omega^2-k^2V_T^2\to\omega(\omega-i\nu)-k^2V_T^2$.

\paragraph{Mutual drag.} It remains to include the term
$\nu_{\alpha\beta}\mathbf v_\beta$, which has been omitted so far. The
drag force enters $\mathbf F_\alpha$ in the same way as the electric
force, so for the dust it is taken into account by the substitution
\begin{equation}
\mathbf E\;\to\;\mathbf E+\frac{m_1\nu_{12}}{Q_1}\,\mathbf v_2
\label{eq:drag}
\end{equation}
in the first term of \eqref{eq:vgen}, where $\mathbf v_2$ is taken from
\eqref{eq:vgen} for the bodies. Physically this means that gravity acts
on the dust not only directly but also through friction with the
bodies. This hierarchical procedure neglects two corrections, the drag
of the bodies by the dust (relative magnitude
$\nu_{21}/\nu_{12}=\rho_1/\rho_2$) and the contribution of the drag to
$S$ (of order $\omega_{G1}^2/\omega_{G2}^2=\rho_1/\rho_2$). The exact
block solution, in which both corrections are retained, is given in
Appendix~\ref{app:block}.

\subsection{Conductivity and permittivity tensors}\label{sec:eps}

We can now calculate the electrodynamic properties of the medium. The
current $\mathbf j=\sum_\alpha Q_\alpha n_\alpha^{(0)}\mathbf v_\alpha$
with the velocities \eqref{eq:vgen} gives the conductivity tensor
\begin{equation}
\hat\sigma=\sum_\alpha\frac{Q_\alpha^2n_\alpha^{(0)}}{m_\alpha}
\hat\Pi_\alpha+\frac{i\omega}{4\pi}\,\frac{\mathbf g\otimes\K}
{\varepsilon_G},
\label{eq:sigma}
\end{equation}
where $\mathbf g\otimes\K$ denotes the dyadic (tensor) product of the
vectors, i.e. the tensor with components
$(\mathbf g\otimes\K)_{ij}=g_i\mathcal K_j$ (without complex
conjugation). The order of the factors matters, since in general
$\mathbf g\neq\K$.

The permittivity tensor follows from the relation
$\hat\varepsilon=\hat I+4\pi\hat\sigma/(i\omega)$,
\begin{equation}
\varepsilon_{ij}=\delta_{ij}+\sum_\alpha\frac{\omega_{p\alpha}^2}
{i\omega}\,(\Pi_\alpha)_{ij}+\frac{g_i\mathcal K_j}{\varepsilon_G} .
\label{eq:eps}
\end{equation}
The structure of the result is transparent. The first two terms form
the permittivity $\hat\varepsilon^{(0)}$ of the medium without
self-gravity. The last term describes the contribution of self-gravity.
It equals the dyad $\mathbf g\otimes\K$ divided by the gravitational
``permittivity'' $\varepsilon_G$. The vanishing of $\varepsilon_G$
corresponds to the gravitational eigenoscillations of the medium.

\paragraph{Field along the rotation axis, cold plasma.} From
\eqref{eq:Tz} and \eqref{eq:Kz} we obtain
\begin{equation}
\varepsilon_{ij}=\varepsilon^{(0)}_{ij}+\frac{g_i\,\mathcal K_j}
{\varepsilon_G},\qquad
\mathbf g=\Big(K\sin\theta,\;\frac{i\tilde\Omega_b}{\omega}\sin\theta,\;
K_\|\cos\theta\Big),\qquad
\tilde\Omega_b=\sum_\alpha\frac{\omega_{p\alpha}\omega_{G\alpha}b_\alpha}
{\tilde\Delta_\alpha},
\label{eps_z}
\end{equation}
\begin{equation}
\begin{gathered}
\varepsilon^{(0)}_{xx}=\varepsilon^{(0)}_{yy}=1-\sum_\alpha
\frac{\omega_{p\alpha}^2\tilde\omega_\alpha}{\omega\tilde
\Delta_\alpha},\qquad
\varepsilon^{(0)}_{xy}=i\sum_\alpha\frac{\omega_{p\alpha}^2
\Omega_\alpha}{\omega\tilde\Delta_\alpha},\qquad
\varepsilon^{(0)}_{yx}=-i\sum_\alpha\frac{\omega_{p\alpha}^2b_\alpha}
{\omega\tilde\Delta_\alpha},\\
\varepsilon^{(0)}_{zz}=1-\sum_\alpha\frac{\omega_{p\alpha}^2}
{\omega\tilde\omega_\alpha},\qquad
\varepsilon^{(0)}_{xz}=\varepsilon^{(0)}_{zx}=\varepsilon^{(0)}_{yz}=
\varepsilon^{(0)}_{zy}=0.
\end{gathered}
\label{eps0_z}
\end{equation}
For $\nu=\Omega_0=0$ we have $g_x=\mathcal K_x$, $g_y=-\mathcal K_y$,
$K_\|=0$, and \eqref{eps_z} coincides with the tensor (16) of
\cite{BY87},
$\varepsilon_{xx}=1-\sum\omega_p^2/(\omega^2-\omega_B^2)+\sin^2\theta\,
\omega^2K^2/\Omega^2$, and so on.

\paragraph{New properties.} Compared with \cite{BY87}, the tensor
\eqref{eq:eps} acquires four new properties, each associated with one
of the factors added to the model.
\begin{enumerate}
\item[(i)] \emph{Shear.} Since $b_\alpha\ne\Omega_\alpha$, now
$\varepsilon_{yx}\neq-\varepsilon_{xy}$ and
$\mathbf g(\mathbf W)\neq\K(-\mathbf W)$. The tensor is not Hermitian
even in the absence of dissipation, because nonuniform rotation is a
source of wave energy.
\item[(ii)] \emph{Friction.} Since $K_\|\neq0$, the component
$\varepsilon_{zz}$ differs from $1-\sum\omega_p^2/\omega^2$, and
$\varepsilon_{xz}\neq0$. Self-gravity affects the oscillations that are
longitudinal with respect to the field, which is not the case in
\cite{BY87}.
\item[(iii)] \emph{Field tilt.} For $\bh\ne\ez$ the tensor $\T_1$ has
$xz$ and $yz$ elements \eqref{eq:Texp}, and $\varepsilon^{(0)}_{xz}$,
$\varepsilon^{(0)}_{yz}\neq0$ even without friction and self-gravity.
The bodies remain ``unmagnetized'' ($\mathbf W_2=2\bm\Omega_0$), so the
field-related anisotropy is introduced by the dust alone.
\item[(iv)] \emph{Longitudinal waves.} The electrostatic dispersion
relation keeps the Bliokh--Yaroshenko form \eqref{eq:BYform}.
\end{enumerate}

\paragraph{Limiting cases and verification.} The limiting cases of the
linear theory are summarized in Table~\ref{tab:limits}. Besides the
analytical limits, formulas \eqref{eq:Texp}--\eqref{eq:eps} were checked
numerically. For arbitrary $\omega$, $\theta$, $\Omega_0$, $q$,
$\nu_{\alpha\beta}$, $V_{T\alpha}$ and field direction and magnitude
the tensor \eqref{eq:sigma} was compared with the direct solution of the
$6\times6$ linear system made up of \eqref{eq:linmom} for the two
species and the Poisson equation. The discrepancy does not exceed
$5\cdot10^{-14}$, and for the identity \eqref{eq:BYform} it does not
exceed $2\cdot10^{-13}$, i.e. it is at the level of round-off errors.
With full account of mutual drag the result differs from the
hierarchical formula \eqref{eq:drag} by an amount of order
$\rho_1/\rho_2$, as expected.

\begin{table}[!htbp]
\centering\small
\caption{Limiting cases of the linear theory.}
\label{tab:limits}
\begin{tabular}{L{4.4cm}L{4.9cm}L{5.4cm}}
\toprule
Limit & Obtained from \eqref{eq:Texp}--\eqref{eq:eps} & Known result\\
\midrule
$\Omega_0=q=\nu=0$, cold plasma, $\bh=\ez$ & $\varepsilon_G=\Omega^2/\omega^2$,
$\mathbf g(\mathbf W)=\K(-\mathbf W)$, $K_\|=0$ & (15), (16) in
\cite{BY87} and (145) in \cite[Ch.~3]{BSY95}\\
$\theta=0$, $\Omega_0=\nu=0$ & $\mathcal D_\alpha=\omega^2-k^2
V_{T\alpha}^2$ & (7)--(9), (11) in \cite{BY87} and (28) in
\cite[Ch.~3]{BSY95}\\
$G=0$, $\Omega_0=0$, any $\bh$ & $\hat\varepsilon=\hat\varepsilon^{(0)}$,
$\T=\T^{(0)}$ with $\mathbf W=\omega_B\bh$ & collisional magnetoactive
plasma \cite{G70}\\
$q=0$ & $\T=\T^{(0)}$ & solid-body rotation, response with the vector
$\mathbf W_\alpha$\\
neutral matter, $\theta=\pi/2$ & $\varepsilon_G=0$:
$\omega^2=\varkappa^2+k^2V_T^2-\omega_G^2$ & Toomre criterion
\cite{T64,FP84}\\
neutral matter, $\theta=0$ & $\omega^2=k^2V_T^2-\omega_G^2$ & Jeans
instability\\
\bottomrule
\end{tabular}
\end{table}

\section{Wave gyrotropy and helicity}\label{sec:hel}

A mean field can be generated only if the mean EMF contains a
pseudoscalar, i.e. if the waves are gyrotropic (not invariant under
reflections). Before calculating the EMF it is therefore useful to find
out where the gyrotropy in the medium under consideration comes from
and what the wave helicity of each component is. This is the subject of
the present section. We introduce a measure of gyrotropy
(Sect.~\ref{ssec:Hmeasure}), show on the example of Langmuir waves how
gyrotropy is produced by a magnetic field (Sect.~\ref{ssec:HL}), and
then find the helicity of the body waves produced by rotation
(Sect.~\ref{ssec:H2}) and the dust helicity produced by the field
(Sect.~\ref{ssec:H1}). The section ends with a comparison of the
turbulent and plasma $\alpha$ effects (Sect.~\ref{ssec:cmp}), which
shows the place of the mechanism under study among the known ones.

\subsection{Measure of gyrotropy}\label{ssec:Hmeasure}

In dynamo theory \cite{SKR66,KR80} the kinetic helicity
$\mathcal H=\langle\mathbf v\cdot\nabla\times\mathbf v\rangle$ serves
as a measure of gyrotropy. It is a pseudoscalar built from the velocity
field. For a plane wave
$\mathbf v=\Re[\hat{\mathbf v}e^{i(\mathbf k\mathbf r-\omega t)}]$ it
equals
\begin{equation}
\mathcal H=\tfrac12\Re\big[\hat{\mathbf v}^*\cdot(i\mathbf k\times
\hat{\mathbf v})\big]=\mathbf k\cdot\big(\Re\hat{\mathbf v}\times
\Im\hat{\mathbf v}\big).
\label{eq:Hplane}
\end{equation}
This formula shows what properties a wave must have to be helical. The
helicity is nonzero only if the velocity has two components transverse
to $\mathbf k$ that are shifted in phase, i.e. if the wave is
elliptically polarized in the plane perpendicular to $\mathbf k$. A
longitudinal wave ($\hat{\mathbf v}\parallel\mathbf k$) has no helicity.
Moreover, under the replacement $\mathbf k\to-\mathbf k$ (with
$\omega\to-\omega$) the helicity changes sign, so for a spectrum that is
symmetric in direction $\mathcal H=0$. A nonzero mean helicity requires
either an asymmetric spectrum or an inhomogeneous medium. Both options
are realized below, the first in a homogeneous medium
(Sect.~\ref{sec:homog}) and the second in a stratified layer
(Sect.~\ref{sec:layer}).

From here on the perturbations are taken to be proportional to
$\exp(i\mathbf k\mathbf r-i\omega t)$, as is customary in dynamo theory,
so that $a_\alpha=\nu_{\alpha\beta}-i\omega$ in Eq.~\eqref{eq:Lv}. In
Sect.~\ref{sec:linear} the convention $\exp i(\omega t-\mathbf k\mathbf
r)$ of \cite{BY87} was used. The two conventions are related by complex
conjugation.

\subsection{Langmuir waves: gyrotropy from the magnetic
field}\label{ssec:HL}

Consider electron oscillations in a weak magnetic field \cite{V74},
$-i\omega\mathbf v=\mathbf f+\mathbf v\times\bm\omega_e$,
$\mathbf f\parallel\mathbf k$. This is a special case of
Eq.~\eqref{eq:Lv} with $a=-i\omega$, $\mathbf W=\bm\omega_e$,
$\Omega_0=q=0$, and the lemma \eqref{eq:lemma} immediately gives the
electron velocity,
\begin{equation}
\hat{\mathbf v}=\Psi\Big[\omega\mathbf k-\frac{(\bm\omega_e\mathbf k)
\bm\omega_e}{\omega}+i\,\mathbf k\times\bm\omega_e\Big],\qquad
\Psi=\frac{i f}{\omega^2-\omega_e^2},\quad \mathbf f=f\mathbf k .
\label{eq:vL}
\end{equation}
Without the field the wave is purely longitudinal. The field adds two
transverse components to it. One of them, $i\mathbf k\times\bm\omega_e$,
is shifted in phase by $\pi/2$ (first order in $\omega_e/\omega$), and
the other, $-(\bm\omega_e\mathbf k)\bm\omega_{e\perp}/\omega$, is in
phase (second order). Substitution into \eqref{eq:Hplane} gives the
helicity
\begin{equation}
\mathcal H_L=-\frac{(\mathbf k\bm\omega_e)\,|\mathbf k\times\bm\omega_e|^2}
{\omega}\,|\Psi|^2 ,
\label{eq:HL}
\end{equation}
which agrees with the known result up to the normalization of the
spectral function. The helicity is of third order in $\omega_e/\omega$.
After averaging over an isotropic spectrum it vanishes, whereas for a
preferred direction of the phase velocity $\bm\kappa$ (a beam) it is
proportional to the pseudoscalar $(\bm\kappa\bm\omega_e)$ built from the
polar vector $\bm\kappa$ and the axial vector $\bm\omega_e$. Thus the
gyrotropy of Langmuir waves is produced by the magnetic field itself.

It is important, however, that the coefficient $\alpha$ for Langmuir
waves is not proportional to the helicity \eqref{eq:HL}. Indeed,
$\alpha\propto\omega_e$, whereas $\mathcal H_L\propto\omega_e^3$. The
coefficient $\alpha$ arises from the second-order (in $\omega_e$)
correlation $\langle n_1\mathbf v_1\rangle$ (the term
$-(\bm\omega_e\mathbf k)\bm\omega_e/\omega$ in \eqref{eq:vL}), i.e. from
the compressibility of the oscillations, and from the drift under the
force $\langle(\mathbf v\nabla)\mathbf v\rangle$. The helicity only
indicates that gyrotropy is present, while the EMF in the plasma
mechanism is not determined by it. We return to this difference in
Sect.~\ref{ssec:cmp}.

\subsection{Wave gyrotropy from the rotation of large bodies}\label{ssec:H2}

We now turn to the waves carried by the heavy particles. For the bodies
$\mathbf W_2=2\Omega_0\ez$ and $\nu_{21}\to0$ (Sect.~\ref{ssec:frame}
and Eq.~\eqref{eq:nucons}), so that $a_2=-i\omega$ in \eqref{eq:SM}. The
force acting on the bodies in a density wave is potential and equals
$-i\mathbf k\Phi_2$, where
$\Phi_2=\psi^{(1)}+V_{T2}^2\tilde n=(\omega_s^2/k^2)\tilde n$ combines
self-gravity and pressure, and $\tilde n$ denotes the relative density
perturbation. This gives the velocity of the bodies,
\begin{equation}
\begin{gathered}
\mathbf v_2=\tilde n\,\mathbf U,\qquad
\mathbf U=-i\,\frac{\omega_s^2}{k^2}\,\T_2\mathbf k=
\frac{\omega_s^2}{k^2}\Big(\frac{\omega k_x}{\Delta},\,
-\frac{i(2-q)\Omega_0k_x}{\Delta},\,\frac{k_z}{\omega}\Big),\\
\Delta=\omega^2-\varkappa^2,\qquad
\omega_s^2=k^2V_{T2}^2-\omega_{G2}^2 .
\end{gathered}
\label{eq:U}
\end{equation}
The continuity equation $\mathbf k\mathbf U=\omega$ becomes the
dispersion relation
\begin{equation}
\omega^4-\omega^2(\varkappa^2+\omega_s^2)+\varkappa^2\omega_s^2\cos^2
\theta=0 .
\label{eq:bq}
\end{equation}
It describes the gravitational--epicyclic (Jeans--Toomre) waves of a
rotating layer. For $\theta=\pi/2$ Eq.~\eqref{eq:bq} gives
$\omega^2=\varkappa^2+k^2V_{T2}^2-\omega_{G2}^2$
(Table~\ref{tab:limits}). For $\omega_s^2<0$ the Jeans--Toomre
instability occurs. Equation \eqref{eq:bq} has two branches, which we
call ``acoustic'' ($\omega^2>\varkappa^2$) and ``epicyclic''
($\omega^2<\varkappa^2$). The difference between them is essential,
since, as will be shown, the signs of several coefficients are opposite
on the two branches.

Unlike a Langmuir wave, a body wave is elliptically polarized already
without a magnetic field. The transverse component $U_y$ is shifted in
phase by $\pi/2$ relative to $U_x$, and it is produced by the Coriolis
force and the shear. Substitution of \eqref{eq:U} into
\eqref{eq:Hplane} gives
\begin{equation}
\mathcal H_2=\langle\mathbf v_2\cdot\nabla\times\mathbf v_2\rangle=
-2\langle\tilde n^2\rangle\Big(\frac{\omega_s^2}{k^2}\Big)^2
\frac{(2-q)\Omega_0\varkappa^2\,k_x^2k_z}{\omega\,\Delta^2}.
\label{eq:H2}
\end{equation}
For $q=0$ we have $(2-q)\Omega_0\varkappa^2k_x^2k_z=(\mathbf k\mathbf W_2)
|\mathbf k\times\mathbf W_2|^2$, and \eqref{eq:H2} has the same
structure as \eqref{eq:HL} with the replacement
$\bm\omega_e\to2\bm\Omega_0$, i.e. the Coriolis force plays the role of
the Lorentz force. There are two differences. First,
$2\Omega_0\sim\omega$, so the gyrotropy of the body waves is of order
unity rather than small like $(\omega_e/\omega)^3$ for Langmuir waves.
Second, it does not require a magnetic field. This is purely
hydrodynamic gyrotropy, the same as that of inertial waves in a
rotating fluid \cite{M70}. The role of the pseudoscalar is played by
$(\mathbf k\bm\Omega_0)\propto k_z$, so that the helicity of a wave
propagating along $\bm\Omega_0$ is opposite to that of a wave
propagating in the opposite direction. The helicity $\mathcal H_2$
vanishes for $\Omega_0\to0$ or $q=2$, and also when $\varkappa=0$.

\subsection{Wave gyrotropy due to the Lorentz force on the dust
component}\label{ssec:H1}

The dust is dragged along by the bodies but does not move exactly with
them. Its velocity can be written as $\mathbf v_1=\tilde n(\mathbf
U+\bm\delta)$, where $\bm\delta$ denotes the slip of the dust relative
to the bodies caused by the magnetic field, $\bm\delta\propto\mathbf
w=Q_1\mathbf B/(m_1c)$ (the slip is calculated in detail in
Sect.~\ref{sec:homog}). Accordingly,
$\mathcal H_1=\mathcal H_2+\delta\mathcal H_1$, where the correction
$\delta\mathcal H_1\propto\omega_{B1}$ is the gyrotropy produced by the
field. Its mechanism is the same as for Langmuir waves
(Sect.~\ref{ssec:HL}), but it appears already at first order in the
field, since the body wave is elliptically polarized even without the
field. For the parameters of Table~\ref{tab:homog}
($\nu_{12}=0.3\Omega_0$, $\bh=\ez$) the calculation gives
$\delta\mathcal H_1/\omega_{B1}=-2.5$ and $+1.0$ (in units of
$\langle\tilde n^2\rangle\Omega_0/k$) on the acoustic and epicyclic
branches, while $\mathcal H_2=-0.51$ and $-0.76$
($\langle\tilde n^2\rangle\Omega_0^2/k$). The dependence on
$\omega_{B1}$ remains linear up to $|\omega_{B1}|\sim0.1\Omega_0$.

\paragraph{Stratified layer.} In a layer the situation is different.
The body wave here is a standing mode with real frequency
(Sect.~\ref{sec:layer}). Its components $v_{2y}$ and $v_{2z}$ are
shifted in phase by $\pi/2$ relative to $v_{2x}$, and the helicity of
the bodies vanishes identically, $\mathcal H_2(z)\equiv0$, although the
pseudoscalar $\bm\Omega_0\cdot\nabla\ln n_2^{(0)}$ is present in the
medium. The bodies would acquire helicity if the waves propagated
vertically or were damped, for example if the waves traveled away from
the midplane. In a standing mode only the dust becomes gyrotropic. Its
helicity $\delta\mathcal H_1(z)\propto\omega_{B1}$ is odd in $z$
(Sect.~\ref{sec:layer} and Fig.~\ref{fig:role}b). The preferred
direction $\bm\kappa\parallel\nabla n_2^{(0)}$ is set here by the
stratification rather than by a beam.

\subsection{Turbulent and plasma $\alpha$ effects}\label{ssec:cmp}

The results obtained make it possible to state precisely the place of
the mechanism under consideration. The differences between the
turbulent dynamo, the plasma dynamo and the dynamo in a
self-gravitating plasma are summarized in Table~\ref{tab:alphacmp}. The
main point is as follows. In the turbulent dynamo the EMF
$\langle\mathbf u\times\mathbf b\rangle$ results from the induction of
the field by a moving conducting fluid, and the coefficient $\alpha$ is
determined by the helicity of the flow \eqref{eq:SKR}. In the plasma
mechanism the EMF equals the nonlinear (ponderomotive) current of the
light component divided by the conductivity. Magnetic fluctuations are
not needed for it, the coefficient $\alpha$ is determined by
density--velocity correlations, and the helicity only indicates that
gyrotropy is present.

In the medium considered here both causes of gyrotropy are at work,
namely rotation (the Coriolis force acting on the bodies) and the field
(the Lorentz force acting on the dust). The mechanism of the EMF,
however, is a plasma one, and it requires both the field and the
friction of the dust against the bodies. Nevertheless, in a homogeneous
medium the relation to helicity turns out to be exact. To first order
$\alpha_{yy}=-\nu_{12}\tau_h^2\mathcal H_2$ (Sect.~\ref{sec:homog},
Eq.~\eqref{eq:aH}), which is a direct analogue of formula
\eqref{eq:SKR}.

\begin{table}[!htbp]
\centering\small
\caption{Turbulent and plasma $\alpha$ effects.}
\label{tab:alphacmp}
\begin{tabular}{L{2.4cm}L{3.8cm}L{3.8cm}L{4.4cm}}
\toprule
& Turbulent dynamo \cite{P55,SKR66,KR80} & Plasma dynamo \cite{V74,V76} &
This work\\
\midrule
carrier of the EMF & $\langle\mathbf u\times\mathbf b\rangle$, induction
of the field by a conducting fluid & nonlinear electron current divided
by $\sigma$, fluctuations $\mathbf b$ not needed & ponderomotive force on
the dust, i.e. slip of the dust relative to the bodies and friction\\
source of gyrotropy & Coriolis force in an inhomogeneous rotating
medium & the field itself (a pseudovector) with a preferred direction
of the spectrum (beam) & rotation (Coriolis force on the bodies) and
field (Lorentz force on the dust), the direction set by spectral
asymmetry or stratification\\
pseudoscalar & $\langle\mathbf u\cdot\nabla\times\mathbf u\rangle$,
$\bm\Omega\cdot\nabla\ln\rho$ & $(\bm\kappa\bm\omega_e)$ &
$(\mathbf k\bm\Omega_0)$, $\bm\Omega_0\cdot\nabla\ln n$,
$(\bm\kappa\bm\omega_{B1})$\\
relation of $\alpha$ to helicity & $\alpha=-\tau\mathcal H/3$ & none,
$\alpha\propto\omega_e$, $\mathcal H\propto\omega_e^3$ &
$\alpha_{yy}=-\nu_{12}\tau_h^2\mathcal H_2$ in a homogeneous medium,
$\mathcal H_2=0$ in the layer\\
field dependence & none (kinematic regime) & $\alpha\propto H$, the
equation is nonlinear & $\alpha\propto\nu_{12}$, independent of $B_0$,
correction $\propto\omega_{B1}$ \eqref{eq:gam}\\
role of conductivity & diffusion only, $\alpha$ independent of $\sigma$
& $\alpha\propto1/\sigma$, the criterion $L\alpha/\eta$ independent of
$\sigma$ & the same, $\alpha\propto\nu_{12}\propto1/\sigma$\\
field growth & exponential, threshold in the dynamo number & explosive,
threshold depends on the initial field & exponential, threshold
$R_{m,c}$\\
saturation & suppression of $\alpha$ by the field &
$\omega_e\sim\omega_p$ & $\omega_{B1}\sim\Omega_0$, magneto-epicyclic
resonance of the dust\\
\bottomrule
\end{tabular}
\end{table}

\section{Mean fluxes, Ohm's law and induction equation}\label{sec:mean}

The linear theory describes the waves themselves, but mean-field
generation is a second-order effect in their amplitude. In this section
we derive the equations for the mean quantities. First we write the
nonlinear current produced by the waves and the balance equation for
the mean particle fluxes (Sect.~\ref{sec:vain}). This equation has the
same structure as the linear equation of motion and is therefore solved
exactly with the same response tensor (Sect.~\ref{ssec:vexact}). An
analysis of the limiting cases shows that the dust and the bodies are
in substantially different regimes (Sect.~\ref{ssec:vlimits}).
Elimination of the mean velocity of the bodies leads to a generalized
Ohm's law in which the wave EMF is singled out (Sect.~\ref{sec:ohm}),
and substitution of Ohm's law into Faraday's law gives the induction
equation of the layer (Sect.~\ref{ssec:induction}). The EMF itself
remains an undetermined function of the field in this section. It is
calculated in Sects.~\ref{sec:homog}--\ref{sec:nl}.

\subsection{Nonlinear current}\label{sec:vain}

We expand all quantities in the wave amplitude,
\[f=f^{(0)}+f^{(1)}+f^{(2)}+\dots\]
The mean second-order current, i.e. the current averaged over the wave
phases, is expressed through the mean particle fluxes,
\begin{equation}
\mathbf j_N=\sum_\alpha Q_\alpha\bm\Gamma_\alpha,\qquad
\bm\Gamma_\alpha=\langle n_\alpha^{(1)}\mathbf v_\alpha^{(1)}\rangle+
n_\alpha^{(0)}\langle\mathbf v_\alpha^{(2)}\rangle .
\label{eq:jN}
\end{equation}
The first part of the flux is found directly from the linear quantities
of Sects.~\ref{sec:T}--\ref{sec:v}. The second part, which contains the
second-order mean velocity, is determined from the averaged equation of
motion. To obtain it, we multiply \eqref{eq:mom} by $m_\alpha
n_\alpha$, add the equation \eqref{eq:cont} multiplied by
$m_\alpha\mathbf v_\alpha$, and average. The mean quantities vary
slowly, so that $\partial_t\to\gamma$, $|\gamma|\ll|\omega|$. As a
result we obtain the momentum balance equation
\begin{equation}
m_\alpha\big(a_\alpha\bm\Gamma_\alpha-\bm\Gamma_\alpha\times\mathbf
W_\alpha-q\Omega_0\Gamma_{\alpha x}\ey\big)=\mathbf G_\alpha,\qquad
a_\alpha=\nu_{\alpha\beta}+\gamma ,
\label{eq:bal2}
\end{equation}
where $\mathbf G_\alpha$ collects all the other forces per unit volume,
\begin{equation}
\begin{gathered}
\mathbf G_\alpha=Q_\alpha n_\alpha^{(0)}\langle\mathbf E\rangle+
m_\alpha\nu_{\alpha\beta}\frac{n_\alpha^{(0)}}{n_\beta^{(0)}}
\bm\Gamma_\beta+\mathbf f_\alpha+\nabla(\dots),\\
\mathbf f_\alpha=Q_\alpha\langle n_\alpha^{(1)}\mathbf E^{(1)}\rangle
+\frac{Q_\alpha n_\alpha^{(0)}}{c}\langle\mathbf v_\alpha^{(1)}\times
\mathbf B^{(1)}\rangle-m_\alpha\langle n_\alpha^{(1)}\nabla\psi^{(1)}
\rangle\\
{}+m_\alpha\nu_{\alpha\beta}\Big[\langle n_\alpha^{(1)}\mathbf
v_\beta^{(1)}\rangle-\frac{n_\alpha^{(0)}}{n_\beta^{(0)}}\langle
n_\beta^{(1)}\mathbf v_\alpha^{(1)}\rangle\Big].
\end{gathered}
\label{eq:f}
\end{equation}
Here $\nabla(\dots)$ denotes the gradients of mean quantities, namely
of the pressure and of the Reynolds stresses
$m_\alpha\nabla\!\cdot\!\langle n_\alpha\mathbf v_\alpha\mathbf
v_\alpha\rangle$. For a field depending only on $z$ they are directed
along $z$ and do not enter the horizontal balance.

The force $\mathbf f_\alpha$ is the ponderomotive force with which the
waves act on the component. Its first three terms have obvious
analogues in an electron--ion plasma. The last term, which we call the
collisional correlation force, is specific to the medium under
consideration. It arises because the friction force is proportional to
the product $n_\alpha n_\beta$. In an electron--ion plasma with
immobile ions there is no such term. The sum $\sum_\alpha\mathbf
f_\alpha$ vanishes up to gradients of mean quantities, as it should by
conservation of total momentum. The wave magnetic field $\mathbf
B^{(1)}$ vanishes for the quasi-electrostatic waves considered in
Sects.~\ref{sec:homog} and \ref{sec:layer}. The corresponding term is
retained in \eqref{eq:f} for generality.

\subsection{Exact solution for the mean fluxes}\label{ssec:vexact}

Equation \eqref{eq:bal2} has the same form as the linear equation
\eqref{eq:Lv}. Only the coefficient $a_\alpha$, which is now real, and
the right-hand side have changed. Its solution is therefore given by the
same formulas \eqref{eq:SM}--\eqref{eq:Delta},
\begin{equation}
\bm\Gamma_\alpha=\frac{1}{m_\alpha}\,\T_\alpha(a_\alpha)\,\mathbf G_\alpha,
\qquad a_\alpha=\nu_{\alpha\beta}+\gamma .
\label{eq:GamT}
\end{equation}
The solution is exact for any $\nu_{\alpha\beta}$, $\gamma$,
$\omega_{B\alpha}$, $\Omega_0$, $q$ and any field direction. The
approximation $\gamma\ll\nu$, usual for an electron--ion plasma, is
insufficient here. It will be shown below that it is not satisfied for
the heavy component, so the exact formula is essential.

\paragraph{Absence of vertical fluxes in a thin layer.} Formula
\eqref{eq:GamT} simplifies in the geometry of a thin layer, when the
mean fields depend only on $z$ and the horizontal scales are much
larger than the layer thickness. From $\nabla\cdot\mathbf j=0$ it
follows that $j_z=\mathrm{const}=0$. Moreover, the mean vertical flux of
each species must vanish separately, otherwise particles would
accumulate at the boundaries of the layer, so $\Gamma_{\alpha z}=0$.
The vertical component of \eqref{eq:bal2} then determines not
$\Gamma_{\alpha z}$ but the vertical force (the field
$\langle E_z\rangle$ and the pressure gradient) that keeps the
particles in the layer. The horizontal components with
$\Gamma_{\alpha z}=0$ give
\begin{equation}
\Gamma_{\alpha x}=\frac{a_\alpha G_{\alpha x}+W_{\alpha z}G_{\alpha y}}
{m_\alpha(a_\alpha^2+W_{\alpha z}\varsigma_\alpha)},\qquad
\Gamma_{\alpha y}=\frac{a_\alpha G_{\alpha y}-\varsigma_\alpha G_{\alpha x}}
{m_\alpha(a_\alpha^2+W_{\alpha z}\varsigma_\alpha)},\qquad
\varsigma_\alpha=W_{\alpha z}-q\Omega_0 .
\label{eq:Gam}
\end{equation}
Only the vertical component of the generalized rotation
$W_{\alpha z}=2\Omega_0+\omega_{B\alpha}b_z$ enters \eqref{eq:Gam}. The
horizontal components of an inclined field do not enter the horizontal
balance of the mean fluxes. This considerably simplifies the further
analysis, since Ohm's law of the layer depends on the field tilt only
through $B_z$. Formula \eqref{eq:Gam} was checked by direct numerical
solution (Appendix~\ref{app:codes}).

\subsection{Limiting cases for a two-component medium}\label{ssec:vlimits}

In the limit $|a_\alpha|\gg|W_{\alpha z}|$ (weak field without rotation)
the flux is directed along the force,
$\bm\Gamma_\alpha=\mathbf G_\alpha/(m_\alpha a_\alpha)$. For the wave
part with $\gamma\to0$ this gives the well-known formula
$n^{(0)}\langle\mathbf v^{(2)}\rangle=
-n^{(0)}\langle(\mathbf v^{(1)}\nabla)\mathbf v^{(1)}\rangle/\nu$. In the
opposite, drift limit $a_\alpha\to0$ the flux is directed across the
force,
$\Gamma_{\alpha x}=G_{\alpha y}/(m_\alpha \varsigma_\alpha)$,
$\Gamma_{\alpha y}=-G_{\alpha x}/(m_\alpha W_{\alpha z})$. In general the
flux is rotated relative to the force by an angle of order
$\arctan(\omega_{q\alpha}/a_\alpha)$, where $\omega_{q\alpha}$ denotes
the magneto-epicyclic frequency \eqref{eq:wq}.

The two components of the medium fall into different regimes. For the
dust $a_1=\nu_{12}+\gamma\simeq\nu_{12}\sim\tau_{\rm opt}\Omega_0$, i.e.
$a_1\sim\omega_{q1}$. Neither limit applies, and the general formula
\eqref{eq:Gam} is needed. For the bodies $a_2=\nu_{21}+\gamma$, where
the frequency $\nu_{21}=(\rho_1/\rho_2)\nu_{12}$ \eqref{eq:nucons} is
negligibly small. Hence $a_2\simeq\gamma$, and for $\gamma\ll\varkappa$
the bodies are in the drift limit,
\begin{equation}
\Gamma_{2x}\simeq\frac{G_{2y}}{m_2(2-q)\Omega_0},\qquad
\Gamma_{2y}\simeq-\frac{G_{2x}}{2m_2\Omega_0}.
\label{eq:Gam2}
\end{equation}
This is the Coriolis drift of the matter of the layer as a whole. The
condition $\gamma\ll\nu$, natural for an electron--ion plasma, is not
satisfied for the bodies ($\nu_{21}\ll\gamma$). However, for
$\gamma\to0$ the general formula \eqref{eq:Gam} leads to the same result
\eqref{eq:Gam2}, and it is this limit that is used in deriving Ohm's
law in Sect.~\ref{sec:ohm}.

\paragraph{Instability of the mean flux.} The exact solution reveals a
feature that is lost in the approximate approach. The denominator of
\eqref{eq:Gam} vanishes for $a_\alpha^2=-W_{\alpha z}\varsigma_\alpha$,
i.e. for $\gamma=-\nu_{\alpha\beta}+\sqrt{-W_{\alpha z}\varsigma_\alpha}$.
The mean flux can grow if $0<W_{\alpha z}<q\Omega_0$ (for Keplerian
rotation this means $-2<\omega_{B\alpha}b_z/\Omega_0<-1/2$) and if, in
addition, $-W_{\alpha z}\varsigma_\alpha>\nu_{\alpha\beta}^2$. This is a
local analogue of the radial instability of charged dust grains in a
magnetosphere \cite{MHH82,NH82}, since the square of the
magneto-epicyclic frequency of the dust becomes negative. For
micron-sized ring dust $|\omega_{B1}|\sim10^{-3}\Omega_0$, and there is
no instability. Everywhere below we assume $W_{1z}\varsigma_1>0$. In the
presence of an ambient plasma (Sect.~\ref{sec:est}) the equilibrium
field is set by corotation, and the instability condition changes
\cite{NH82}.

Without rotation and self-gravity ($G=0$, $\Omega_0=0$) and with an
immobile heavy component the current \eqref{eq:jN} reduces to the known
result for an electron--ion plasma \cite{V74}. In this case
$\mathbf W=\omega_B\bh$, the term $\mathbf W(\mathbf W\cdot\mathbf F)$
gives a component of the correlation $\langle n^{(1)}\mathbf
v^{(1)}\rangle\propto(\bm\kappa\mathbf H)\mathbf H$, and the term
$a(\mathbf F\times\mathbf W)$ gives a drift
$\propto[\bm\kappa\bm\omega_e]/\nu$. The exact formula \eqref{eq:lemma}
also contains all higher orders in $\omega_B/a$.

\subsection{Generalized Ohm's law}\label{sec:ohm}

We now derive Ohm's law for the layer. Let the mean field
$\mathbf H=(H_x,H_y,0)$ depend only on $z$, so that the current
$\mathbf J=(c/4\pi)\nabla\times\mathbf H$ is horizontal. We add the
equations \eqref{eq:bal2} for the two species. The electric field then
cancels because of quasineutrality \eqref{eq:qn}, friction cancels
because of momentum conservation \eqref{eq:nucons}, and
$\sum_\alpha\mathbf f_\alpha=0$. The Lorentz force gives
$\sum_\alpha m_\alpha\omega_{B\alpha}\bm\Gamma_\alpha\times\bh=\mathbf J
\times\mathbf B/c$. For the horizontal components we obtain
\begin{equation}
\frac{B_z}{c}J_y+2\Omega_0P_y-\gamma P_x=0,\qquad
-\frac{B_z}{c}J_x-(2-q)\Omega_0P_x-\gamma P_y=0,\qquad
\mathbf P=m_1\bm\Gamma_1+m_2\bm\Gamma_2 .
\label{eq:tot}
\end{equation}
The meaning of these relations is simple. The Lorentz force acting on
the mean current is balanced by the Coriolis force of the drift of the
layer matter as a whole. As in \eqref{eq:Gam}, only $B_z$ enters here.

Let $\bar{\mathbf v}_2=\bm\Gamma_2/n_2^{(0)}$ denote the mean velocity
of the bodies. From $\mathbf J=Q_1\bm\Gamma_1+Q_2\bm\Gamma_2$ and
\eqref{eq:qn} it follows that $\bm\Gamma_1=\mathbf J/Q_1+n_1^{(0)}
\bar{\mathbf v}_2$, i.e. the dust flux consists of the current and of
the transport together with the bodies. We substitute this expression
into Eq.~\eqref{eq:bal2} for the dust and eliminate $\bar{\mathbf v}_2$
with the help of \eqref{eq:tot}. For $\gamma\to0$ Ohm's law takes the
form
\begin{equation}
E_x=\frac{J_x}{\sigma}+\frac{4\pi}{c^2}D_xJ_y+\mathcal E_{Nx},\qquad
E_y=\frac{J_y}{\sigma}-\frac{4\pi}{c^2}D_yJ_x+\mathcal E_{Ny},\qquad
\bm{\mathcal E}_N=-\frac{\mathbf f_1}{Q_1n_1^{(0)}},
\label{eq:ohm}
\end{equation}
\begin{equation}
\sigma=\frac{\omega_{p1}^2}{4\pi\nu_{12}},\qquad
D_x=-\frac{c^2}{\omega_{p1}^2}\,W_{1z}\Big(1-\frac{\rho_1}{\rho}
\frac{W_{1z}}{2\Omega_0}\Big),\qquad
D_y=-\frac{c^2}{\omega_{p1}^2}\,\varsigma_1\Big(1-\frac{\rho_1}{\rho}
\frac{\varsigma_1}{(2-q)\Omega_0}\Big),
\label{eq:Dxy}
\end{equation}
where $\rho=\rho_1+\rho_2$. The quantity $\bm{\mathcal E}_N$ is the wave
EMF, i.e. the ponderomotive force acting on the dust divided by its
charge. For $\bh=\ez$, up to $O(\rho_1/\rho_2)$, the coefficients can be
written in the symmetric form
$D_x\simeq-c^2\Omega_1\Omega_2/(2\Omega_0\omega_{p1}^2)$,
$D_y\simeq-c^2b_1b_2/((2-q)\Omega_0\omega_{p1}^2)$.

Ohm's law \eqref{eq:ohm} has the following properties.
\begin{enumerate}
\item \emph{Conductivity.} The magnetic diffusivity
$\eta=c^2/(4\pi\sigma)=c^2\nu_{12}/\omega_{p1}^2$ is determined by
dust--body collisions. The current is carried by the dust and the
dust is scattered by the bodies.
\item \emph{Inertial--Coriolis terms.} There is no Hall term in Ohm's
law linear in $\mathbf J$. Its place is taken by the terms $D_{x,y}$,
which originate from inertia and the Coriolis force. For
$|\omega_{B1}|\ll\Omega_0$ we have
$D_x\simeq-2\Omega_0c^2/\omega_{p1}^2$,
$D_y\simeq-(2-q)\Omega_0c^2/\omega_{p1}^2$, and
$|D_{x,y}|/\eta\sim\Omega_0/\nu_{12}$. Since $D_x,D_y<0$, by themselves
they produce stable field oscillations. For $\hat\alpha=0$ it follows
from \eqref{eq:final} that
$(\lambda+\eta K_z^2)^2=D_yK_z^2(q\Omega_0-D_xK_z^2)<0$. The usual Hall
term $\mathbf J\times\mathbf H/(Q_1n_1c)$ is quadratic in the field.
\item \emph{Field tilt} enters Ohm's law only through $B_z$ and
$W_{1z}$.
\item \emph{Ambient plasma.} If electrons and ions with conductivity
$\sigma_{\rm pl}$ are present in addition to the dust, the total
conductivity is $\sigma_{\rm tot}=\sigma+\sigma_{\rm pl}$. The source of
the EMF is still the nonlinear current of the dust, so the effective
EMF equals $\bm{\mathcal E}_N\sigma/\sigma_{\rm tot}$, and the magnetic
diffusivity equals $c^2/(4\pi\sigma_{\rm tot})$. Both quantities
decrease by the same factor, and the ratio
$|\alpha|/\eta=4\pi\sigma|\bm{\mathcal E}_N|/(c|\mathbf H|)$ does not
depend on the plasma. Therefore the generation criterion
(Sect.~\ref{sec:est}) is not changed by the addition of plasma. The
plasma, however, breaks the quasineutral coupling of the dust and the
bodies (Table~\ref{tab:neglect}).
\end{enumerate}

\subsection{Induction equation for the plasma layer}\label{ssec:induction}

We define the tensor $\hat\alpha$ by the relation
$c\,\bm{\mathcal E}_{N\perp}=-\hat\alpha\mathbf H_\perp$. Its explicit
form is given in Sects.~\ref{sec:homog} and \ref{sec:layer}.
Substituting \eqref{eq:ohm} into \eqref{eq:maxwell} and using
$\nabla\times(\mathbf U_0\times\mathbf H)=-q\Omega_0H_x\ey$, we obtain the
induction equation for the mean magnetic field,
\begin{equation}
\begin{aligned}
\frac{\partial H_x}{\partial t}&=-\frac{\partial}{\partial z}
\big(\alpha_{yx}H_x+\alpha_{yy}H_y\big)
+\eta\frac{\partial^2H_x}{\partial z^2}
+\frac{\partial}{\partial z}\Big(D_y\frac{\partial H_y}{\partial z}\Big),\\
\frac{\partial H_y}{\partial t}&=-q\Omega_0H_x+\frac{\partial}{\partial
z}\big(\alpha_{xx}H_x+\alpha_{xy}H_y\big)
+\eta\frac{\partial^2H_y}{\partial z^2}
-\frac{\partial}{\partial z}\Big(D_x\frac{\partial H_x}{\partial z}\Big).
\end{aligned}
\label{eq:final}
\end{equation}
In a stratified layer the coefficients depend on $z$, so the
derivatives are taken of the fluxes. Equation \eqref{eq:final} contains
all the elements of a mean-field dynamo, namely the $\alpha$ effect, the
$\Omega$ effect (the term $-q\Omega_0H_x$) and diffusion, and in
addition the inertial--Coriolis terms, which are absent in
magnetohydrodynamics.

To see which generation regimes Eq.~\eqref{eq:final} admits, we consider
the simplest case of constant coefficients. For modes
$e^{iK_zz+\lambda t}$ with a diagonal $\hat\alpha$ and $D_{x,y}=0$
\begin{equation}
(\lambda+\eta K_z^2)^2=iK_z\alpha_{yy}q\Omega_0+K_z^2\alpha_{xx}\alpha_{yy}.
\label{eq:disp}
\end{equation}
For $q=0$ this is an $\alpha^2$ dynamo, and growth is possible only for
$\alpha_{xx}\alpha_{yy}>0$. For $q\ne0$ and $|\alpha_{xx}|K_z\ll
q\Omega_0$ this is an $\alpha\Omega$ dynamo with the dynamo number
$N_D=\alpha_{yy}q\Omega_0/(\eta^2K_z^3)$. Here the collision frequency
does not enter the criterion of the $\alpha^2$ dynamo, since
$\alpha\propto\nu_{12}$ and $\eta\propto\nu_{12}$,
\begin{equation}
\mathcal R\equiv\frac{L\alpha}{\eta}=\frac{L\,\omega_{p1}^2}{c^2}\,
\frac{\alpha}{\nu_{12}} .
\label{eq:crit}
\end{equation}
Uniform coefficients, however, require the waves to propagate
predominantly in one direction (Sect.~\ref{sec:homog}). A
self-consistent formulation for the layer, which does not need this
assumption, is given in Sect.~\ref{sec:layer}.

\section{Wave EMF in a homogeneous medium}\label{sec:homog}

In Ohm's law \eqref{eq:ohm} the wave EMF $\bm{\mathcal E}_N$ remained
undetermined. The aim of this section is to calculate it for the
eigenwaves of a homogeneous medium, i.e. for the gravitational--epicyclic
waves of the bodies of Sect.~\ref{ssec:H2}. The key idea is to describe
the dust not by its total velocity but by its velocity relative to the
bodies (the slip). For $\rho_1\ll\rho_2$ and quasineutrality the dust
follows the bodies almost exactly. A small deviation of its velocity
from that of the bodies is caused by the Lorentz force acting on the
dust carried along by the wave, and the friction of the dust against
the bodies together with this deviation produces the EMF. First we list
the assumptions on which the calculation is based, namely the
quasineutrality of the waves, the smallness of the dust density compared
with the density of the bodies, and the absence of magnetization of the
bodies (Sect.~\ref{ssec:hassume}). Then we derive a closed formula for
the EMF that is valid for any frequency of dust--body collisions and for
any magnitude and direction of the magnetic field
(Sect.~\ref{ssec:hclosed}). From it we obtain explicit first-order
coefficients of the $\alpha$ effect and their relation to the helicity
of the body waves (Sect.~\ref{ssec:hfirst}), as well as the exact
dependence on the collision frequency and on the field strength
(Sect.~\ref{ssec:hexact}). Section~\ref{ssec:hQ2} shows that the charge
of the bodies does not affect the result, and Sect.~\ref{ssec:homgen}
discusses the conditions under which generation is possible in a
homogeneous medium.

\subsection{Assumptions about the waves and the components of the
medium}\label{ssec:hassume}

We assume that in the self-gravitating plasma the dust is light and
strongly charged, while the bodies are massive and almost uncharged. The
calculation of the EMF then rests on the following assumptions.

\emph{Quasineutrality of the waves.} The wave frequency is small
compared with the plasma frequency of the dust, $\omega\ll\omega_{p1}$.
Charge separation in the wave is then negligible, and the relative
density perturbations of both components are equal,
$n_1^{(1)}/n_1^{(0)}=n_2^{(1)}/n_2^{(0)}\equiv\tilde n$.

\emph{Small mass fraction of the dust.} The dust density is small
compared with the density of the bodies, $\rho_1/\rho_2\ll1$. Therefore
the motion of the bodies is determined by their own gravity, pressure
(velocity dispersion $V_{T2}$), rotation and shear. The drag of the
bodies by the dust and the electric force acting on the bodies give
corrections of order $\rho_1/\rho_2$. To leading order the body wave is
described by formulas \eqref{eq:U}, \eqref{eq:bq} independently of the
dust, and the dust moves in the given field of this wave.

\emph{Unmagnetized bodies.} The gyrofrequency of the bodies is small
compared with the rotation frequency, $|\omega_{B2}|\ll\Omega_0$, so that
$\mathbf W_2=2\bm\Omega_0$ (Sect.~\ref{ssec:frame}). No restrictions are
imposed on the magnetization of the dust,
$\mathbf W_1=2\bm\Omega_0+\mathbf w$, where
$\mathbf w=Q_1\mathbf B/(m_1c)=\omega_{B1}\bh$ denotes the gyrofrequency
vector of the dust. It is this that makes it possible to obtain the EMF
exactly in the field.

As in Sect.~\ref{sec:hel}, all first-order perturbations (velocities,
densities, potentials) are taken to be proportional to
$\exp(i\mathbf k\mathbf r-i\omega t)$.

\subsection{Dust slip and exact formula for the EMF}\label{ssec:hclosed}

We write the dust velocity as $\mathbf v_1=\tilde n(\mathbf U+\bm\delta)$,
where $\bm\delta$ denotes the slip of the dust relative to the bodies.
We write the potential of the forces acting on the dust as
$\Phi_1=\Phi_2+\chi\tilde n$, where $-i\mathbf k\Phi_1$ is the sum of
the electric force, the gravitational force and the pressure force.
Subtracting the equation of motion of the bodies from that of the dust,
we obtain a closed problem for the slip,
\begin{equation}
a_1\bm\delta-\bm\delta\times\mathbf W_1-q\Omega_0\delta_x\ey=
\mathbf U\times\mathbf w-i\mathbf k\chi,\qquad \mathbf k\bm\delta=0,
\qquad a_1=\nu_{12}-i\omega .
\label{eq:slip}
\end{equation}
The second relation expresses quasineutrality. The continuity equations
of the dust and of the bodies coincide, and therefore the slip is
incompressible. For $\mathbf w=0$ the problem has only the trivial
solution $\bm\delta=0$, $\chi=0$, i.e. the dust moves together with the
bodies. The only source of the slip is the Lorentz force
$\mathbf U\times\mathbf w$ acting on the dust carried along by the body
wave. The solution of \eqref{eq:slip} is constructed with the tensor
$\T_1$ \eqref{eq:SM} and a projector that ensures the condition
$\mathbf k\bm\delta=0$,
\begin{equation}
\bm\delta=\hat{\mathcal P}_1\T_1(\mathbf U\times\mathbf w),\qquad
i\chi=\frac{\mathbf k\T_1(\mathbf U\times\mathbf w)}{\mathbf k\T_1\mathbf
k},\qquad
\hat{\mathcal P}_1\mathbf X=\mathbf X-\frac{\mathbf k\mathbf X}
{\mathbf k\T_1\mathbf k}\,\T_1\mathbf k .
\label{eq:delta}
\end{equation}

Now the ponderomotive force can be calculated. In a homogeneous medium
the force \eqref{eq:f} acting on the dust equals
$\mathbf f_1=-m_1n_1^{(0)}\big[\langle\tilde n\nabla\Phi_1\rangle+\nu_{12}
\langle\tilde n\,\bm\delta\rangle\big]$. The term
$\langle\tilde n\nabla\Phi_2\rangle$ vanishes, since $\Phi_2$
oscillates in phase with $\tilde n$. Hence
\begin{equation}
\frac{Q_1}{m_1}\bm{\mathcal E}_N=\langle\tilde n^2\rangle\,\Re\big[
i\mathbf k\chi+\nu_{12}\bm\delta\big]
=\langle\tilde n^2\rangle\,\Re\Big[\nu_{12}\T_1\mathbf f_w+
\frac{\mathbf k\T_1\mathbf f_w}{\mathbf k\T_1\mathbf k}\big(\mathbf k-
\nu_{12}\T_1\mathbf k\big)\Big],\qquad \mathbf f_w=\mathbf U\times\mathbf w .
\label{eq:Eclosed}
\end{equation}
Formula \eqref{eq:Eclosed} expresses the EMF through the response tensor
of the dust and the polarization of the body wave. It is exact in the
collision frequency $\nu_{12}$, in the field strength $\omega_{B1}$ and
in the field direction. Only corrections of order $\rho_1/\rho_2$ and
$\omega^2/\omega_{p1}^2$ are neglected. This was confirmed by comparison
with a direct numerical solution of the full linear problem, in which
the dust and the bodies are described by the complete equations
\eqref{eq:mom} with mutual friction and finite $\omega_{p1}$,
$\rho_1/\rho_2$, $V_{T1}$, and the waves are found as eigenmodes. The
discrepancy is $(2$--$7)\cdot10^{-3}$ for $\rho_1/\rho_2=10^{-3}$ and
decreases in proportion to this parameter, namely $2\cdot10^{-4}$,
$2\cdot10^{-5}$, $2\cdot10^{-6}$ for $\rho_1/\rho_2=10^{-4},10^{-5},
10^{-6}$.

The physical meaning of the EMF is clarified by an identity that also
follows from \eqref{eq:slip},
\begin{equation}
\frac{Q_1}{m_1}\bm{\mathcal E}_N=-\langle\tilde n\,\partial_t\mathbf
v_1\rangle+\langle\tilde n\mathbf v_1\rangle\times\mathbf W_1
+q\Omega_0\langle\tilde nv_{1x}\rangle\ey ,
\label{eq:Eexact}
\end{equation}
i.e. the EMF is the sum of the inertial, Coriolis, Lorentz and shear
forces acting on the dust motion correlated with the density
perturbation.

\subsection{Weak field and weak friction}\label{ssec:hfirst}

The most transparent results are obtained to lowest order in friction
and field. We define the tensor $\hat\alpha$ (its horizontal block) by
the relation $c\bm{\mathcal E}_{N\perp}=-\hat\alpha\mathbf H_\perp$ for
the field $\mathbf B=B_0\ez+\mathbf H_\perp$, i.e.
$\alpha_{ij}=-\partial[(Q_1/m_1)\mathcal E_{Ni}]/\partial w_j$ at
$\mathbf w=\omega_{B1}(\mathbf H_\perp/B_0+\ez)$, and average the
spectrum over $\pm k_x$. The expansion of \eqref{eq:Eclosed} in
$\nu_{12}$ and $\omega_{B1}$ gives a diagonal tensor
\begin{equation}
\hat\alpha=\begin{pmatrix}\alpha_{xx}&0\\0&\alpha_{yy}\end{pmatrix}
+O(\nu_{12}^2,\,\nu_{12}\omega_{B1}),
\label{eq:Ealpha}
\end{equation}
\begin{equation}
\begin{aligned}
\alpha_{yy}&=\nu_{12}\langle\tilde n^2\rangle\,
\frac{(2-q)\Omega_0}{\omega^2-\varkappa^2}
\frac{\omega_s^2}{k^2}\,\frac{k_z}{\omega},\\
\alpha_{xx}&=\nu_{12}\langle\tilde n^2\rangle\,
\frac{\Omega_0\,\omega_s^4k_z}{k^4\omega^3\Delta^2}
\Big[2\big(k_z^2\Delta-k_x^2\varkappa^2\big)-(4-q)
\frac{k_x^2\omega_s^2}{k^2}\,\frac{k^2\Delta-k_x^2
\varkappa^2}{\Delta}\Big].
\end{aligned}
\label{eq:alphares}
\end{equation}
To check the expansion, we note that for
$\nu_{12}=\omega_{B1}=10^{-4}\Omega_0$ the exact calculation gives
$\alpha_{xx}/\nu_{12}=-0.3734$, $\alpha_{yy}/\nu_{12}=0.3094$ on the
acoustic branch and $-27.757$, $-0.656$ on the epicyclic branch
(parameters of Table~\ref{tab:homog}), while formulas
\eqref{eq:alphares} give the close values $-0.3738$, $0.3092$ and
$-27.804$, $-0.656$.

Several general conclusions follow from \eqref{eq:alphares}.
\begin{enumerate}
\item The tensor $\hat\alpha$ is proportional to $\nu_{12}$. Without
dust--body collisions there is no effect. The reason is that for
$\nu_{12}=0$ the slip is purely reactive, while the friction on the
unperturbed motion cancels to first order in $\nu_{12}$. The EMF
requires both the dust slip caused by the Lorentz force and friction.
\item The EMF is proportional to $\omega_{B1}H/B_0=Q_1H/(m_1c)$, i.e. to
the Lorentz force acting on the dust. The tensor $\hat\alpha$ itself
does not depend on $B_0$ to first order.
\item Since $\alpha\propto k_z/\omega$, the coefficients change sign
together with the direction of wave propagation along $\bm\Omega_0$.
\item The coefficient $\alpha_{yy}\propto(2-q)\Omega_0$ is determined by
the epicyclic motion. Self-gravity enters through $\omega_s^2$ and the
frequency $\omega(k)$ from \eqref{eq:bq}.
\item On the acoustic branch $\alpha_{xx}\alpha_{yy}<0$, and on the
epicyclic branch $\alpha_{xx}\alpha_{yy}>0$. The possibility of an
$\alpha^2$ dynamo \eqref{eq:disp} depends on this.
\end{enumerate}

\paragraph{Relation to helicity.} Comparing \eqref{eq:alphares} with
\eqref{eq:H2}, we arrive at a relation that is exact to first order,
\begin{equation}
\alpha_{yy}=-\nu_{12}\,\tau_h^2\,\mathcal H_2,\qquad
\tau_h^2=\frac{(\omega^2-\varkappa^2)\,k^2}{2\varkappa^2\omega_s^2k_x^2}.
\label{eq:aH}
\end{equation}
This is a direct analogue of formula \eqref{eq:SKR} of the turbulent
dynamo. The coefficient $\alpha_{yy}$ is proportional to the helicity of
the body waves. There are, however, several differences. First, the
correlation time is replaced by the quantity $\nu_{12}\tau_h^2$, since
the EMF is produced by the friction of the dust against the bodies and
is absent without collisions. Second, $\tau_h^2$ changes sign together
with $\omega^2-\varkappa^2$. On the acoustic branch $\alpha_{yy}$ and
$\mathcal H_2$ have opposite signs, as in \eqref{eq:SKR}, whereas on the
epicyclic branch they have the same sign. Third, the coefficient
$\alpha_{xx}$ cannot be expressed through the helicity, since it
contains the correlation $\langle\tilde n\,\partial_x\chi\rangle$ of the
compressible motion. For the parameters of Table~\ref{tab:homog} on the
acoustic branch $\mathcal H_2=-0.513$, $\tau_h^2=0.603$ and
$-\tau_h^2\mathcal H_2=0.309=\alpha_{yy}/\nu_{12}$. On the epicyclic
branch $\mathcal H_2=-0.760$, $\tau_h^2=-0.864$,
$\alpha_{yy}/\nu_{12}=-0.656$.

\subsection{Exact dependence on friction and field}\label{ssec:hexact}

The first-order formulas give only a qualitative picture, since in dense
layers $\nu_{12}\sim\tau_{\rm opt}\Omega_0\sim\omega$. The exact values
of the coefficients calculated from the full linear model are given in
Table~\ref{tab:homog}. As the collision frequency increases, the
diagonal elements first grow in absolute value and then decrease
($\alpha_{yy}$ on the acoustic branch changes sign in the process), and
for $\nu_{12}\gg\omega$ the tensor becomes almost antisymmetric,
$\alpha_{xy}\simeq-\alpha_{yx}$. In this regime the dust is rigidly
coupled to the bodies and transports the field. The antisymmetric part
of the tensor describes the advection of the field along the preferred
direction of the spectrum.

\begin{table}[!htbp]
\centering\small
\caption{Coefficients $\hat\alpha/\langle\tilde n^2\rangle$ (in units of
$\Omega_0/k$) from the full linear model, $q=3/2$, $k_x/k=0.8$,
$k_z/k=0.6$, $\omega_{G2}^2=1.5\Omega_0^2$, $kV_{T2}=1.5\Omega_0$,
$\omega_{B1}=3\cdot10^{-3}\Omega_0$, $\rho_1/\rho_2=10^{-3}$,
$\omega_{p1}=100\Omega_0$. The row ``1st order'' is obtained from
formulas \eqref{eq:alphares} with $\nu_{12}=\Omega_0$. The closed
formula \eqref{eq:Eclosed} agrees with the table to within
$(2$--$7)\cdot10^{-3}$.}
\label{tab:homog}
\begin{tabular}{lcccc|cccc}
\toprule
& \multicolumn{4}{c|}{acoustic branch, $\omega=1.26\,\Omega_0$}
& \multicolumn{4}{c}{epicyclic branch, $\omega=0.41\,\Omega_0$}\\
$\nu_{12}/\Omega_0$ & $\alpha_{xx}$ & $\alpha_{xy}$ & $\alpha_{yx}$ &
$\alpha_{yy}$ & $\alpha_{xx}$ & $\alpha_{xy}$ & $\alpha_{yx}$ &
$\alpha_{yy}$\\
\midrule
1st order & $-0.374$ & 0 & 0 & $0.309$ & $-27.8$ & 0 & 0 & $-0.656$\\
0.01 & $-0.0036$ & 0.000 & 0.000 & 0.0031 & $-0.267$ & 0.002 & $-0.002$ &
$-0.0065$\\
0.1 & $-0.036$ & $-0.004$ & $-0.002$ & 0.030 & $-2.12$ & 0.18 & $-0.14$ &
$-0.053$\\
0.3 & $-0.103$ & $-0.026$ & $-0.019$ & 0.070 & $-2.52$ & 0.61 & $-0.48$ &
$-0.075$\\
1 & $-0.247$ & $-0.032$ & $-0.115$ & 0.013 & $-1.47$ & 0.93 & $-0.82$ &
$-0.071$\\
3 & $-0.250$ & 0.204 & $-0.275$ & $-0.075$ & $-0.66$ & 1.06 & $-1.03$ &
$-0.038$\\
10 & $-0.099$ & 0.338 & $-0.347$ & $-0.036$ & $-0.21$ & 1.08 & $-1.08$ &
$-0.012$\\
\bottomrule
\end{tabular}
\end{table}

\begin{figure}[!tbp]
\centering
\includegraphics[width=\textwidth]{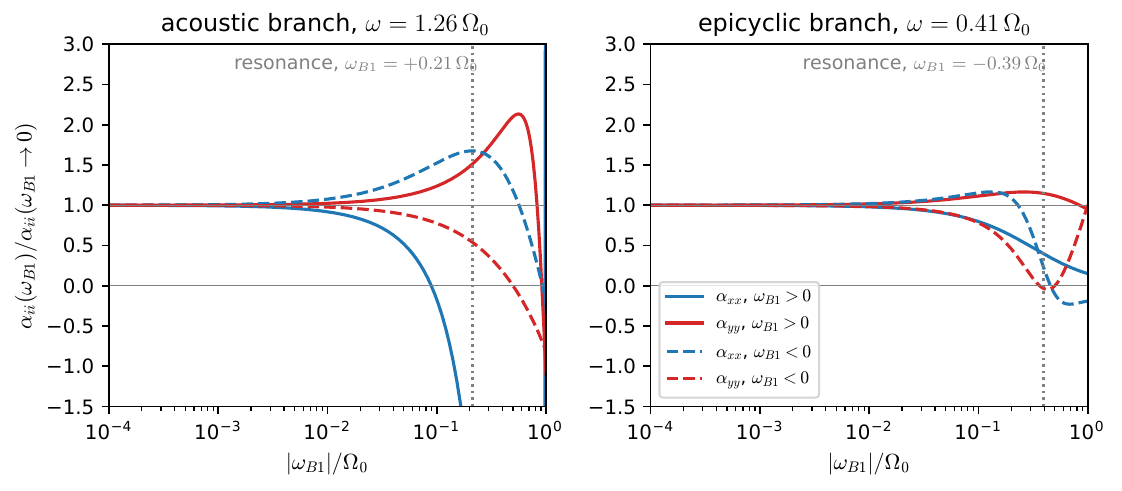}
\caption{Exact dependence of $\alpha_{xx}$ and $\alpha_{yy}$ on the
dust gyrofrequency (formula \eqref{eq:Eclosed}, $\nu_{12}=0.3\Omega_0$,
other parameters as in Table~\ref{tab:homog}), normalized to the
weak-field limit. Solid lines correspond to $\omega_{B1}>0$, dashed lines
correspond to $\omega_{B1}<0$. The dotted lines mark the
magneto-epicyclic resonance of the dust \eqref{eq:res}.}
\label{fig:wB}
\end{figure}

The dependence on the field strength is shown in Fig.~\ref{fig:wB}. The
ratio $\alpha_{ii}(\omega_{B1})/\alpha_{ii}(0)$ differs from unity by
2--8\% for $|\omega_{B1}|=10^{-2}\Omega_0$ and by 10--50\% for
$|\omega_{B1}|=0.1\Omega_0$. The exception is $\alpha_{xx}$ on the
acoustic branch for $\omega_{B1}>0$, which changes sign already at
$\omega_{B1}\approx0.09\Omega_0$. The first correction is odd in
$\omega_{B1}$, i.e. it depends on the sign of the dust charge and on the
field direction. The most prominent feature of the curves is the
magneto-epicyclic resonance of the dust \eqref{eq:res}. For $\bh=\ez$
the condition $\omega^2=W_{1z}(W_{1z}-q\Omega_0)$ is satisfied at
$\omega_{B1}=+0.21\Omega_0$ on the acoustic branch and at
$\omega_{B1}=-0.39\Omega_0$ on the epicyclic branch. Near the resonance
the expansion in $\omega_{B1}$ is not applicable, whereas formula
\eqref{eq:Eclosed} remains exact.

\subsection{Role of the ratio $Q_2/(m_2\sqrt G)$}\label{ssec:hQ2}

In the theory of self-gravitating plasma a special place is occupied by
the case $Q/m\sim\sqrt G$, when the electric and gravitational forces
between particles are comparable. It is natural to ask whether this
case affects the $\alpha$ effect. The answer is negative, since the
charge of the bodies does not enter formula \eqref{eq:Eclosed}. The
bodies affect the EMF only through the frequency and polarization of
their wave \eqref{eq:U}, \eqref{eq:bq}, and these are determined by
gravity, pressure, rotation and shear. The reason is quasineutrality.
The electric field of the wave adjusts itself so that the dust follows
the bodies, and the electric force per unit mass of the bodies is
smaller than that for the dust by the factor $\rho_1/\rho_2$. Therefore
the compensation case $Q_2/m_2\sim\sqrt G$ \cite[pp.~95--96]{BSY95} does
not affect the $\alpha$ effect in the quasineutral regime. Numerical
calculation confirms this. When $Q_2/(m_2\sqrt G)=\omega_{p1}
\sqrt{\rho_1/\rho_2}/\omega_{G2}$ varies from 0.077 to 25.8 (through
$\omega_{p1}$ and $\rho_1/\rho_2$), the coefficients $\alpha_{xx}$,
$\alpha_{yy}$ change by less than 0.8\%. Compensation effects are
significant only for $\omega\gtrsim\omega_{p1}$, i.e. for
non-quasineutral waves, which are not considered here.

\subsection{Generation in a homogeneous medium}\label{ssec:homgen}

We now find out under what conditions the EMF obtained leads to
generation. Since $\alpha\propto k_z/\omega$, the coefficients change
sign together with the direction of wave propagation along
$\bm\Omega_0$. Consequently, generation in a homogeneous medium is
possible only if the spectrum has a preferred direction, i.e. if the
waves propagate along $\bm\Omega_0$ predominantly in one direction.
Such a direction can be set by a localized wave source (the waves travel
away from it), by a directed particle flux, or by an instability with a
preferred direction of growth.

With uniform coefficients the induction equation \eqref{eq:final} leads
to the dispersion relation \eqref{eq:disp}. For the $\alpha\Omega$
dynamo
$\lambda=-\eta K_z^2+(1\pm i)\sqrt{K_z\alpha_{yy}q\Omega_0/2}$, and the
field grows if
\begin{equation}
N_D=\frac{|\alpha_{yy}|q\Omega_0}{\eta^2K_z^3}>2,
\label{eq:ND}
\end{equation}
where $K_z\sim\pi/L$ and $L$ denotes the size of the generation region.
For the $\alpha^2$ dynamo the condition $L\alpha/\eta\gtrsim1$
\eqref{eq:crit} does not depend on the collision frequency, whereas for
the $\alpha\Omega$ dynamo $N_D\propto1/\nu_{12}$. It is essential that
the linear $\alpha$ effect is produced by rotation and does not depend
on the field. Therefore generation starts from any seed field, and there
is no threshold in the initial field. The term proportional to
$(\bm\kappa\mathbf H)\mathbf H$ enters only as a nonlinear correction
(Sect.~\ref{ssec:egen}).

For a symmetric spectrum, when the upward and downward traveling waves
are identical (a standing wave), $\hat\alpha\equiv0$. In this case
gyrotropy can be provided only by the inhomogeneity of the medium. As
shown in the next section, in a stratified layer an odd profile
$\alpha(z)$ arises also for a standing wave.

\section{Stratified layer}\label{sec:layer}

The results of Sect.~\ref{sec:homog} refer to a homogeneous medium and to
waves whose wavelength is small compared with the layer thickness,
$k_zH\gg1$. In a thin self-gravitating layer the opposite situation is
realized. The wavelength is comparable with the thickness or exceeds it,
$kH\lesssim1$. The wave then cannot propagate vertically inside the
layer, the mode is standing, and its vertical structure must be found
from the basic equations rather than prescribed. According to
Sect.~\ref{ssec:homgen}, for a standing wave in a homogeneous medium
$\hat\alpha\equiv0$. The aim of this section is to show that vertical
stratification itself produces gyrotropy, to derive the profile
$\alpha_{ij}(z)$ without any assumptions about the wave spectrum, and to
find the generation threshold.

The derivation consists of the following steps. First the vertical
equilibrium of the layer is constructed (Sect.~\ref{ssec:stepA}), then
the vertical modes of the body waves are found (Sect.~\ref{ssec:stepB}).
After that the problem of the dust slip in an inhomogeneous layer is
solved and the local EMF is calculated (Sect.~\ref{ssec:stepC}).
Finally, the role of stratification is analyzed and the eigenvalue
problem for the induction equation, which determines the threshold, is
solved (Sect.~\ref{ssec:stepD}). At each step the result is checked
against a known limit.

The calculations are carried out for two typical cases, namely layer~I
with weak self-gravity ($g=0.058$, $k_xH=0.85$), whose profile is close
to a Gaussian, and layer~II with strong self-gravity ($g=2.93$,
$k_xH=0.5$), whose profile is close to the Spitzer profile. These
parameters correspond to Uranus' $\varepsilon$ ring and Saturn's B ring
(Sect.~\ref{sec:est}), but their choice is not essential. They represent
two limiting types of vertical structure.

\subsection{Vertical equilibrium}\label{ssec:stepA}

The bodies are held in the layer by the vertical tidal force
$-\Omega_z^2z$ and by the self-gravity of the layer. They are opposed by
the pressure $p_2=m_2n_2V_{T2}^2$. Neglecting the contribution of the
dust to the mass, from \eqref{eq:vert} we obtain
\begin{equation}
V_{T2}^2\frac{d\ln n_2^{(0)}}{dz}=-\frac{d\psi_0}{dz}-\Omega_z^2z,
\qquad \frac{d^2\psi_0}{dz^2}=4\pi Gm_2n_2^{(0)} .
\label{eq:eqA}
\end{equation}
We introduce the dimensionless variable $\zeta=z/H$, where
$H=V_{T2}/\Omega_z$ is the scale height, set
$n_2^{(0)}(z)=n_2^{(0)}(0)\,\mathcal N(\zeta)$ and introduce the
self-gravity parameter
$g=4\pi G\rho_0/\Omega_z^2=\omega_{G2}^2(0)/\Omega_z^2$. Then
\begin{equation}
\frac{d\ln\mathcal N}{d\zeta}=-\zeta-g\int_0^{\zeta}\mathcal N\,d\zeta',
\qquad \mathcal N(0)=1,\qquad \frac{\Sigma}{\rho_0}=H\int_{-\infty}^{\infty}
\mathcal N\,d\zeta .
\label{eq:phi}
\end{equation}
What matters below is not so much the density itself as the scale of
its inhomogeneity, which follows directly from the first equation of
\eqref{eq:eqA},
\begin{equation}
\frac1{L_n(z)}\equiv-\frac{d\ln n_2^{(0)}}{dz}=\frac{g_{\rm eff}(z)}{V_{T2}^2},
\qquad g_{\rm eff}=\Omega_z^2z+4\pi Gm_2\int_0^{z}n_2^{(0)}\,dz' ,
\qquad \frac{H}{L_n}=\zeta+g\int_0^\zeta\mathcal N d\zeta' .
\label{eq:Ln}
\end{equation}
This relation shows that the density gradient of the bodies is
completely determined by the effective gravity, i.e. by the sum of the
tidal force and the attraction of the layer. The function $1/L_n$ is odd
in $z$, and, as will be seen, it is this function that determines the
sign and the profile of the $\alpha$ effect.

Equations \eqref{eq:phi} have two known limits. For $g\to0$ the layer is
Gaussian, $\mathcal N=e^{-\zeta^2/2}$, $\Sigma/\rho_0H=\sqrt{2\pi}$. For
$g\to\infty$ the Spitzer layer \cite{Sp42} is obtained,
$\mathcal N=\mathrm{sech}^2(\zeta\sqrt{g/2})$,
$\Sigma/\rho_0H=2\sqrt{2/g}$. The numerical solution reproduces both
limits. For layer~I $\Sigma/\rho_0H=2.449$ (2.507 in a Gaussian layer),
and for layer~II $\Sigma/\rho_0H=1.369$.

The equilibrium of the dust is determined by quasineutrality. For
constant charges $n_1^{(0)}\propto n_2^{(0)}\propto\mathcal N$, and the
vertical ambipolar field required for this equals
$E_{0z}=(m_1/Q_1)(V_{T1}^2-V_{T2}^2)\,d\ln\mathcal N/dz$. It does not
enter the linear equations for the velocity. The collision frequency is
proportional to the density of the bodies,
$\nu_{12}(z)=\nu_0\mathcal N(\zeta)$. Since also
$\omega_{p1}^2\propto\mathcal N$, the magnetic diffusivity
$\eta=c^2\nu_{12}/\omega_{p1}^2$ does not depend on $z$, which
simplifies the threshold problem.

\subsection{Vertical modes of the body waves}\label{ssec:stepB}

Against the background of this equilibrium we consider perturbations of
the form $f(z)e^{ik_xx-i\omega t}$ with an unknown vertical structure
$f(z)$. Let $\tilde n=n_2^{(1)}/n_2^{(0)}$. For $\rho_1\ll\rho_2$ the
equations of motion, continuity and Poisson for the bodies take the form
\begin{equation}
\begin{aligned}
-i\omega v_{2x}&=-ik_x\Phi_2+2\Omega_0v_{2y},\qquad
-i\omega v_{2y}=-(2-q)\Omega_0v_{2x},\qquad
-i\omega v_{2z}=-\partial_z\Phi_2,\\
-i\omega\tilde n&+ik_xv_{2x}+\partial_zv_{2z}-\frac{v_{2z}}{L_n(z)}=0,
\qquad
(\partial_z^2-k_x^2)\psi^{(1)}=4\pi G\rho_0\mathcal N\,\tilde n,
\end{aligned}
\label{eq:vmode}
\end{equation}
where $\Phi_2=\psi^{(1)}+V_{T2}^2\tilde n$. The term $-v_{2z}/L_n$ in
the continuity equation describes the transport of the bodies across
their density gradient. This is the only place where stratification
enters the wave equations (apart from the factor $\rho_0\mathcal N$ in
the Poisson equation). At the boundaries of the computational domain the
condition that the potential decays outside the layer,
$\partial_z\psi^{(1)}=\mp|k_x|\psi^{(1)}$, is imposed. The resulting
eigenvalue problem is solved by the Chebyshev method (110 nodes,
$|z|\le7H$).

The solution was checked in three ways. First, for $g=0$, $k_x=0$ the
frequencies of vertical oscillations of an isothermal layer,
$\omega^2=j\Omega_z^2$, $j=1,2,\dots$, are obtained. Second, for
$k_xH\to0$ the fundamental mode satisfies the thin-layer dispersion
relation $\omega^2=\varkappa^2-2\pi G\Sigma k_x+O(k_x^2)$. Extrapolation
gives $(\omega^2-\varkappa^2)/k_x\to-0.3367$ and $-0.9307$ for $g=0.3$
and $1$, while the quantity $-2\pi G\Sigma$ from \eqref{eq:phi} equals
$-0.3367$ and $-0.9307$. Third, the spectra for $\pm k_x$ coincide, as
required by the symmetry with respect to a rotation by $\pi$ about the
$z$ axis.

Among the modes found we are interested in the fundamental one, i.e. the
mode that is even in $z$ and has the largest perturbation of the surface
density. The modes are normalized by the condition
$\tilde n_a^2\equiv\int\mathcal N|\tilde n|^2dz\big/\!\int\mathcal N dz=1$,
where $\tilde n(z)$ denotes the complex amplitude. The phase average
equals $\langle\tilde n^2\rangle=\tilde n_a^2/2$. All quantities in the
layer (Sect.~\ref{sec:layer} and Sect.~\ref{ssec:tilt}) are given in
units of $\tilde n_a^2$.

The properties of the fundamental mode in the two layers are different.
For layer~I $\omega=1.301\,\Omega_0$ (1.289 in the thin-layer
approximation), i.e. the mode belongs to the acoustic branch, and the
amplitude $|\tilde n|$ is almost constant across the thickness
(Fig.~\ref{fig:layer}b). For layer~II $\omega=0.686\,\Omega_0<\varkappa$,
and the mode belongs to the epicyclic branch. Self-gravity is strong
here. In an infinitely thin layer one would have
$\omega=0.50\,\Omega_0$, but the finite thickness weakens the attraction
and raises the frequency. The relative perturbation $|\tilde n|$ has
nodes at $|z|\approx1.2H$ and grows towards the edges, where
$\mathcal N\to0$, whereas the absolute perturbation
$\mathcal N|\tilde n|$ decreases there.

\subsection{Dust slip and EMF in the layer}\label{ssec:stepC}

Knowing the body mode, we can find the dust slip in the same way as in
the homogeneous medium. In the layer equations \eqref{eq:slip} take the
form
\begin{equation}
-i\omega\bm\delta=-\nabla\chi+\bm\delta\times\mathbf W_1+q\Omega_0\delta_x
\ey-\nu_{12}(z)\bm\delta+\mathbf v_2\times\mathbf w,
\qquad
ik_x\delta_x+\partial_z\delta_z-\frac{\delta_z}{L_n(z)}=0 ,
\label{eq:slipz}
\end{equation}
where $\mathbf W_1=2\Omega_0\ez+\mathbf w$, and $\mathbf v_2(z)$ is the
mode found in Sect.~\ref{ssec:stepB}. The second formula still expresses
quasineutrality for $n_1^{(0)}\propto n_2^{(0)}$. Now it contains the
inhomogeneity scale $L_n$, as does the continuity equation of the
bodies. At the edges of the domain $\delta_z=0$. The problem is solved
exactly in $\nu_{12}(z)$ and in $\mathbf w$ and is the analogue of
formula \eqref{eq:delta} for the layer. The horizontal components of the
ponderomotive force contain $\langle\tilde n\,\partial_x\tilde n\rangle=0$,
and therefore at each height
\begin{equation}
\frac{Q_1}{m_1}\bm{\mathcal E}_{N\perp}(z)=\langle\tilde n\,
\partial_x\Phi_1\rangle\ex+\nu_{12}(z)\langle\tilde n\,
\bm\delta_\perp\rangle .
\label{eq:Ez}
\end{equation}
The coefficients $\alpha_{ij}(z)$ are defined in the same way as in
\eqref{eq:Ealpha}, namely through the response of the EMF to a small
uniform tilt $\mathbf w_\perp$ of the background field $\omega_{B1}\ez$,
with the spectrum averaged over $\pm k_x$. If $\mathbf H_\perp$ depends on
$z$, the EMF is nonlocal,
$c\mathcal E_{Ni}(z)=-\int\alpha_{ij}(z,z')H_j(z')dz'$, and
$\alpha_{ij}(z)=\int\alpha_{ij}(z,z')dz'$ corresponds to the local
approximation. The kernel $\alpha_{ij}(z,z')$ was also calculated and is
used in Sect.~\ref{ssec:stepD}.

The reliability of the calculation was controlled by four checks. The
oddness $\alpha_{ij}(-z)=-\alpha_{ij}(z)$ holds to an accuracy of
$10^{-8}$, and it is obtained by itself, without any assumption about
the direction of the waves. The coefficients are linear in
$\omega_{B1}$. For $\omega_{B1}=10^{-3}$ and $10^{-4}\,\Omega_0$ they
agree to within 0.2--0.8\%. The result converges. For 100--130 nodes and
positions of the boundaries of the computational domain $Z_w=6$--$8H$
the values of $\alpha_{yy}$ at $|z|\le2H$ change by no more than
$10^{-5}$. Finally, the row sums of the kernel equal the local
$\alpha_{ij}(z)$ to an accuracy of $10^{-10}$.

\begin{figure}[!tbp]
\centering
\includegraphics[width=\textwidth]{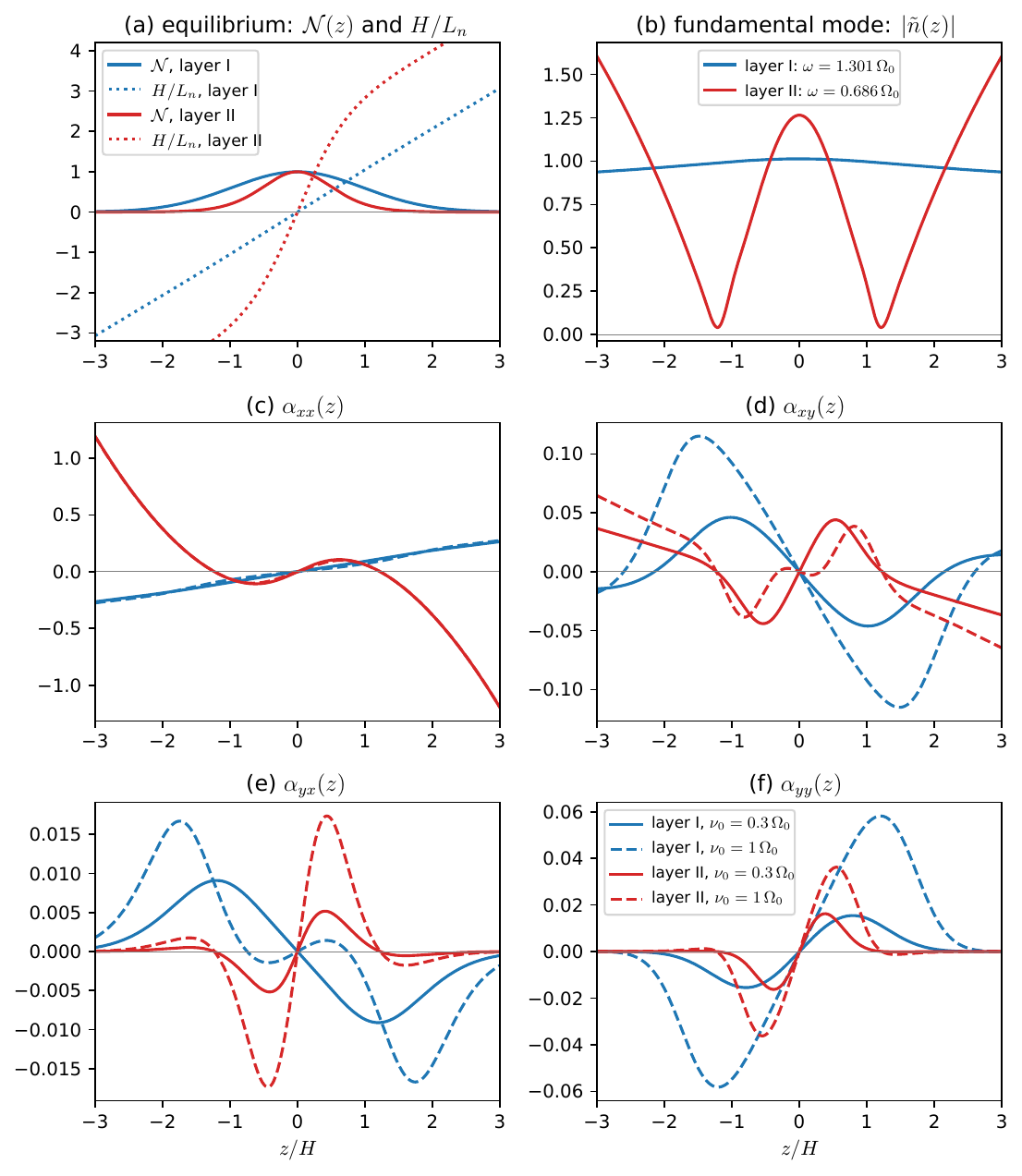}
\caption{Stratified layer, $q=3/2$, $\omega_{B1}=10^{-3}\Omega_0$.
(a) Density profile $\mathcal N(z)$ and $H/L_n=g_{\rm eff}H/V_{T2}^2$
\eqref{eq:Ln}. (b) Modulus of the relative density perturbation in the
fundamental mode, $\tilde n_a^2=1$. (c)--(f) Coefficients
$\alpha_{ij}(z)$ (units of $\tilde n_a^2\Omega_0H$). Blue lines refer to
layer~I ($g=0.058$, $k_xH=0.85$), red lines to layer~II ($g=2.93$,
$k_xH=0.5$). Solid lines correspond to $\nu_0=0.3\Omega_0$, dashed lines
correspond to $\nu_0=\Omega_0$.}
\label{fig:layer}
\end{figure}

The profiles of the coefficients are shown in Fig.~\ref{fig:layer}
(units of $\tilde n_a^2\Omega_0H$, the normalization of the modes is
described in Sect.~\ref{ssec:stepB}). They reveal three properties.
\begin{enumerate}
\item \emph{The coefficient $\alpha_{xx}(z)$.} For $\nu_0=0$ in
layer~I $\alpha_{xx}(H)=0.097$, and for $\nu_0=0.3$ and $1$ it equals
0.093 and 0.071. For layer~II $\alpha_{xx}(H)=0.064$ for all $\nu_0$.
This is a reactive contribution of stratification, which is absent in a
homogeneous medium. It grows towards the edges of the layer, where
$\nu_{12}=\nu_0\mathcal N\ll\Omega_0$ and the collisional description of
the dust breaks down, so it is physically meaningful for
$|z|\lesssim2$--$3H$. The coefficient $\alpha_{xx}$ enters the equation
for $H_y$, where it competes with the shear $q\Omega_0$ rather than with
diffusion.
\item \emph{The coefficients $\alpha_{xy}$, $\alpha_{yx}$,
$\alpha_{yy}$.} These coefficients vanish for $\nu_0=0$, and for small
$\nu_0$ they are proportional to $\nu_0$, i.e. $\alpha\propto1/\sigma$.
It is $\alpha_{yy}$ and $\alpha_{yx}$ that regenerate the poloidal
field.
\item \emph{Profile shape.} The coefficient $\alpha_{yy}$ is maximal at
$|z|=0.8H$ and $1.2H$ for layer~I ($0.016$ and $0.058$ for $\nu_0=0.3$
and $1$) and at $|z|=0.4$--$0.6H$ for layer~II ($0.016$ and $0.036$). At
the same time $|\alpha_{yx}|\lesssim0.017$, while $|\alpha_{xy}|$ is
comparable with $\alpha_{yy}$ (up to 0.11).
\end{enumerate}

If the mode frequency is close to the magneto-epicyclic frequency of the
dust $\omega_{q1}$ \eqref{eq:wq}, the operator of problem
\eqref{eq:slipz} is almost degenerate for $\nu_{12}\to0$. The dust is
driven by the wave in resonance with its own oscillations, and even weak
friction changes the slip appreciably. The expansion in $\nu_{12}$ is
then not applicable, so all calculations presented in
Fig.~\ref{fig:layer} were performed without such an expansion, at finite
$\nu_{12}$.

\subsection{Role of stratification and generation threshold}\label{ssec:stepD}

We now discuss why stratification leads to an $\alpha$ effect, how the
result for the layer is related to the homogeneous one, and what the
generation threshold is.

\paragraph{Where stratification enters the equations.} Stratification
enters the problem in three places, and in all three it is derived from
the equations of Sects.~\ref{ssec:stepA}--\ref{ssec:stepC} rather than
prescribed. First, it enters the continuity equation of the bodies and
the quasineutrality condition through the term $-v_z/L_n$, where
$1/L_n=g_{\rm eff}/V_{T2}^2$. Second, it enters the collision frequency
$\nu_{12}=\nu_0\mathcal N$. Third, it enters the coefficients of the
induction equation $\hat\alpha(z)$ and $D_{x,y}\propto1/\mathcal N(z)$,
while $\eta$ is constant.

\paragraph{Stratification as a source of gyrotropy.} The coefficient
$\alpha$ is a pseudoscalar. In a homogeneous medium the only quantity
describing the medium that is an axial vector is $\bm\Omega_0$ (and
$\mathbf B_0$), and a pseudoscalar can be formed only with the wave
vector, $\alpha\propto(\mathbf k\bm\Omega_0)\propto k_z$
\eqref{eq:alphares}. Therefore for a standing wave in a homogeneous
layer $\hat\alpha\equiv0$, and from \eqref{eq:final} it follows that
$\partial_tH_x=\eta\partial_z^2H_x$. The poloidal field decays, and the
shear only temporarily amplifies $H_y$, in agreement with the antidynamo
theorem for plane motions \cite{Z56}. In a stratified layer a polar
vector $\nabla n_2^{(0)}\parallel\ez$ appears, and with it the
pseudoscalar $\bm\Omega_0\cdot\nabla\ln n_2^{(0)}$, which is odd in $z$.
Therefore $\alpha(z)\ne0$ already for a standing mode. This is the same
pseudoscalar that gives rise to the $\alpha$ effect in the theory of the
turbulent dynamo, but the mechanism producing the EMF is a plasma one
here.

\begin{figure}[!tbp]
\centering
\includegraphics[width=\textwidth]{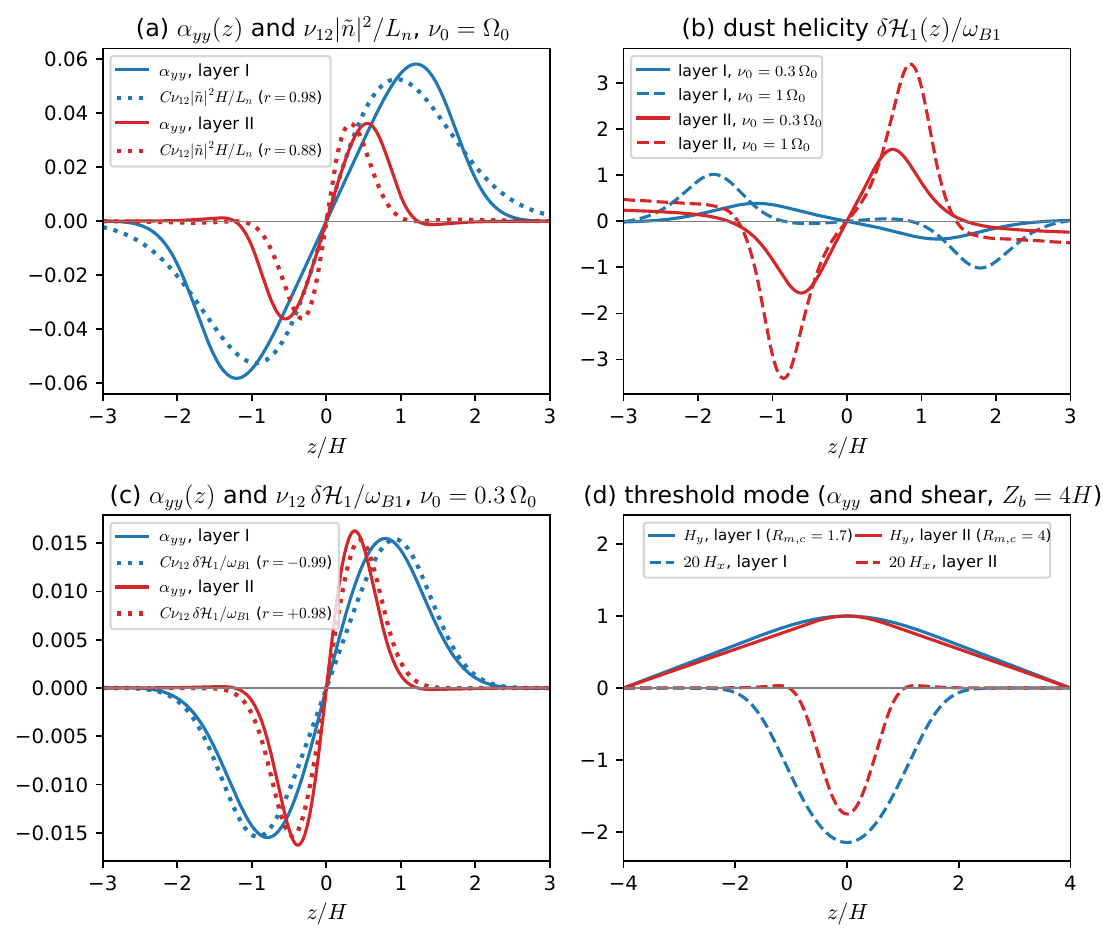}
\caption{Role of stratification and helicity in the layer.
(a) $\alpha_{yy}(z)$ (solid) and $C\nu_{12}|\tilde n|^2H/L_n$ with a
single fitting constant $C$ (dotted) for $\nu_0=\Omega_0$, where $r$
denotes the correlation coefficient. (b) Dust helicity
$\delta\mathcal H_1(z)/\omega_{B1}$ (units of $\tilde n_a^2\Omega_0H$),
the helicity of the bodies is $\mathcal H_2(z)\equiv0$.
(c) $\alpha_{yy}(z)$ and $C\nu_{12}\delta\mathcal H_1/\omega_{B1}$,
$\nu_0=0.3\Omega_0$. (d) Growing mode at the threshold ($\alpha_{yy}$
and shear, $D_{x,y}=0$, $Z_b=4H$, $\nu_0=\Omega_0$). Blue lines refer to
layer~I, red lines to layer~II.}
\label{fig:role}
\end{figure}

\paragraph{Relation between the two results.} The above can be stated
more briefly. Stratification plays the role of the vertical wavenumber
of the homogeneous theory, and the role of $k_z$ in \eqref{eq:alphares}
is played by $1/L_n(z)$. This is confirmed quantitatively. The profile
$\alpha_{yy}(z)$ correlates with the quantity
$\nu_{12}(z)|\tilde n(z)|^2/L_n(z)$ with correlation coefficients 0.95
and 0.98 for layer~I ($\nu_0=0.3$ and 1) and 0.99 and 0.88 for layer~II
(Fig.~\ref{fig:role}a). The maximum of $\alpha_{yy}$ is located where
the product of $1/L_n$, which grows from the midplane, and
$\nu_{12}|\tilde n|^2$, which decreases towards the edges, reaches its
largest value. For $k_xH\to\infty$ the inhomogeneity of the layer no
longer affects the wave, and the contribution vanishes. For layer~I
($\nu_0=0.3$) $\alpha_{xx}(0.5H)=0.044$, 0.023, 0.008, 0.002 and
$\alpha_{yy}(0.5H)=0.013$, $0.001$, $10^{-4}$, $<10^{-5}$ for
$k_xH=0.85$, 2, 4, 8.

\paragraph{Homogeneous and stratification contributions.} In the
general case both sources of gyrotropy are at work. If in a thick layer
($k_zH\gg1$) the waves propagate predominantly in one direction
(Sect.~\ref{ssec:homgen}), the stratification contribution is added to
the homogeneous contribution \eqref{eq:alphares},
$\alpha=\alpha_{\text{hom}}+\alpha_{\text{str}}$, with
$\alpha_{\text{str}}/\alpha_{\text{hom}}\sim1/(k_zL_n)$. For $k_zH\gg1$
stratification gives only a correction. In a thin layer
($kH\lesssim1$) there is no vertical propagation, and stratification
becomes the main source of gyrotropy. The two contributions are
comparable in magnitude. For a homogeneous medium with the parameters of
layer~I and $k_zH=0.5$--$1$ on the acoustic branch
$\alpha_{yy}=(0.02$--$0.06)\langle\tilde n^2\rangle\Omega_0H$, while the
stratification $\alpha_{yy}$ in the layer reaches
$(0.03$--$0.12)\langle\tilde n^2\rangle\Omega_0H$.

\paragraph{Helicity in the layer.} We return to the question of the
relation between the $\alpha$ effect and helicity (Sect.~\ref{sec:hel}).
The standing body mode has no helicity. In the calculation
$\max|\mathcal H_2(z)|\sim10^{-12}$, i.e. it vanishes to the accuracy of
the calculation. The dust helicity $\delta\mathcal H_1(z)$ is
proportional to $\omega_{B1}$ (the deviation from linearity is 3--5\%
for $\omega_{B1}=10^{-2}\Omega_0$) and is odd in $z$
(Fig.~\ref{fig:role}b). Its profile multiplied by $\nu_{12}(z)$ is close
to the profile $\alpha_{yy}(z)$. The correlation coefficient is $-0.99$
and $-0.68$ for layer~I ($\nu_0=0.3$ and 1) and $+0.98$, $+0.96$ for
layer~II (Fig.~\ref{fig:role}c). The sign of the relation on the
acoustic (layer~I) and epicyclic (layer~II) branches is opposite, as is
the sign of $\tau_h^2$ in \eqref{eq:aH}. However, for $\nu_0=\Omega_0$
in layer~I the dust helicity changes sign inside the layer, while
$\alpha_{yy}$ does not. Thus in the layer, too, the helicity indicates
gyrotropy, but the $\alpha$ effect is not reduced to it. The profile of
$\alpha_{yy}$ is better described by the quantity
$\nu_{12}|\tilde n|^2/L_n$ (Fig.~\ref{fig:role}a).

\paragraph{Generation threshold.} We now substitute the profiles
$\hat\alpha(z)$ found into the induction equation \eqref{eq:final} and
consider the kinematic problem of the growth of the mean field. In units
$z\to H$, $t\to H^2/\eta$, $\alpha\to\tilde n_a^2\Omega_0H$ the problem
contains a single parameter, the magnetic Reynolds number of the layer,
\begin{equation}
\begin{gathered}
R_m=\frac{\Omega_0H^2}{\eta},\qquad
\frac{\alpha H}{\eta}=\tilde n_a^2R_m\hat a(z),\qquad
\frac{q\Omega_0H^2}{\eta}=qR_m,\\
\frac{D_x}{\eta}=-\frac{2}{\nu_0\mathcal N(z)},\quad
\frac{D_y}{\eta}=-\frac{2-q}{\nu_0\mathcal N(z)} ,
\end{gathered}
\label{eq:Rm}
\end{equation}
where $\hat a(z)$ denotes the profiles of Fig.~\ref{fig:layer}. The
boundary condition $H_x=H_y=0$ is imposed at $|z|=Z_b$. The critical
values $R_{m,c}$ for $\tilde n_a^2=1$ are given in Table~\ref{tab:thr}.
For the $\alpha\Omega$ dynamo the threshold depends on the wave
amplitude as $R_{m,c}\propto\tilde n_a^{-1}$.

\begin{table}[!htbp]
\centering\small
\caption{Generation threshold $R_{m,c}=\Omega_0H^2/\eta$ in the layer,
$\tilde n_a^2=1$ ($\langle\tilde n^2\rangle=1/2$), $q=3/2$. For the
values with $D_{x,y}$ an asterisk marks an oscillatory threshold mode.}
\label{tab:thr}
\setlength{\tabcolsep}{4pt}
\begin{tabular}{lcccc}
\toprule
& \multicolumn{2}{c}{layer~I} & \multicolumn{2}{c}{layer~II}\\
& $\nu_0=0.3$ & $\nu_0=1$ & $\nu_0=0.3$ & $\nu_0=1$\\
\midrule
only $\alpha_{yy}$ and shear, $Z_b=3$--$5H$ & 4.7--3.3 & 2.2--1.4 &
8.1--6.0 & 4.7--3.5\\
the same, opposite sign of $\alpha$, $Z_b=4H$ & 10 & 5.4 & 14 & 8.2\\
all $\alpha_{ij}$, $D_{x,y}=0$, $Z_b=3H$: local / kernel & 5.0 / 4.6 &
2.3 / 2.1 & 8.0 / 8.2 & 4.8 / 5.0\\
all $\alpha_{ij}$, $D_{x,y}$ from \eqref{eq:Rm}, $Z_b=3H$: local / kernel &
290$^*$ / 155 & 64$^*$ / 17 & 187$^*$ / 135$^*$ & 175 / 62\\
\bottomrule
\multicolumn{5}{l}{\footnotesize $^*$ oscillatory threshold mode.}
\end{tabular}
\end{table}

Four conclusions follow from Table~\ref{tab:thr}.
\begin{enumerate}
\item Without the terms $D_{x,y}$ the growing mode is aperiodic. The
field $H_y(z)$ is even, and $H_x(z)$ is concentrated in the layer
$|z|\lesssim2H$ (Fig.~\ref{fig:role}d). Reversing the sign of $\alpha$
raises the threshold by a factor of 2--3.
\item The nonlocality of the EMF changes the threshold by only 2--10\%
for $D_{x,y}=0$. With the terms $D_{x,y}$ the difference reaches a
factor of 1.4--4. These terms create a fine vertical structure in the
field, and on scales $\lesssim H$ the local approximation is incorrect,
so the values obtained with the kernel are the correct ones.
\item The inertial--Coriolis terms do not generate the field
themselves, but they couple $H_x$ and $H_y$ through rotation and raise
the threshold by a factor of 8--35 (in the calculation with the kernel).
\item The position of the boundary ($Z_b=3$--$5H$) changes the threshold
by no more than a factor of 1.4.
\end{enumerate}
Thus, for a symmetric spectrum in a homogeneous layer there is no
generation at any $R_m$. In a stratified layer the tensor
$\hat\alpha(z)$ is derived from the equations, and generation is
possible for $R_m>R_{m,c}$, where $R_{m,c}\approx1.4$--$8$ without the
terms $D_{x,y}$ and $R_{m,c}\approx 17$--$135$ for $D_{x,y}\neq 0$.

\section{Nonlinear EMF: field of arbitrary direction}\label{sec:nl}

So far the EMF has been considered in the approximation linear in the
generated field. However, formula \eqref{eq:Eclosed} and its analogue for
the layer are exact in the field, and this makes it possible to go
beyond the kinematic theory. In this section we study the dependence of
the EMF on the magnitude and direction of the total field. First a
homogeneous medium without a background field is considered, and an
expansion of the EMF to second order reveals the nonlinear terms
(Sect.~\ref{ssec:egen}). Next the nonlinear induction equation is
derived, and we discuss whether explosive growth of the field persists
in a rotating medium (Sect.~\ref{ssec:AB}). Finally, the nonlinear EMF
of a stratified layer in a tilted field is found. Here we establish the
exact symmetry of the EMF, the field scale at which the nonlinearity
becomes significant, and the form of the amplitude equation near the
threshold (Sect.~\ref{ssec:tilt}).

\subsection{Homogeneous medium without a background field}\label{ssec:egen}

Let no background field be prescribed, so that $\mathbf B=\mathbf H$
coincides with the generated field itself and
$\mathbf w=Q_1\mathbf H/(m_1c)$. Suppose that the wave spectrum has a
preferred direction $\bm\kappa\parallel\ez$ (the waves propagate along
the rotation axis in one direction) and is symmetric in $\pm k_x$.
Formula \eqref{eq:Eclosed} gives the EMF as an exact function of the
vector $\mathbf w$. Its expansion to second order has the form
\begin{equation}
\begin{aligned}
\frac{Q_1}{m_1}\bm{\mathcal E}_{N\perp}&=-\hat\alpha\,\mathbf w_\perp
-w_z\,\hat\Lambda\,\mathbf w_\perp,\\
\frac{Q_1}{m_1}\mathcal E_{Nz}&=-\alpha_zw_z-\gamma_zw_z^2-\big(M_{xx}w_x^2
+M_{yy}w_y^2+M_{xy}w_xw_y\big),
\end{aligned}
\label{eq:Egen}
\end{equation}
where $\hat\alpha$, $\hat\Lambda$ denote $2\times2$ tensors. The other
first- and second-order combinations are forbidden by the symmetry with
respect to a rotation by $\pi$ about the $z$ axis (under which
$\mathbf w_\perp\to-\mathbf w_\perp$,
$\bm{\mathcal E}_\perp\to-\bm{\mathcal E}_\perp$, and a spectrum symmetric
in $\pm k_x$ does not change). In the calculation they are equal to zero.

Each group of terms in \eqref{eq:Egen} has a clear meaning. The tensor
$\hat\alpha$ is linear in the field. Its symmetric part describes the
$\alpha$ effect, and its antisymmetric part describes the advection of
the field along $\bm\kappa$. The terms $w_z\hat\Lambda\mathbf w_\perp$
and $\gamma_zw_z^2$ are proportional to $(\bm\kappa\mathbf H)$. The term
$\mathbf w_\perp\hat M\mathbf w_\perp$ describes the vertical EMF
produced by the horizontal field itself. The coefficients calculated
from \eqref{eq:Eclosed} are given in Table~\ref{tab:egen}.

\begin{table}[!htbp]
\centering\small
\caption{Coefficients of \eqref{eq:Egen}, the linear ones in units of
$\langle\tilde n^2\rangle\Omega_0/k$, the quadratic ones in units of
$\langle\tilde n^2\rangle/k$ ($\mathbf w$ in units of $\Omega_0$).
Parameters of Table~\ref{tab:homog}, acoustic branch,
$\nu_{12}=0.3\Omega_0$. The column $\Omega_0\to0$ was calculated for
$\Omega_0=0.01$ (in units of the original $\Omega_0$).}
\label{tab:egen}
\begin{tabular}{lcccc}
\toprule
& $q=3/2$ & $q=0$ & $\Omega_0\to0$ & $G=0$\\
\midrule
$\alpha_{xx},\ \alpha_{yy}$ & $-0.105,\ 0.069$ & $0.100,\ 0.217$ &
$-0.002,\ 0.001$ & $-0.102,\ 0.053$\\
$\alpha_{xy},\ \alpha_{yx}$ & $-0.026,\ -0.020$ & $-0.071,\ 0.071$ &
$0.056,\ -0.056$ & $0.014,\ -0.028$\\
$\alpha_z$ & 0.746 & 1.030 & 0.005 & 0.413\\
$\Lambda_{xx},\ \Lambda_{yy}$ & $0.835,\ 0.160$ & $1.180,\ 0.181$ &
$-0.278,\ 0.146$ & $0.039,\ 0.119$\\
$\Lambda_{xy},\ \Lambda_{yx}$ & $-0.043,\ 0.306$ & $-0.097,\ 0.386$ &
$0.001,\ 0.002$ & $0.008,\ 0.071$\\
$\gamma_z$ & 1.189 & 1.249 & 0.212 & 0.446\\
$M_{xx},\ M_{yy}$ & $-0.027,\ 0.249$ & $0.446,\ 0.220$ &
$-0.027,\ 0.186$ & $-0.093,\ 0.143$\\
$M_{xy}$ & $0.329$ & $-0.290$ & $0.004$ & $0.430$\\
\bottomrule
\end{tabular}
\end{table}

The columns of Table~\ref{tab:egen} correspond to limiting cases that
make it possible to separate the roles of rotation, shear and
self-gravity.
\begin{enumerate}
\item \emph{Without rotation} ($\Omega_0\to0$) the linear $\alpha$
effect disappears ($\alpha_{xx},\alpha_{yy},\alpha_z\propto\Omega_0$).
What remains is the antisymmetric part $\alpha_{xy}=-\alpha_{yx}$, i.e.
the advection $\nabla\times a[\bm\kappa\times\mathbf H]$, and the
quadratic terms $\propto(\bm\kappa\mathbf H)$. The EMF of Langmuir waves
has the same structure. The differences are the anisotropy
($\Lambda_{xx}\ne\Lambda_{yy}$) and the term $\hat M$.
\item \emph{For rigid rotation} ($q=0$) the linear $\alpha$ effect
persists, since the pseudoscalar $(\bm\kappa\bm\Omega_0)$ exists also
without shear. Shear changes the coefficients (for $\alpha_{xx}$ even
the sign changes) and adds the $\Omega$ effect.
\item \emph{Without self-gravity} ($G=0$) the structure of the EMF is
the same. The linear coefficients $\alpha_{xx}$, $\alpha_{yy}$ change
weakly, $\alpha_z$ and $\gamma_z$ change by a factor of 2--3, and
$\Lambda_{xx}$ by a factor of 20. Self-gravity acts through the
frequency and polarization of the waves and has the strongest effect on
the nonlinear terms.
\item \emph{Without collisions} ($\nu_{12}\to0$) all coefficients
vanish.
\item \emph{With a background field} $B_0\ez$ the linear tensor for
$\mathbf H_\perp$ equals $\hat\alpha+(Q_1B_0/m_1c)\hat\Lambda$. For
$B_0\to0$ it reduces to \eqref{eq:alphares}.
\end{enumerate}
The quadratic terms become comparable with the linear ones at
$|w|\sim|\alpha/\Lambda|\sim(0.1$--$0.6)\Omega_0$, i.e. when the dust
gyrofrequency becomes comparable with the rotation frequency. For such
fields the expansion \eqref{eq:Egen} is not applicable, and only formula
\eqref{eq:Eclosed} remains exact.

\subsection{Nonlinear induction equation}\label{ssec:AB}

To find out what the nonlinear terms lead to, we write the induction
equation for a field depending on two coordinates. Let $\partial_y=0$,
and let the field depend on $x$ and $z$,
$\mathbf H=\nabla\times(A\ey)+B\ey$, $H_x=-\partial_zA$,
$H_z=\partial_xA$. From Faraday's law and Ohm's law
$\mathbf E=\mathbf J/\sigma+\bm{\mathcal E}_N+\mathbf E_{HC}$ it follows
that
\begin{equation}
\frac{\partial A}{\partial t}=-c\,\mathcal E_{Ny}+\eta\nabla^2A
-cE_{HC,y},\qquad
\frac{\partial B}{\partial t}=-q\Omega_0H_x+c\Big(\frac{\partial
\mathcal E_{Nz}}{\partial x}-\frac{\partial\mathcal E_{Nx}}{\partial
z}\Big)+\eta\nabla^2B+c\,[\nabla\times\mathbf E_{HC}]_y ,
\label{eq:AB}
\end{equation}
where $\bm{\mathcal E}_N$ is given by \eqref{eq:Egen}, and
$\mathbf E_{HC}$ combines the inertial--Coriolis terms $D_{x,y}$ and the
Hall term $\mathbf J\times\mathbf H/(Q_1n_1c)$. The latter conserves
energy and does not generate the field. Thus three sources of
generation act in system \eqref{eq:AB}, namely the linear $\alpha$
effect of rotation, the $\Omega$ effect of shear and the nonlinear
$\alpha$ effect proportional to $H_z=\partial_xA$. Their relative role
can be conveniently traced in two particular geometries.

If the field depends only on $z$, then $H_z=0$, and $\mathcal E_{Nz}$
does not enter the equations. The problem is linear and reduces to
Eq.~\eqref{eq:final}.

If the field depends only on $x$, then $H_x=0$, and the shear term
disappears,
\begin{equation}
\partial_tB=-\partial_x\big[(\alpha_z+\gamma_zH_z)H_z+M_{yy}B^2\big]
+\eta\partial_x^2B,\qquad
\partial_tH_z=\partial_x\big[(\alpha_{yy}+\Lambda_{yy}H_z)B\big]
+\eta\partial_x^2H_z
\label{eq:NLind}
\end{equation}
($H$ in units of $m_1c\Omega_0/Q_1$). For
$c_r=\alpha_{yy}-\Lambda_{yy}\alpha_z/(2\gamma_z)=0$, $M_{yy}=0$ and
without dissipation there is a self-similar solution
$B=f_y(x)/(1-bt)$, $H_z+\alpha_z/2\gamma_z=f_z(x)/(1-bt)$, which is found
in quadratures,
\begin{equation}
\Lambda_{yy}\gamma_z(F')^4=2C-b^2F^2,\qquad f_z=F',\qquad
f_y=\frac{bF}{\Lambda_{yy}F'} .
\label{eq:quad}
\end{equation}
This solution is localized for $\Lambda_{yy}\gamma_z>0$, and this
condition is satisfied in all columns of Table~\ref{tab:egen}. The field
becomes infinite in a finite time, i.e. the growth of the field is
explosive.

The significance of this solution, however, is limited by two
circumstances. First, in the general geometry the term $-q\Omega_0H_x$
is linear in the field and destroys the self-similar form. The term
$\Lambda H^2/L$ becomes comparable with the shear only at
$w\sim q\Omega_0kL\gg\Omega_0$, i.e. outside the range of validity of
the expansion. Consequently, in a nonuniformly rotating plasma the
nonlinearity is a correction to the linear $\alpha\Omega$ dynamo rather
than a cause of explosive growth. Second, even in the special geometry
explosive growth reaches $|w|\sim\Omega_0$ before the singularity, and
there the exact expression \eqref{eq:Eclosed} is needed.

\subsection{EMF of the layer in a tilted field}\label{ssec:tilt}

We now turn to the stratified layer, where the linear theory of
Sect.~\ref{sec:layer} gives exponential growth of the field above the
threshold. The growing field $\mathbf H_\perp$ tilts the total field
relative to the rotation axis, and the question arises how the EMF
changes as a result.

\paragraph{Formulation of the problem.} In the layer the total field is
$\mathbf B=B_0\ez+\mathbf H_\perp(z,t)$. Problem \eqref{eq:slipz}
contains it only through the vector
\begin{equation}
\mathbf w(z,t)=\frac{Q_1\mathbf B}{m_1c}=\omega_{B1}\ez+
\frac{Q_1\mathbf H_\perp}{m_1c},\qquad
s\equiv\frac{|\mathbf w_\perp|}{\Omega_0}=\frac{\omega_{B1}}{\Omega_0}\,
\frac{|\mathbf H_\perp|}{B_0},
\label{eq:wvec}
\end{equation}
both in the operator ($\mathbf W_1=2\Omega_0\ez+\mathbf w$) and in the
source $\mathbf v_2\times\mathbf w$. The parameter $s$ measures the
field tilt in units natural for the dust. The problem is linear in the
wave amplitude and is solved exactly in $\mathbf w$. The result is an
exact functional $\bm{\mathcal E}_{N\perp}[\mathbf H_\perp](z)$, which
is nonlocal in $z$. Ohm's law \eqref{eq:ohm} does not depend on the field
tilt (Sect.~\ref{sec:ohm}), so the whole nonlinearity is concentrated
in $\bm{\mathcal E}_N$.

\paragraph{Exact symmetry.} The general form of the nonlinearity is
determined by symmetry. The layer with the shear flow is invariant under
a rotation by $\pi$ about the $z$ axis, $x,y\to-x,-y$, $k_x\to-k_x$,
$\mathbf H_\perp\to-\mathbf H_\perp$, $B_0\ez\to B_0\ez$. Therefore, for
a spectrum symmetric in $\pm k_x$,
\begin{equation}
\bm{\mathcal E}_{N\perp}[-\mathbf H_\perp]=-\bm{\mathcal E}_{N\perp}
[\mathbf H_\perp].
\label{eq:odd}
\end{equation}
The EMF is odd in the horizontal field. There are no quadratic terms,
and the first nonlinear correction is cubic. In the numerical
calculation relation \eqref{eq:odd} holds exactly.

\begin{figure}[!tbp]
\centering
\includegraphics[width=\textwidth]{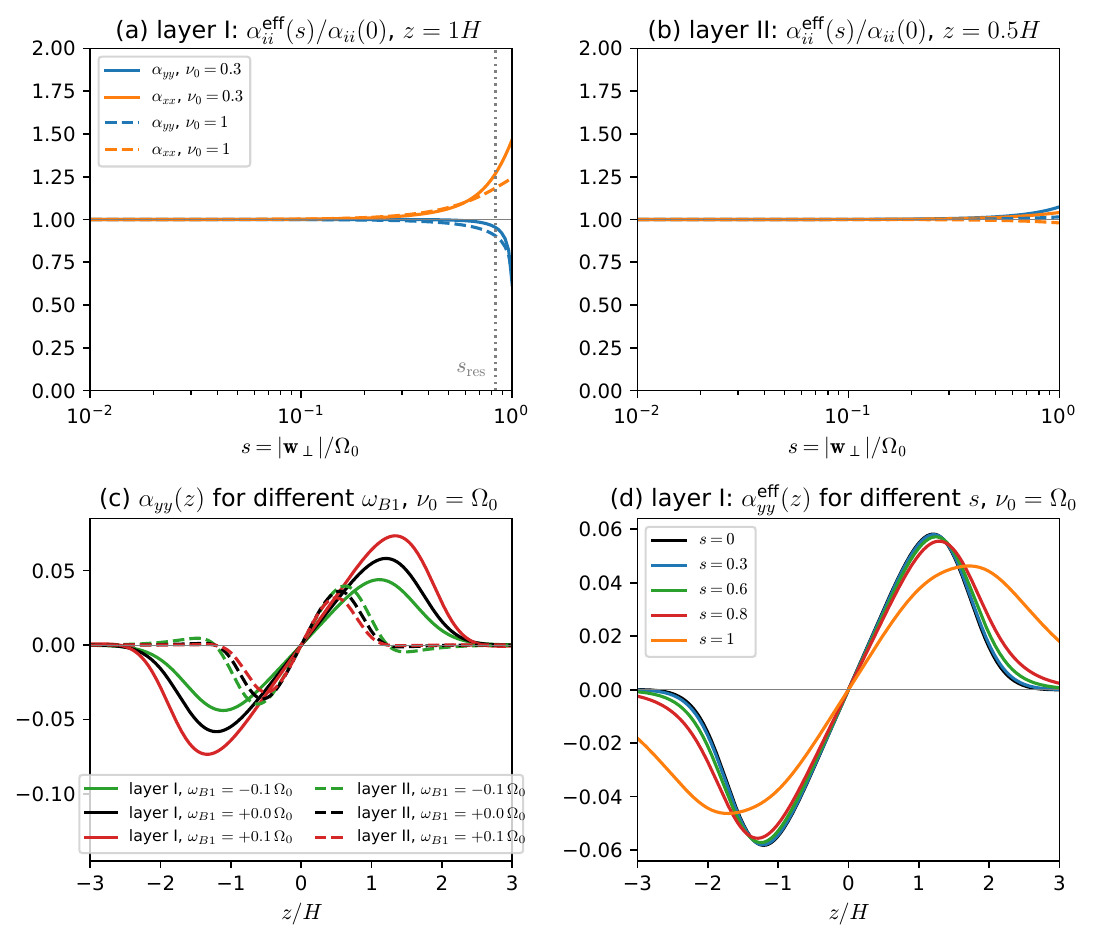}
\caption{Nonlinear EMF of the layer in a tilted field, $q=3/2$.
(a), (b) $\alpha^{\rm eff}_{ii}(s)/\alpha_{ii}(0)$ for layers~I ($z=H$)
and~II ($z=0.5H$). Solid lines correspond to $\nu_0=0.3\Omega_0$, dashed
lines correspond to $\nu_0=\Omega_0$, and the dotted line marks
$s_{\rm res}$ \eqref{eq:sres}. (c) $\alpha_{yy}(z)$ for
$\omega_{B1}/\Omega_0=-0.1$, 0, 0.1 (dependence on the vertical field
\eqref{eq:gam}). Solid lines refer to layer~I, dashed lines to
layer~II. (d) $\alpha^{\rm eff}_{yy}(z)$ for layer~I at different $s$.}
\label{fig:nl}
\end{figure}

\paragraph{Dependence of $\alpha$ on the vertical field.} In a
homogeneous medium the nonlinear EMF contains a term proportional to the
projection of the field onto the preferred direction of the wave
spectrum, $(\bm\kappa\mathbf B)$ (Sect.~\ref{ssec:egen}). In the layer
the preferred direction is set by stratification,
$\bm\kappa\parallel\nabla n_2^{(0)}\parallel\ez$, so that
$(\bm\kappa\mathbf B)=B_0$, and this term turns into a dependence of
$\alpha$ on the vertical field,
\begin{equation}
\alpha_{yy}(z;\omega_{B1})=\alpha_{yy}^{(0)}(z)+\gamma_{\rm V}(z)\,
\frac{\omega_{B1}}{\Omega_0}+O(\omega_{B1}^2).
\label{eq:gam}
\end{equation}
The function $\gamma_{\rm V}(z)$ is odd in $z$. For layer~I at $z=H$
$\gamma_{\rm V}=0.064$ ($\alpha_{yy}^{(0)}=0.014$) for $\nu_0=0.3$ and
$\gamma_{\rm V}=0.108$ ($\alpha_{yy}^{(0)}=0.055$) for $\nu_0=1$. For
layer~II at $z=0.5H$ $\gamma_{\rm V}=-0.084$
($\alpha_{yy}^{(0)}=0.015$) and $-0.032$ ($0.036$). The sign is opposite
because the wave belongs to the epicyclic branch. For
$\omega_{B1}=10^{-3}\Omega_0$ (dust of size 1~$\mu$m) the correction is
a fraction of a percent, while for $\omega_{B1}=0.1\Omega_0$ (dust of
size 0.1~$\mu$m) it reaches 10--60\% (Fig.~\ref{fig:nl}c).

\paragraph{Nonlinearity in $\mathbf H_\perp$.} In agreement with
\eqref{eq:odd}, for $s\ll1$ the effective coefficient contains a
correction quadratic in $s$,
\begin{equation}
\alpha_{ii}^{\rm eff}(z;s)\equiv-\frac{c\,\mathcal E_{Ni}}{H_i}=
\alpha_{ii}(z)\big[1+c_{ii}(z)\,s^2+O(s^4)\big]\qquad
(\mathbf H_\perp\parallel\hat{\mathbf e}_i).
\label{eq:c2}
\end{equation}
The coefficients $c_{ii}$ are given in Table~\ref{tab:cii}. The values
found for $s=0.05$ and $0.1$ agree to within $10^{-3}$, i.e. the
correction is indeed $\propto s^2$. For layer~I the coefficients are of
order $0.1$--$0.4$, and $c_{yy}$ changes sign with $z$. This means that
the nonlinearity does not reduce to the simple quenching
$\alpha\to\alpha/(1+H^2/H_{\rm sat}^2)$ usually adopted in turbulent
dynamo models. The transverse component of the field also has an
effect. For $w_x=0.1\Omega_0$ the derivative
$\partial\mathcal E_y/\partial w_y$ changes by $(1.4$--$3.3)w_x^2$ for
$\nu_0=0.3$. For layer~II the nonlinearity is weaker,
$|c_{ii}|\le0.16$.

\begin{table}[!htbp]
\centering\small
\caption{Coefficients $c_{ii}$ of the cubic nonlinearity \eqref{eq:c2}
(local approximation, uniform tilt, $\omega_{B1}=10^{-3}\Omega_0$).}
\label{tab:cii}
\begin{tabular}{lcccccc}
\toprule
& \multicolumn{3}{c}{$\nu_0=0.3$} & \multicolumn{3}{c}{$\nu_0=1$}\\
\midrule
layer~I, $z/H$ & 0.5 & 1 & 1.5 & 0.5 & 1 & 1.5\\
$c_{yy}$ & $-0.15$ & $0.00$ & $0.44$ & $-0.10$ & $-0.08$ & $0.09$\\
$c_{xx}$ & $0.21$ & $0.21$ & $0.26$ & $0.20$ & $0.28$ & $0.24$\\
\midrule
layer~II, $z/H$ & 0.25 & 0.5 & 0.75 & 0.25 & 0.5 & 0.75\\
$c_{yy}$ & $0.02$ & $0.06$ & $0.16$ & $0.003$ & $0.014$ & $0.048$\\
$c_{xx}$ & $0.04$ & $0.05$ & $0.06$ & $-0.03$ & $-0.02$ & $-0.01$\\
\bottomrule
\end{tabular}
\end{table}

\paragraph{Scale of the nonlinearity: resonance.} The expansion
\eqref{eq:c2} does not answer the question at what field the
nonlinearity becomes strong. The answer is given by the
magneto-epicyclic resonance of the dust. Free oscillations of the dust
in a tilted field have the frequency determined by \eqref{eq:res}. For
$w_xw_y=0$ it is given by the formula
\begin{equation}
\omega_d^2=(2\Omega_0+\omega_{B1})(2\Omega_0+\omega_{B1}-q\Omega_0)+
|\mathbf w_\perp|^2=\omega_{q1}^2+s^2\Omega_0^2 .
\label{eq:wd}
\end{equation}
The horizontal field raises the natural frequency of the dust. If the
wave frequency is higher than the magneto-epicyclic one,
$\omega>\omega_{q1}$, then at a certain tilt the resonance
$\omega_d=\omega$ occurs,
\begin{equation}
s_{\rm res}=\sqrt{\omega^2-\omega_{q1}^2}/\Omega_0 .
\label{eq:sres}
\end{equation}
For layer~I ($\omega=1.301\Omega_0$, acoustic branch)
$s_{\rm res}=0.83$. At $s=s_{\rm res}$ the coefficient
$\alpha^{\rm eff}_{yy}$ is smaller than its linear value by 4--9\%, and
at $s=1$ by 30--40\%, while $\alpha^{\rm eff}_{xx}$ at $s=1$ exceeds its
linear value by a factor of 1.2--1.5 (Fig.~\ref{fig:nl}a). For $s\le0.9$
the result does not depend on the number of nodes and on the position
of the boundary of the computational domain ($Z_w=6$--$8H$) to an
accuracy of $10^{-3}$, and for $s=1$ to an accuracy of 2\%. For
$s\gtrsim1.05$ a series of resonances with vertical slip modes
concentrated in the rarefied edges of the layer appears. There the
result depends on the model of the edges, where the dust is no longer
collisional. For layer~II ($\omega=0.686\Omega_0<\omega_{q1}$) the
horizontal field does not produce a resonance, and $\alpha^{\rm eff}$
changes by no more than 8\% for $s\le1$ (Fig.~\ref{fig:nl}b). In this
layer the resonance can be reached in a different way. The vertical
field can lower $\omega_{q1}$ to the wave frequency, which happens at
$\omega_{B1}=-0.23\Omega_0$.

Thus the field at which the nonlinearity becomes of order unity equals
\begin{equation}
H_{\rm nl}\simeq s_*\frac{m_1c\,\Omega_0}{Q_1}=s_*B_0\frac{\Omega_0}
{\omega_{B1}},\qquad s_*=\min(s_{\rm res},1).
\label{eq:Hnl}
\end{equation}
For weakly magnetized dust $H_{\rm nl}\gg B_0$, i.e. the kinematic
approximation remains valid up to fields much larger than the
background field.

\paragraph{Tilted external field.} If the external field itself is
tilted, $\mathbf B_0=B_{0z}\ez+\mathbf B_{0\perp}$, then the symmetry
\eqref{eq:odd} refers to the total horizontal field
$\mathbf B_{0\perp}+\mathbf H_\perp$. An expansion about
$\mathbf B_{0\perp}$ gives a driving source
$-\hat\alpha\mathbf B_{0\perp}$, which produces a field without a
threshold, and terms quadratic in $\mathbf H_\perp$ with coefficients
$\sim\alpha c_{ii}s_0$, $s_0=Q_1|\mathbf B_{0\perp}|/(m_1c\Omega_0)$ (an
analogue of the term $(\bm\kappa\mathbf H)\mathbf H$). If the field of
the central body is coaxial with the rotation axis, then
$\mathbf B_{0\perp}=0$. If, however, it is tilted and rotates in the
frame of the layer with the synodic frequency comparable with the wave
frequency, the quasistatic description is not applicable, and the
external field acts as a periodic force (Sect.~\ref{sec:est}).

\paragraph{Nonlinear induction equation of the layer.} We now collect
the results. From \eqref{eq:final} with the exact EMF it follows that
\begin{equation}
\begin{aligned}
\partial_tH_x&=\partial_z\big(c\,\mathcal E_{Ny}[\mathbf H_\perp]\big)
+\eta\,\partial_z^2H_x+\partial_z\big(D_y\partial_zH_y\big),\\
\partial_tH_y&=-q\Omega_0H_x-\partial_z\big(c\,\mathcal E_{Nx}[\mathbf
H_\perp]\big)+\eta\,\partial_z^2H_y-\partial_z\big(D_x\partial_zH_x\big),
\end{aligned}
\label{eq:NLslab}
\end{equation}
where $c\bm{\mathcal E}_N=-\hat\alpha\mathbf H_\perp+O(H_\perp^3)$, and
the linear part contains the kernel $\alpha_{ij}(z,z')$. For a coaxial
external field the problem is symmetric under the replacement
$\mathbf H_\perp\to-\mathbf H_\perp$, since the EMF is odd
\eqref{eq:odd} and Ohm's law does not depend on the field tilt. In
addition, the threshold mode without the terms $D_{x,y}$ is aperiodic
(Sect.~\ref{sec:layer}). If the corresponding eigenvalue is simple and
the wave amplitude is given, then near the threshold the field amplitude
$a$ obeys, according to the standard theory of weakly nonlinear
stability, the equation $\dot a=\lambda a+\ell a^3$, where
$\lambda\propto R_m-R_{m,c}$. This means that generation arises as a
result of a pitchfork bifurcation. The coefficient $\ell$ equals the
projection of the cubic part of the EMF \eqref{eq:c2} onto the threshold
mode and its adjoint mode. It was not calculated in the present work.
Therefore the question of whether the bifurcation is supercritical
(soft, $\ell<0$, saturation at $a^2=-\lambda/\ell$) or subcritical
(hard, $\ell>0$) remains open. The local coefficients $c_{ii}$
(Table~\ref{tab:cii}) have different signs and do not resolve this
question. With the terms $D_{x,y}$ the character of the threshold mode
requires a separate study. For an oscillatory mode the normal form is
the Hopf bifurcation. Quadratic couplings of the Lorenz-system type
appear only for a tilted external field, for a dynamic equation for
$\alpha$, or for the interaction of modes with close thresholds.

\section{Generation criterion, applicability of the model and possible
applications}\label{sec:est}

The theory of the preceding sections is formulated in dimensionless form
and is not tied to a specific object. In this section we apply the
results of the theory to some astrophysical objects. For convenience the
generation threshold is written as a condition on the layer thickness
and on its conductivity (Sect.~\ref{ssec:crit}). Then we collect the
conditions under which the model itself is applicable
(Sect.~\ref{ssec:applic}) and discuss in which media these conditions and
the generation criterion can be satisfied simultaneously
(Sect.~\ref{ssec:where}). As an example, the criterion is checked for
dense planetary rings, i.e. for the system to which the model of
self-gravitating plasma has been applied in most detail
\cite[Ch.~5]{BSY95} (Sect.~\ref{ssec:rings}).

\subsection{Criterion in dimensional form}\label{ssec:crit}

According to \eqref{eq:Rm}, generation in the layer is possible if the
magnetic Reynolds number exceeds the threshold value. This condition can
be written in three equivalent ways,
\begin{equation}
R_m=\frac{\Omega_0H^2\omega_{p1}^2}{c^2\nu_{12}}>R_{m,c}
\quad\Longleftrightarrow\quad
H>\frac{c}{\omega_{p1}}\sqrt{\frac{R_{m,c}\,\nu_{12}}{\Omega_0}}
\quad\Longleftrightarrow\quad
\sigma>\frac{R_{m,c}\,c^2}{4\pi\Omega_0H^2},
\label{eq:critH}
\end{equation}
where $R_{m,c}\approx1.4$--$8$ without the inertial terms and $17$--$135$
with them for $\tilde n_a^2=1$ (Table~\ref{tab:thr}). For the
$\alpha\Omega$ dynamo $R_{m,c}\propto\tilde n_a^{-1}$. The second form of
the condition is the most transparent. The layer thickness must exceed
the skin depth of the light charged component $c/\omega_{p1}$ multiplied
by $\sqrt{R_{m,c}\nu_{12}/\Omega_0}$. An ambient plasma does not change
this condition (Sect.~\ref{sec:ohm}). The third form contains no
properties of the dust at all. It gives the smallest conductivity of the
layer at which the wave dynamo is possible for given $\Omega_0$ and $H$.
If gyrotropy is produced not by stratification but by a preferred
direction of wave propagation, the criterion takes the form
\eqref{eq:ND} or \eqref{eq:crit} with the size of the generation region
$L$ instead of $H$.

\subsection{Conditions of applicability of the model}\label{ssec:applic}

Criterion \eqref{eq:critH} makes sense only if the model itself is
applicable. The corresponding conditions follow from the assumptions of
Sect.~\ref{sec:model} and from the results of the subsequent sections.
There are five such conditions.
\begin{enumerate}
\item \emph{Predominance of the dust charge.} The two-component model
requires the dust charge per unit volume to be much larger than the
charge of the electrons of the ambient plasma,
$P=|Q_1|n_1/(en_e)\gg1$ (the Havnes parameter \cite{HMG84,H87}). For
$P\lesssim1$ the ambient plasma screens the dust charge, and the dust is
coupled to the bodies only by friction.
\item \emph{Joint motion of the dust and the bodies.} If the ambient
plasma rotates differently from the layer (for example, corotates with
the central body), the dust drifts relative to the bodies with velocity
$u_{10}$, and the frequency in its response is shifted by
$\mathbf k\mathbf u_{10}$. It is necessary that
$|\mathbf k\mathbf u_{10}|\ll|\omega|$.
\item \emph{Quasistatic field.} The external field must vary slowly
compared with the waves. A tilted field rotating relative to the layer
with a frequency of order $\Omega_0$ acts as a periodic force, and this
case requires a separate treatment.
\item \emph{Magnetization of the dust.} The formulas of
Sect.~\ref{sec:T} and Sect.~\ref{sec:homog} are exact for any
$\omega_{B1}$, but the expansions in $\omega_{B1}/\Omega_0$ are
applicable only far from the magneto-epicyclic resonance of the dust.
In addition, the condition $W_{1z}\varsigma_1>0$ must hold, i.e. there
must be no radial instability (Sect.~\ref{ssec:vlimits}).
\item \emph{Collisional dust.} The description by friction requires
$\nu_{12}\gtrsim|\omega|$ at least in the central part of the layer. At
its edges, where $\nu_{12}=\nu_0\mathcal N\ll\Omega_0$, a different
model is needed.
\end{enumerate}

\subsection{Where the mechanism can operate}\label{ssec:where}

Criterion \eqref{eq:critH} singles out media in which the layer thickness
is comparable with the skin depth of the light charged component and the
friction against the heavy component is not too strong,
$H\omega_{p1}/c\gtrsim\sqrt{R_{m,c}\nu_{12}/\Omega_0}$. Favorable
conditions are therefore thick layers, a high charge density of the
light component and $\nu_{12}\lesssim\Omega_0$. Natural candidates
appear to be the dust layers of protoplanetary and circumplanetary
disks, whose thickness is many orders of magnitude larger than that of
planetary rings. There, however, the hierarchy of frequencies (friction
of the dust against the gas, ionization of the gas) and the composition
of the heavy component are different, and the analysis of these media
should be the subject of a separate work. We emphasize that the results
of Sects.~\ref{sec:linear}--\ref{sec:nl} (the exact response, the wave
helicity, Ohm's law, the closed formula for the EMF, the stratification
$\alpha$ effect and the nonlinear EMF) do not depend on the choice of
the object.

\subsection{Example: dense planetary rings}\label{ssec:rings}

To check the criterion for a specific medium, we consider dense
planetary rings (Table~\ref{tab:params}). The input data are taken from \cite[Ch.~2, Table~1, and Ch.~5,
Table~1]{BSY95}. Layer~I of Sect.~\ref{sec:layer} corresponds to Uranus'
$\varepsilon$ ring ($H=34$~m), and layer~II corresponds to Saturn's
B ring ($H=8$~m). The collision frequency is taken to be
$\nu_0=(0.3$--$1)\Omega_0$. The results of the estimates are given in
Table~\ref{tab:est}.

\begin{table}[!htbp]
\centering\small
\caption{Parameters of the dense rings. The parameters of the particles
and of the plasma are taken from \cite[Ch.~5, Table~1]{BSY95}, the field
parameters from \cite{D18,Cao20,N86}. For the bodies of the B ring the
size of 10--50~m given in \cite{BSY95} at $n_2=2.5\cdot10^{-8}$~cm$^{-3}$
leads to a volume fraction larger than unity, so $r_2\approx1$~m is
adopted.}
\label{tab:params}
\footnotesize\setlength{\tabcolsep}{4pt}
\begin{tabular}{lcc}
\toprule
& Saturn, B ring (synchronous orbit) & Uranus, $\varepsilon$ ring\\
\midrule
$R_0$ & $1.86R_S$ & $2.0R_U$\\
$\Omega_0$, s$^{-1}$ & $1.64\cdot10^{-4}$ & $2.08\cdot10^{-4}$\\
$|\mathbf B|$, G, and direction & $\approx0.031$, $\bh=\ez$ &
0.028--0.052, $b_z=0.1$--$0.5$\\
bodies: $r_2$ and $n_2$, cm$^{-3}$ & $\approx1$~m and $2.5\cdot10^{-8}$ &
20~cm and $10^{-7}$\\
dust: $r_1$ and $n_1$, cm$^{-3}$ & 0.1--10~$\mu$m and $6.3\cdot10^{-7}$
(in spokes $\sim1$) & no data\\
plasma: $n_e$, cm$^{-3}$, and $T$, eV & 0.1 and 2 & 50--200 and 30\\
$P=|Q_1|n_1/(en_e)$ (1~$\mu$m, 2~V) & $10^{-2}$ (in spokes $10^4$) &
no data\\
$|Q_2|/(m_2\sqrt G)$ ($|\varphi_2|=2$--$75$~V) & 0.001--0.03 & 0.02--0.6\\
$|\omega_{B2}|/\Omega_0$ & $\sim10^{-15}$ & $\sim10^{-13}$\\
$|\omega_{B1}|/\Omega_0$ (1~$\mu$m / 0.1~$\mu$m) & $10^{-3}$ / 0.1 &
$10^{-3}$--0.05 / 0.07--5\\
\bottomrule
\end{tabular}
\end{table}

\begin{table}[!htbp]
\centering\small
\caption{Example: estimates for the dense rings. Dust potential
$\varphi_1=-2$~V, density of the dust material 1~g/cm$^3$,
$\nu_0=(0.3$--$1)\Omega_0$. For Uranus the dust is hypothetical (no
data), $|\mathbf B|=0.04$~G.}
\label{tab:est}
\footnotesize\setlength{\tabcolsep}{3pt}
\begin{tabular}{lccc|cc}
\toprule
& \multicolumn{3}{c|}{Saturn, B ring (layer~II, $H=8$~m)} &
\multicolumn{2}{c}{Uranus, $\varepsilon$ (layer~I, $H=34$~m)}\\
dust: $r_1$ and $n_1$, cm$^{-3}$ & 1~$\mu$m and 1 & 0.1~$\mu$m and 10 &
0.03~$\mu$m and 33 & 1~$\mu$m and 1 & 0.1~$\mu$m and 10\\
\midrule
$|Q_1|/e$ & 1390 & 139 & 42 & 1390 & 139\\
$|\omega_{B1}|/\Omega_0$ & $1.0\cdot10^{-3}$ & 0.10 & 1.1 &
$1.0\cdot10^{-3}$ & 0.10\\
$\omega_{p1}/\Omega_0$ & $7\cdot10^3$ & $7\cdot10^4$ & $2.3\cdot10^5$ &
$5.6\cdot10^3$ & $5.6\cdot10^4$\\
$c/\omega_{p1}$, km & $2.6\cdot10^5$ & $2.6\cdot10^4$ & $7.8\cdot10^3$ &
$2.6\cdot10^5$ & $2.6\cdot10^4$\\
$\eta$, cm$^2$/s & $(0.3$--$1)\cdot10^{17}$ & $(0.3$--$1)\cdot10^{15}$ &
$(0.3$--$1)\cdot10^{14}$ & $(0.4$--$1.4)\cdot10^{17}$ &
$(0.4$--$1.4)\cdot10^{15}$\\
$R_m=\Omega_0H^2/\eta$ & $(1$--$3)\cdot10^{-15}$ & $(1$--$3)\cdot10^{-13}$ &
$(1$--$4)\cdot10^{-12}$ & $(2$--$6)\cdot10^{-14}$ & $(2$--$6)\cdot10^{-12}$\\
corotation band $|\Delta R|\ll$ & 11~km & 0.1~km & 0.01~km & none & none\\
\bottomrule
\end{tabular}
\end{table}

For dense rings $R_m\sim10^{-15}$--$10^{-12}$, and criterion
\eqref{eq:critH} is violated by an enormous margin. The ring thickness
(from meters to tens of meters) is much smaller than the dust skin depth
(from thousands to hundreds of thousands of kilometers). In other words,
the conductivity of the layer would have to exceed
$(0.2$--$9)\cdot10^{19}$~s$^{-1}$ for the B ring and
$(0.04$--$5)\cdot10^{18}$~s$^{-1}$ for the $\varepsilon$ ring, which is
comparable with or higher than the conductivity of copper
($5.4\cdot10^{17}$~s$^{-1}$).

The conditions of applicability of the model are also only partly
satisfied in the rings. The Havnes parameter is large in the spokes
($P\sim10^4$), but for the background dust of the A and B rings
$P\approx0.01$. Near Saturn's synchronous orbit the dust moves together
with the bodies only in the band $|\Delta R|\ll|\omega|/(k|\omega_{B1}|)$,
which is about 11~km wide for 1~$\mu$m dust. At Uranus the rings lie
inside the synchronous orbit, and the tilted field rotates relative to
the ring with the frequency $0.51\Omega_0$. For Saturn, whose dipole is
parallel to the rotation axis, the field in the ring plane is directed
opposite to $\bm\Omega_0$, and for negatively charged dust
$\omega_{B1}>0$. The nonlinearity scale \eqref{eq:Hnl} for the B ring is
$H_{\rm nl}\approx30$~G for 1~$\mu$m dust and $\approx0.3$~G for
0.1~$\mu$m dust. The charge of the bodies
($Q_2/(m_2\sqrt G)=0.02$--$0.6$ for the $\varepsilon$ ring) does not
affect $\alpha$ (Sect.~\ref{ssec:hQ2}).

\section{Conclusion}\label{sec:concl}

In this work a consistent theory of the plasma dynamo in a
two-component, nonuniformly rotating, stratified self-gravitating plasma
has been constructed. The main conclusions of this work are as follows.
\begin{enumerate}
\item A linear theory of a two-component self-gravitating plasma (dust
and bodies) with nonuniform rotation, shear, collisions and a magnetic
field of arbitrary direction has been constructed. The response of a
component has been found exactly. The solution of the equation
$a\mathbf p+b[\mathbf p\times\hat{\mathbf h}]=\mathbf c$ is supplemented
by the Sherman--Morrison rank-one correction for the shear. The coupling
vector $\K$ and the conductivity and permittivity tensors have been
obtained. In the limit $\Omega_0=\nu=0$ they coincide with the results
of Bliokh and Yaroshenko. The electrostatic dispersion relation retains
their form with the replacement $\omega^2-k^2V_T^2\to\mathcal D_\alpha$.
Friction couples gravitational and longitudinal electric oscillations
($K_\|\ne0$).
\item Wave gyrotropy has two causes. Rotation makes the wave motions of
the large fragments (bodies) helical, like inertial waves in
hydrodynamics. The helicity $\mathcal H_2\propto(\mathbf k\bm\Omega_0)$
is of order unity and does not require a field. The external magnetic
field produces helicity in the dust component,
$\delta\mathcal H_1\propto\omega_{B1}$. The EMF is in all cases a plasma
one (the ponderomotive force on the dust), but in a homogeneous medium
the relation $\alpha_{yy}=-\nu_{12}\tau_h^2\mathcal H_2$ is an analogue
of the formula $\alpha=-\tau\mathcal H/3$ of the turbulent dynamo with
the ``time'' $\nu_{12}\tau_h^2$, which changes sign between the wave
branches.
\item The second-order mean fluxes (the nonlinear current) are given by
the same formula with real $a_\alpha=\nu_{\alpha\beta}+\gamma$. In a
thin layer only the vertical component of the generalized rotation
vector enters the mean fluxes. The general formula is needed for the
dust, while the bodies are in the drift limit. A local condition for
the radial instability of the mean flux of charged dust has been
obtained.
\item A generalized Ohm's law has been obtained. The conductivity
$\sigma=\omega_{p1}^2/4\pi\nu_{12}$ is determined by dust--body
collisions, the place of the Hall term is taken by the
inertial--Coriolis terms $D_{x,y}$, and the field tilt enters only
through $B_z$. An ambient plasma does not change the ratio
$\alpha/\eta$.
\item In a homogeneous medium the EMF of the body waves has been found
in closed form, exactly in friction and in the magnitude and direction
of the field. To first order $\hat\alpha\propto\nu_{12}k_z/\omega$ and
does not depend on the background field, while the EMF itself is
proportional to the product of $\nu_{12}$ and the Lorentz force on the
dust. The exact field dependence contains the magneto-epicyclic
resonance of the dust. The ratio $Q_2/(m_2\sqrt G)$ does not affect
$\alpha$ in the quasineutral regime. With a preferred direction of wave
propagation, generation is possible without stratification and without
a threshold in the initial field.
\item In a stratified layer the odd profile $\alpha_{ij}(z)$ is derived
without assumptions about the spectrum. The role of $k_z$ is played by
$1/L_n=g_{\rm eff}/V_{T2}^2$. The standing body mode has no helicity,
and only the dust is gyrotropic. The threshold is
$R_{m,c}=\Omega_0H^2/\eta\approx1.4$--$8$ without the inertial terms and
$17$--$135$ with them for layers with weak and strong self-gravity. For
traveling waves in a thick layer stratification gives a correction
$\sim1/(k_zL_n)$ to the homogeneous $\alpha$, while in a thin layer it
gives the main contribution.
\item The EMF in a tilted field is odd in the horizontal field. The
nonlinearity scale is set by the magneto-epicyclic resonance of the dust
$s_{\rm res}=\sqrt{\omega^2-\omega_{q1}^2}/\Omega_0$.
\item In dimensional form the generation criterion requires the layer
thickness to exceed the skin depth of the light charged component with
the factor $\sqrt{R_{m,c}\nu_{12}/\Omega_0}$. For dense planetary rings
it is not satisfied ($R_m\sim10^{-15}$--$10^{-12}$).
\end{enumerate}

Thus the plasma dynamo mechanism considered in this work is viable in
principle, but it imposes stringent requirements on the charge density
of the light component and on the layer thickness. Media with thicker
layers are therefore promising, above all the dust layers of
protoplanetary and circumplanetary disks. Their analysis, however,
requires taking into account the friction of the dust against the gas
and the ionization balance and is beyond the scope of the present work.
A tilted external field rotating relative to the layer, self-consistent
wave excitation and nonlinear saturation of generation near the
threshold also deserve separate consideration.

\appendix

\section{Exact block solution with mutual drag}\label{app:block}
In Sect.~\ref{sec:v} the drag of the bodies by the dust and the
contribution of drag to $S$ were neglected. The exact solution with both
corrections is constructed as follows. We write \eqref{eq:linmom} in the
form $\mathbf v_\alpha=\T_\alpha\big(\mathbf F_\alpha^{(0)}+
\nu_{\alpha\beta}\mathbf v_\beta\big)$, where $\T_\alpha$ contains
$a_\alpha=i\omega+\nu_{\alpha\beta}$, and $\mathbf F_\alpha^{(0)}=
(Q_\alpha/m_\alpha)\mathbf E+(i\mathbf k/\omega)(V_{T\alpha}^2X_\alpha-
S/k^2)$. Eliminating $\mathbf v_2$, we obtain
\begin{equation}
\big(\T_1^{-1}-\nu_{12}\nu_{21}\T_2\big)\mathbf v_1=\mathbf F_1^{(0)}+
\nu_{12}\T_2\mathbf F_2^{(0)},
\label{eq:block}
\end{equation}
and symmetrically for $\mathbf v_2$. The forces $\mathbf F_\alpha^{(0)}$
depend on $X_1$, $X_2$ only through the vector $\mathbf k$. Therefore,
denoting $\hat{\mathcal M}_1=(\T_1^{-1}-\nu_{12}\nu_{21}\T_2)^{-1}$, we
have
\[
\mathbf v_1=\hat{\mathcal M}_1\Big(\frac{Q_1}{m_1}+\nu_{12}\T_2
\frac{Q_2}{m_2}\Big)\mathbf E+\frac{i}{\omega}\hat{\mathcal M}_1
\Big[\mathbf k\Big(V_{T1}^2X_1-\frac{S}{k^2}\Big)+\nu_{12}\T_2\mathbf
k\Big(V_{T2}^2X_2-\frac{S}{k^2}\Big)\Big],
\]
and similarly for $\mathbf v_2$. The projections onto $\mathbf k$ give a
system of two linear equations for $X_1$, $X_2$ (with $S=\omega_{G1}^2
X_1+\omega_{G2}^2X_2$), after which the velocities and the tensor
$\hat\sigma$ are expressed explicitly. The difference from the
hierarchical formula \eqref{eq:drag} is of order $\rho_1/\rho_2$, which
was checked numerically (Appendix~\ref{app:codes}).

\section{Numerical calculations and checks}\label{app:codes}
All numerical results of the paper were obtained with programs written
in Python (the numpy and scipy libraries). The linear problems for a
homogeneous medium reduce to algebraic systems and are solved directly.
The vertical equilibrium of the layer \eqref{eq:phi} is found by
numerical integration. The boundary value problems for the body modes
\eqref{eq:vmode} and for the dust slip \eqref{eq:slipz} are solved by
the Chebyshev method (100--130 nodes, computational domain
$|z|\le6$--$8H$). The generation thresholds are found from the spectral
problem for the induction equation \eqref{eq:final} with the calculated
profiles $\alpha_{ij}(z)$ or the kernel $\alpha_{ij}(z,z')$. Each
analytical formula was compared with a direct numerical solution of the
original equations. The list of calculations and checks is given in
Table~\ref{tab:codes}. A complete recalculation of all results takes a
few minutes on a personal computer.

\begin{table}[!htbp]
\centering\small
\caption{Numerical calculations and checks.}
\label{tab:codes}
\begin{tabular}{L{3.4cm}L{2.0cm}L{9.5cm}}
\toprule
Task & Sections & Content\\
\midrule
Linear theory & \ref{sec:linear}, App.~\ref{app:block} & check of
$\T$, $\hat\sigma$, identity \eqref{eq:BYform}, relation
$\mathbf g(\mathbf W)=\K(-\mathbf W)$ and formula \eqref{eq:drag} by
direct solution of the linear system\\
Wave helicity & \ref{sec:hel}, \ref{sec:layer} & formulas
\eqref{eq:vL}, \eqref{eq:HL}, \eqref{eq:H2}, \eqref{eq:aH}, dust
helicity in a homogeneous medium and in the layer, Fig.~\ref{fig:role}\\
Mean fields & \ref{sec:mean} & check of \eqref{eq:Gam}, \eqref{eq:ohm},
\eqref{eq:Dxy} by direct solution of the balance of the two species\\
Homogeneous medium & \ref{sec:homog}, \ref{ssec:egen} &
Table~\ref{tab:homog}, formulas \eqref{eq:alphares}, convergence of
\eqref{eq:Eclosed} to the full model, independence of
$Q_2/(m_2\sqrt G)$, Table~\ref{tab:egen}, Fig.~\ref{fig:wB}\\
Layer profiles & \ref{ssec:stepA}--\ref{ssec:stepC} & equilibrium, body
modes, $\alpha_{ij}(z)$ and the kernel $\alpha_{ij}(z,z')$, checks
against known limits, Fig.~\ref{fig:layer}\\
Generation thresholds & \ref{ssec:stepD} & Table~\ref{tab:thr},
threshold modes\\
Nonlinear EMF of the layer & \ref{ssec:tilt} & \eqref{eq:odd},
\eqref{eq:gam}, Table~\ref{tab:cii}, Fig.~\ref{fig:nl}, check of the
dependence on the position of the boundaries of the computational
domain\\
Estimates & \ref{sec:est} & Table~\ref{tab:est}, required
conductivity\\
\bottomrule
\end{tabular}
\end{table}

\section*{Declarations}

\paragraph{AI tool use.} An AI assistant named Claude (Anthropic) assisted the author with the text's drafting and editing as well as the numerical verification of some analytical formulas (Appendix~\ref{app:codes}). The author is  responsible for the content of this paper and has reviewed every result.

\paragraph{Conflict of interest.} The author declares no conflict of interest.


\end{document}